\pdfoutput=1
\documentclass[reprint,amsmath,amssymb,aps,nofootinbib,prd]{revtex4-2}
\allowdisplaybreaks  
\usepackage[T1]{fontenc}
\usepackage{graphicx}
\usepackage{dcolumn}
\usepackage{bm}
\usepackage[colorlinks=true,
            linkcolor=blue,
            citecolor=blue,
            urlcolor=blue]{hyperref}
            
\usepackage{tikz-feynman}
\usepackage{url}

\usepackage{booktabs}
\usepackage{braket}
\usepackage{enumitem}

\def\bnon{\begin{equation*}}
\def\enon{\end{equation*}}
\def\bnu{\begin{equation}}
\def\enu{\end{equation}}
\def\bqa{\begin{eqnarray*}}
\def\eqa{\end{eqnarray*}}
\def\blsd{\begin{enumerate}}
\def\elsd{\end{enumerate}}
\def\blst{\begin{itemize}}
\def\elst{\end{itemize}}
\def\eps{\varepsilon}
\def\ide{\mathbb{I}}

\def\tr{\text{Tr}}

\def\neqt{$\mathcal{N}\!=\!2$ }
\def\neqo{$\mathcal{N}\!=\!1$ }
\def\neqf{$\mathcal{N}\!=\!4$ }
\def\neqa{$\mathcal{N}\!=\!1,2,4$ }
\def\neqsafe{$\mathcal{N}\!=\!1,4$ }

\def\bnon{\begin{equation*}}
\def\enon{\end{equation*}}
\def\bnu{\begin{equation}}
\def\enu{\end{equation}}

\def\ide{\mathbb{I}}
\def\trac{\tr_{\text{ac}}}
\def\trc{\tr_{\text{c}}}

\def\moc{\mod \mathcal{C}}

\newcommand{\sla}[1]{#1\!\!\!/\,}

\tikzset{sca/.style={dash pattern=on 3pt off 2.2pt}}

\newcommand{\qqs}[1][5.2cm]{%
  \begin{minipage}{#1}%
    \centering
    \begin{tikzpicture}
      \begin{feynman}
        \vertex (i) at (-1.8, 0  ) {\(q_k\)};
        \vertex (v) at ( 0  , 0  );
        \vertex (o) at ( 1.8, 0  ) {\(q_l\)};
        \vertex (s) at ( 0  , 2.0) {\(\phi\)};

        \diagram*{
          (i) -- [fermion] (v) -- [fermion] (o),
          (v) -- [scalar] (s),
        };
      \end{feynman}
    \end{tikzpicture}%
  \end{minipage}%
}

\newcommand{\qqg}[1][5.2cm]{%
  \begin{minipage}{#1}%
    \centering
    \begin{tikzpicture}
      \begin{feynman}
        \vertex (i) at (-1.8, 0  ) {\(q_k\)};
        \vertex (v) at ( 0  , 0  );
        \vertex (o) at ( 1.8, 0  ) {\(q_l\)};
        \vertex (g) at ( 0  , 2.0) {\(A_\mu\)};

        \diagram*{
          (i) -- [fermion] (v) -- [fermion] (o),
          (v) -- [gluon] (g),
        };
      \end{feynman}
    \end{tikzpicture}%
  \end{minipage}%
}

\newcommand{\glffglabel}[1][5.2cm]{%
  \begin{minipage}{#1}%
    \centering
    \begin{tikzpicture}
      \begin{feynman}
        \vertex (i) at (-1.8, 0  ) {\(q(k)\)};
        \vertex (v) at ( 0  , 0  );
        \vertex (o) at ( 1.8, 0  ) {\(q(k)\)};
        \vertex (g) at ( 0  , 2.0) {\(A_M\)};

        \diagram*{
          (i) -- [fermion] (v) -- [fermion] (o),
          (v) -- [gluon] (g),
        };
        \filldraw[fill=gray!50, draw=black] (v) circle (10pt);
      \end{feynman}
    \end{tikzpicture}%
  \end{minipage}%
}

\newcommand{\singletTriangleunlab}[1][1]{%
\begin{tikzpicture}[baseline=(v0.base), scale=#1]
  \begin{feynman}
    \vertex [crossed dot] (v0) at (0,0) {};
    \vertex (qin) at (-2.0,0)  {};
    \vertex (v1)  at (1.9,1.1);
    \vertex (v2)  at (1.9,-1.1);
    \vertex (g1) at (4.0,1.1)  {};
    \vertex (g2) at (4.0,-1.1) {};
    \diagram* {
      (qin) -- [scalar, momentum={[arrow shorten=0.25]$q$}] (v0),
      (v0)  -- [thick] (v1)
            -- [thick] (v2)
            -- [thick] (v0),
      (v1)  -- [photon]  (g1),
      (v2)  -- [photon] (g2),
    };
  \end{feynman}
\end{tikzpicture}%
}

\newcommand{\singletTriangleBlob}[1][1]{%
\begin{tikzpicture}[baseline=(v0.base), scale=#1]
  \begin{feynman}
    \vertex [crossed dot] (v0) at (0,0) {};
    \vertex (qin) at (-1.5,0);
    \vertex (v1)  at (1.3,0.8);
    \vertex (v2)  at (1.3,-0.8);
    \vertex (v3) at (2.4,1.1);
    \vertex (v4) at (2.4,-1.1);
    \vertex (v5) at (3.5,1.1);
    \vertex (v6) at (3.5,-1.1);
    \vertex [label=right:{$\alpha$}] (g1) at (4.8,1.1) ;
    \vertex [label=right:{$\beta$}]  (g2) at (4.8,-1.1);
    \draw[thin, black, pattern=north east lines, pattern color=gray]
    (2.95,0) ellipse
    [x radius={0.55*sqrt(2)}, y radius={1.1*sqrt(2)}];
    \diagram* {
      (qin) -- [scalar, momentum={$q$}] (v0),
      (v0)  -- [thick] (v1)
            -- [thick] (v2)
            -- [thick] (v0),
      (v1)  -- [photon, momentum={[arrow shorten=0.25]$\quad k_1$}] (v3),
      (v2)  -- [photon, momentum'={[arrow shorten=0.25]$k_2$}] (v4), 
      (v5)  -- [photon] (g1),
      (v6)  -- [photon] (g2),
    };
  \end{feynman}
\end{tikzpicture}%
}

\newcommand{\singletTrianglesubG}[1][1]{%
\begin{tikzpicture}[baseline=(v0.base), scale=#1]
  \begin{feynman}
    \vertex [crossed dot] (v0) at (0,0) {};
    \vertex (qin) at (-1.5,0);
    \vertex (v1)  at (1.3,0.8);
    \vertex (v2)  at (1.3,-0.8);
    \vertex (v3) [label=right:{$\alpha_1$}] at (2.4,1.1);
    \vertex (v4) [label=right:{$\beta_1$}] at (2.4,-1.1);
    \diagram* {
      (qin) -- [scalar] (v0),
      (v0)  -- [thick] (v1)
            -- [thick] (v2)
            -- [thick] (v0),
      (v1)  -- [photon, momentum={[arrow shorten=0.25]$k_1$}] (v3),
      (v2)  -- [photon, momentum'={[arrow shorten=0.25]$k_2$}] (v4), 
    };
  \end{feynman}
\end{tikzpicture}%
}

\newcommand{\ftildef}[1][1]{%
\begin{tikzpicture}[baseline=(v0.base), scale=#1]
  \begin{feynman}
    \vertex [crossed dot] (v0) at (0,0) {};
    \vertex (qin) at (-1.5,0);
    \vertex [label=right:{$\alpha_1$}] (v3) at (1.1,1.1);
    \vertex [label=right:{$\beta_1$}] (v4) at (1.1,-1.1);
    \diagram* {
      (qin) -- [scalar] (v0),
      (v0)  -- [photon, momentum={[arrow shorten=0.25]$k_1$}] (v3),
      (v0)  -- [photon, momentum'={[arrow shorten=0.25]$k_2$}] (v4), 
    };
  \end{feynman}
\end{tikzpicture}%
}

\newcommand{\ftildefBlob}[1][1]{%
\begin{tikzpicture}[baseline=(v0.base), scale=#1]
  \begin{feynman}
    \vertex [crossed dot] (v0) at (0,0) {};
    \vertex (qin) at (-1.5,0);
    \vertex (v3) at (1.3,1.1);
    \vertex (v4) at (1.3,-1.1);
    \vertex (v5) at (2.4,1.1);
    \vertex (v6) at (2.4,-1.1);
    \vertex [label=right:{$\alpha$}] (g1) at (3.7,1.1) ;
    \vertex [label=right:{$\beta$}]  (g2) at (3.7,-1.1);
    \draw[thin, black, pattern=north east lines, pattern color=gray]
    (1.85,0) ellipse
    [x radius={0.55*sqrt(2)}, y radius={1.1*sqrt(2)}];
    \diagram* {
      (qin) -- [scalar] (v0),
     (v0)  -- [photon, momentum={[arrow shorten=0.25]$\quad k_1$}] (v3),
      (v0)  -- [photon, momentum'={[arrow shorten=0.25]$k_2$}] (v4), 
      (v5)  -- [photon] (g1),
      (v6)  -- [photon] (g2),
    };
  \end{feynman}
\end{tikzpicture}%
}

\newcommand{\singletBoxunlab}[1][1]{%
\begin{tikzpicture}[baseline=(v0.base), scale=#1]
  \begin{feynman}
    \vertex [crossed dot] (v0) at (0,0) {};
    \vertex (qin) at (-2.0,0) {};
    \vertex (v1) at (1.2,1.1);
    \vertex (v2) at (1.2,-1.1);
    \vertex (v3) at (2.4,0);

    \vertex (g1)
      at (3.3,1.1) {};
    \vertex (g2)
      at (3.3,-1.1) {};
    \vertex (g3)
      at (4.5,0) {};

    \diagram* {
      (qin) -- [scalar, momentum={$q$}] (v0),
      (v0) -- [thick] (v1)
           -- [thick] (v3)
           -- [thick] (v2)
           -- [thick] (v0),
      (v1) -- [photon] (g1),
      (v2) -- [photon] (g2),
      (v3) -- [photon] (g3),
    };

  \end{feynman}
\end{tikzpicture}%
}

\newcommand{\fourloopgluonselfenergy}[1][5.2cm]{%
  \begin{minipage}{#1}%
    \centering
    \begin{tikzpicture}
  \begin{feynman}
    \vertex (gin)  at (-1.3, 0);
    \vertex (gout) at ( 5.7, 0);
    \vertex (ga1) at (0.0,  0.0);
    \vertex (ga2) at (0.8,  1.3);
    \vertex (ga3) at (1.6,  0.0);
    \vertex (ga4) at (0.8, -1.3);
    \vertex (gb1) at (2.7,  0.0);
    \vertex (gb2) at (3.5,  1.3);
    \vertex (gb3) at (4.3,  0.0);
    \vertex (gb4) at (3.5, -1.3);
    \diagram* {
      (gin) -- [gluon, momentum'=\(q\)] (ga1),
      (gb3) -- [gluon, momentum'=\(q\)] (gout),
      (ga1) -- [plain, thick] (ga2) -- [plain, thick] (ga3)
            -- [plain, thick] (ga4) -- [plain, thick] (ga1),
      (gb1) -- [plain, thick] (gb2) -- [plain, thick] (gb3)
            -- [plain, thick] (gb4) -- [plain, thick] (gb1),
      (ga2) -- [gluon] (gb2),
      (ga3) -- [gluon] (gb1),
      (ga4) -- [gluon] (gb4),
    };
  \end{feynman}
    \end{tikzpicture}%
  \end{minipage}%
}

\newcommand{\fourloopquarkselfenergy}[1][5.2cm]{%
  \begin{minipage}{#1}%
    \centering
    \begin{tikzpicture}
  \begin{feynman}
    \vertex (qin)  at (-1.2, 0);
    \vertex (qout) at ( 5.6, 0);
    \vertex (qa1) at (0.0,  0.00);
    \vertex (qa2) at (1.3,  1.55);
    \vertex (qa3) at (1.3,  0.25);
    \vertex (qa4) at (1.3, -1.55);
    \vertex (qb2) at (3.1,  1.55);
    \vertex (qb1) at (3.1,  0.25);
    \vertex (qb4) at (3.1, -1.55);
    \vertex (qb3) at (4.4,  0.00);
    \diagram* {
      (qin) -- [fermion, thick, momentum'=\(q\)] (qa1),
      (qa1) -- [fermion, thick] (qa2),
      (qa2) -- [fermion, thick] (qb2),
      (qb2) -- [fermion, thick] (qb3),
      (qb3) -- [fermion, thick, momentum'=\(q\)] (qout),
      (qa3) -- [plain, thick] (qa4),
      (qa3) -- [plain, thick] (qb1),
      (qb1) -- [plain, thick] (qb4),
      (qa4) -- [plain, thick] (qb4),
      (qa2) -- [gluon] (qa3),
      (qa4) -- [gluon] (qa1),
      (qb1) -- [gluon] (qb2),
      (qb3) -- [gluon] (qb4),
    };
  \end{feynman}
    \end{tikzpicture}%
  \end{minipage}%
}

\begin{document}
\title{Dimensional Reduction Reloaded}
\author{Mrigankamauli Chakraborty} \email{mrigankamauli.chakraborty@desy.de}
\author{Sven-Olaf Moch}%
 \email{sven-olaf.moch@desy.de}
\affiliation{%
II. Institute for Theoretical Physics,  Universität Hamburg \\
Luruper Chaussee 149, 22761 Hamburg, Germany
}%

\date{\today}

\begin{abstract}
We present a formalism for dimensional reduction that preserves gauge and chiral symmetries simultaneously by regularizing loop integrals while evaluating Dirac traces and gauge bosons in exact integer dimensions.
We argue that this approach resolves the $\gamma_5$ problem without symmetry-restoring finite counterterms.
As a test, we compute the four-loop contribution to the  $\mathcal{N}=2$ super Yang--Mills $\beta$-function from the different gauge and Yukawa interaction vertices and find that it vanishes, as predicted.
This calculation was previously obstructed by the $\gamma_5$ problem with reading-point ambiguities. 
No such ambiguities arise in our formalism.
The formalism developed here is independent of supersymmetric structures and should therefore apply more generally to chiral gauge theories, at least for Feynman diagrams free of axial anomalies.
We also discuss diagrams exhibiting a genuine axial anomaly.
\end{abstract}

\maketitle

\section{Introduction}

Dimensional regularization (DREG)~\cite{tHooft:1972tcz,Bollini:1972ui}, which
analytically continues a theory to a non-integer $d=4-2\eps$ of spacetime dimensions, is the standard framework for higher-order calculations in quantum electrodynamics (QED),
quantum chromodynamics (QCD) and the electroweak sector of the Standard Model (SM). 
A comprehensive introduction can be found in~\cite{collins1984renormalization}.
DREG is a powerful tool for multi-loop computations: it extends loop integrals and Dirac algebra to $d$ dimensions while preserving gauge invariance in vector-like theories. 
Its application to chiral theories, however, requires special care because of the intrinsically four-dimensional nature of $\gamma_5$.
The underlying difficulty is that a fully anticommuting $\gamma_5$ cannot be consistently reconciled with the $d$-dimensional Dirac algebra for $d\neq 4$. 
At the same time, anticommutativity is a defining property of $\gamma_5$ in four dimensions, where it provides the basis for defining spinor helicity and implementing chiral symmetries in quantum field theory (QFT). 

This inconsistency poses challenges for the calculation of electroweak corrections in the SM, helicity-dependent observables in QCD, and quantities involving axial currents or supersymmetry (SUSY).
The situation is further complicated by the axial anomaly, which manifests itself as a quantum contribution to the divergence of the flavor-singlet axial-vector current~\cite{Adler:1969gk,Bell:1969ts}.
The anomaly is entirely determined by its one-loop contribution, with the absence of higher-order corrections guaranteed by the Adler--Bardeen theorem~\cite{Adler:1969er}.
An anticommuting prescription for $\gamma_5$, combined with the usual properties of Dirac traces and invariance of loop integrals under arbitrary shifts of the loop momentum, fails to reproduce this anomaly consistently. 

The $\gamma_5$ inconsistency has been tackled in the literature with multiple approaches, 
all of which introduce chirality breaking in the subleading orders of $\eps$, which are then fixed with symmetry-restoring finite counterterms.
The most widely used schemes include naive DREG, which assumes an anticommuting $\gamma_5$ \cite{Chanowitz:1979zu,Buras:1989xd},
the Breitenlohner--Maison--'t~Hooft--Veltman (BMHV) prescription~\cite{tHooft:1972tcz,Breitenlohner:1977hr}, which distinguishes
four-dimensional and $(d-4)$-dimensional components of the Dirac algebra,
and the so-called reading-point method for the evaluation of Dirac traces~\cite{Korner:1991sx}.
The Larin scheme, developed in~\cite{Larin:1991tj,Larin:1993tq,Zijlstra:1992kj} on the basis of~\cite{Akyeampong:1973xi}, is closely related to the BMHV scheme.
It implements the BMHV scheme through a $d$-dimensional representation of axial currents, but avoids complicating the loop integrals.
For this reason, it has been used in nearly all higher-order calculations in
the SM and QCD, see, e.g.,~\cite{Ahmed:2021spj,Chen:2021gxv,Pati:2026upt}.

However, this symmetry-restoration approach faces significant challenges, both in terms of computational feasibility and practical applicability.
A prominent example is the four-loop renormalization of the SM~\cite{Davies:2019onf}, where prescriptions such as naive DREG with an anticommuting $\gamma_5$ and the Larin scheme give rise to reading-point ambiguities: the results depend on the starting point of the Dirac traces, reflecting the loss of cyclicity~\cite{Bednyakov:2015ooa}.

The Larin scheme, although successfully applied to calculations involving axial currents, relies on suitable Ward identities to relate chiral contributions to their non-chiral counterparts, for instance, diagrams involving axial-vector currents to those involving vector currents. Such identities, with the Weyl consistency conditions~\cite{Poole:2019txl,Poole:2019kcm} providing one example, are not generally available in the SM. The BMHV scheme, in contrast, provides a consistent framework for treating chiral gauge theories, but its practical implementation leads to a substantial proliferation of terms, making even two-loop calculations highly non-trivial, see, e.g.,~\cite{Belusca-Maito:2023wah}.

In this article, we develop a formalism that avoids the breakdown of chirality at its origin.
The central observation underlying our approach is that ultraviolet divergences arise from loop integrations, not from the Dirac algebra itself. 
This motivates a regularization scheme in which Dirac traces are evaluated in an exact integer dimension, while only the loop integrals are continued to non-integer dimensions. 
The basic idea is not new: it is embodied in dimensional reduction (DRED), introduced in~\cite{Siegel:1979wq} and originally developed as a regularization scheme for supersymmetric theories,
cf.\ \cite{Jones:2012gfa} for a review.

The conventional implementation of DRED, however, is not without subtleties. 
In particular, the treatment of Levi-Civita tensors can introduce inconsistencies that potentially violate SUSY. 
We have shown~\cite{Chakraborty:2026hdv} that violations of SUSY previously observed in DRED up to three-loop order in perturbative QFT can be traced back to inconsistencies in the treatment of $\gamma_5$. 
Nevertheless, conventional DRED (cDRED) still fails at four loops, where \neqt supersymmetric Yang--Mills (SYM) theory exhibits a violation of SUSY. Moreover, this violation is driven by precisely the same class of $\gamma_5$-dependent diagrams that gives rise to the aforementioned difficulties in the four-loop renormalization of the SM.

In this article, we identify the underlying problem in cDRED and demonstrate how a consistent implementation of DRED, based on exact four-dimensional Dirac matrices, ensures that Dirac traces depend on the integer dimension $D=4$ rather than on the regularization dimension $d=4-2\eps$. This eliminates the $\gamma_5$ inconsistencies associated with $d$-dimensional Dirac traces. We therefore refer to this approach as integer DRED (iDRED), which keeps the Dirac algebra strictly in integer dimensions. 
The Feynman integrals themselves remain dimensionally regularized in $d=4-2\eps$.

As a stringent test of the iDRED formalism, we have performed the complete four-loop renormalization of \neqt SYM, addressing a longstanding $\gamma_5$ problem that has remained unresolved in the literature. 
Conventional approaches yield ambiguous results due to their dependence on the choice of reading point in the evaluation of Dirac traces. A partial renormalization was recently performed in~\cite{Bezuglov:2026kdh}, exploiting a convenient choice of reading point for the gauge propagator identified in~\cite{Bednyakov:2015ooa}. However, this approach cannot be extended to the renormalization of the interaction vertices, in particular the Yukawa vertex, for which no analogous convenient reading point is known. 
By contrast, applying iDRED to the four-loop diagrams yields unambiguous results, entirely free of reading-point dependence. 
In particular, we find that the four-loop contributions to the $\beta$-functions extracted independently from the ghost-gauge ($ccg$), gaugino-gauge ($ffg$), and Yukawa ($ffs$) vertices all vanish: $\beta^{(4)}_{ccg}=\beta^{(4)}_{ffg}=\beta^{(4)}_{ffs} = 0$.
This result is consistent with the Novikov--Shifman--Vainshtein--Zakharov (NSVZ) $\beta$-function~\cite{Novikov:1983uc}, which is one-loop exact.

The direct restoration of SUSY in iDRED, without the need for any finite renormalization, demonstrates that gauge and chiral symmetries can be preserved simultaneously within this framework. Since the definition of iDRED does not rely on any SUSY-specific assumptions, it is equally applicable to chiral QFTs. In particular, iDRED consistently handles non-anomalous chiral symmetries, which account for the majority of $\gamma_5$ problems encountered in the literature. 
As an explicit example, we check up to three loops that the flavor non-singlet axial current in QCD requires no finite renormalization in iDRED.

The situation is different for anomalous chiral symmetries. In particular, the axial anomaly cannot be reproduced by a regularization that combines an anticommuting $\gamma_5$ with invariance of dimensionally regularized loop integrals under arbitrary loop-momentum shifts~\cite{Adler:1969er,Adler:1969gk,Gerstein:1969cx}. We demonstrate this obstruction diagrammatically within iDRED. We then calculate the corresponding axial anomaly directly in iDRED using the path-integral approach of Fujikawa~\cite{Fujikawa:1979ay,Fujikawa:1980eg} and introduce a heat-kernel regularization for the anomalous diagrams.

The article is organized as follows. 
In Sec.~\ref{sec:stage}, we briefly review the relevant background and introduce the necessary notation. 
In Sec.~\ref{sec:no-split}, we develop the mathematical foundations of iDRED as a procedure applicable to individual Feynman diagrams. We identify the inconsistencies of cDRED with the diagrammatic DRED identities in complex dimensions. We then discuss the subtleties associated with renormalization and establish a consistent definition of Levi-Civita identities in complex dimensions.
In Sec.~\ref{sec:mteverest}, we apply iDRED to \neqt SYM and demonstrate that it yields fully SUSY-consistent results at four loops, a calculation previously considered unachievable with conventional methods.
Finally, in Sec.~\ref{sec:axial-cu}, we investigate applications of iDRED to non-singlet axial-vector currents. We verify the relevant Ward identities and current conservation up to three loops by direct calculation, without requiring finite renormalization. We also address the treatment of the axial anomaly within iDRED.
We conclude in Sec.~\ref{sec:glorious-conclusion} with a summary and an outlook on future work. Additional technical details are collected 
in Appendices~\ref{app:tr}, \ref{app:weylcc}, and \ref{app:4loop-CTs-xi}.

\section{Setting the Stage}\label{sec:stage}

In DREG, all objects carrying Lorentz indices are continued to $d=4-2\eps$ dimensions. 
This includes loop and external momenta, gauge fields, derivatives, the metric tensor $g^{\mu\nu}$, and the Dirac matrices $\gamma^\mu$, with the corresponding Clifford algebra defined in $d$ dimensions. 
Consequently, Lorentz contractions and tensor identities are also understood in $d$ dimensions. 
However, the extension of DREG to chiral theories that arise only in even $2n$ dimensions ($n \in \mathbb{N}$) is obstructed by the chirality matrix $\gamma_*$ of that dimension, as it is an intrinsically $2n$-dimensional object.
In $d\neq2n$ dimensions, the following three requirements,
\begin{itemize}
    \item[(i)] $\{\gamma_\ast,\gamma^\mu\}=0$ for all $\mu$,
    \item[(ii)] cyclicity of the Dirac trace,
    \item[(iii)] $\operatorname{Tr}(\gamma_*\gamma^{\mu_1}\ldots\gamma^{\mu_{2n}})\neq0$\, ,
\end{itemize}
are mutually incompatible. Indeed, conditions (i) and (ii) together imply
\begin{equation}\label{eq:disc}
    (d-2n)\operatorname{Tr}(\gamma_\ast\gamma^{\mu_1}\ldots\gamma^{\mu_{2n}})=0\, ,
\end{equation}
which is incompatible with condition (iii). 
Thus, the trace identity changes discontinuously between $d\neq2n$ and $d=2n$, obstructing a consistent implementation of $\gamma_*$ in DREG. 
In odd-dimensional theories, a similar inconsistency arises. The Dirac matrices in $2n+1$ dimensions can be constructed from those in $2n$ dimensions by identifying $\gamma_*$ with the additional $(2n+1)$-th Dirac matrix. Consequently, the discrepancy expressed in Eq.~\eqref{eq:disc} also manifests itself in traces involving an odd number of Dirac matrices, which need not vanish in odd dimensions.
In the remainder of this section, we therefore restrict our discussion to four-dimensional theories.

For supersymmetric gauge theories, dimensional continuation also breaks SUSY already at the level of the regularized action, for two reasons. 
First, the numbers of bosonic and fermionic degrees of freedom no longer match: a $d$-dimensional gauge field has $d-2=2-2\eps$ physical polarizations, whereas its superpartner, the gaugino, still has two.
Second, the invariance of the \neqa SYM action relies on the four-dimensional Fierz (completeness) relation for $\sigma_\mu\otimes\bar\sigma_\mu$. 
This relation no longer holds when the index $\mu$ is continued to $d$ dimensions. 
In principle, SUSY can be restored by finite counterterms, in complete analogy with the BMHV treatment of chiral symmetry. 
In practice, however, one prefers a regularization that preserves SUSY as far as possible, which is DRED.

\subsection{Conventional DRED}\label{sec:cdred}
DRED is naturally defined for integer dimensions.
For example, \neqo SYM theories in $D=6$ and $D=10$ can be dimensionally reduced to four dimensions, yielding the \neqt and \neqf SYM theories, respectively.
The use of DRED as a regularization procedure was proposed by Siegel~\cite{Siegel:1979wq} and subsequently applied to supersymmetric and non-supersymmetric gauge theories~\cite{Capper:1979ns}.
In DRED, the four-dimensional spacetime is formally split into a $d$-dimensional subspace and an evanescent $2\eps$-dimensional complement, with $d=4-2\eps$. 
The spacetime and momentum integrals are continued to $d$ dimensions, while the field and spinor structures, including the Dirac (or $\sigma$) matrices, are kept formally four-dimensional. 

An inconsistency in Siegel's original formulation was subsequently pointed out in~\cite{Siegel:1980qs}. 
In particular, his formalism imposes the following three identities:
\begin{gather}
  \underline{\epsilon_{\mu\nu\rho\sigma}\epsilon_{\tilde\imath\tilde\jmath\tilde k\tilde l}=0}\;,
  \nonumber\\
  \epsilon_{\mu\nu\rho\sigma}\epsilon_{\mu\nu\rho\sigma}
  =d(d-1)(d-2)(d-3)\;,\nonumber \\
  \epsilon_{\tilde\imath\tilde\jmath\tilde k\tilde l}
  \epsilon_{\tilde\imath\tilde\jmath\tilde k\tilde l}
  =(4-d)(3-d)(2-d)(1-d)\;.
  \label{eq:siegel-contractions}
\end{gather}
Here, $\mu,\nu,\rho,\sigma$ denote indices in the $d$-dimensional spacetime subspace, whereas $\tilde\imath,\tilde\jmath,\tilde k,\tilde l$ label the evanescent $2\eps$-dimensional complement. 
The inconsistency becomes apparent by contracting the underlined identity with itself.
Using the remaining two identities, this contraction implies that the three identities in Eq.~\eqref{eq:siegel-contractions} can hold simultaneously only for $d=0,1,2,3,4$, but not for generic non-integer $d$.

A mathematically consistent formulation of DRED was suggested in \cite{Stockinger:2005gx}, with two formal
vector spaces of infinite dimension, a quasi-four-dimensional space, Q4S, and a quasi-$d$-dimensional subspace of it, Q$d$S,
see also~\cite{Avdeev:1982xy} for first attempts.
The Euclidean metric of Q4S splits into orthogonal parts,
\begin{equation}
  \begin{gathered}
  g^{(4)}_{MN}=g^{(d)}_{MN}+g^{(n_\eps)}_{MN},\qquad
  {g^{(d)}_{MN}\,g^{(n_\eps)}_{NP}=0}\;,\\
  g^{(4)}_{MM}=4,\qquad g^{(d)}_{MM}=d,\qquad
  g^{(n_\eps)}_{MM}=n_\eps\equiv4-d=2\eps\, ,
  \end{gathered}
  \label{eq:dred-metric}
\end{equation}
where capital indices $M,N,\dots$ refer to Q4S, $\mu,\nu$ denote Q$d$S components and $\tilde\imath,\tilde\jmath$ the $n_\eps=2\eps$ remaining ones.
In practice the rules of the scheme are as follows:
\begin{itemize}
  \item[--] Loop and external momenta live in Q$d$S:
  $k_M=g^{(d)}_{MN}k_N$, hence $k_{\tilde\imath}=0$ and
  $\partial_{\tilde\imath}=0$.
  \item[--] The Dirac algebra is the Q4S algebra,
  $\{\gamma_M,\gamma_N\}=2g^{(4)}_{MN}$ and $\gamma_M\gamma_M=4$, and
  similarly for $\sigma_M$ and $\bar\sigma_M$.
  \item[--] Tensor loop integrals produce the Q$d$S metric $g^{(d)}_{MN}$, never
  $g^{(4)}_{MN}$. When such a metric is contracted with a Q4S object it
  projects onto Q$d$S, for example
  $g^{(d)}_{MN}\gamma_M\gamma_N=d$, while $g^{(4)}_{MN}\gamma_M\gamma_N=4$.
\end{itemize}
Apart from the treatment of external states, keeping the two metrics apart is the whole difference from DREG: replacing every $g^{(4)}_{MN}$ by $g^{(d)}_{MN}$ turns a DRED calculation into a DREG one.
We refer to this conventional prescription, as used in the literature, as cDRED.

The evanescent components of the gauge field transform as scalars under $d$-dimensional Lorentz transformations. 
They are therefore referred to as evanescent scalars.
An implementation of cDRED in terms of a dimensionally reduced Lagrangian was formulated in~\cite{Capper:1979ns,Jack:1993ws}:
\begin{equation}
\mathcal{L}_{\text{cDRED}} := \mathcal{L}(\{\lambda_B\}) + \mathcal{L}_E(\{\lambda_B\},\{(\lambda_E)_B\})\,,
\label{eq:2.1}
\end{equation}
where $\{\lambda_B\}$ denotes the set of bare fields and couplings of the original theory (the subscript $B$ indicates bare quantities). 
The Lagrangian $\mathcal{L}(\{\lambda_B\})$ contains the interactions of the original theory, expressed in terms of the $d$-dimensional vector fields and the corresponding Dirac algebra. 
The additional term $\mathcal{L}_E$ collects the interactions involving evanescent scalars, with $\{(\lambda_E)_B\}$ denoting the corresponding set of bare fields and couplings.

The couplings associated with the evanescent interactions are treated as independent parameters under renormalization, since in a general non-supersymmetric theory there is no symmetry requiring their counterterms to coincide with those of the corresponding interactions in the original theory. 
This property was quite crucial in removing the problems associated with unitarity (cf.~\cite{vanDamme:1985}) and establishing that cDRED applies to non-SUSY theories, see \cite{Capper:1979ns,Jack:1993ws,Jack:1994bn}.
At tree level, however, the evanescent couplings are fixed by the corresponding couplings of the original theory, as dictated by the DRED procedure.

It was shown~\cite{Stockinger:2005gx} that, for SYM theories, this Lagrangian is not invariant under SUSY. 
This failure is associated with the $\gamma_5$ problem discussed below in Sec.~\ref{sec:mteverest}. 
The same implementation has also been applied to calculations in non-supersymmetric theories, in particular QCD; see, e.g.,~\cite{Jack:1994bn,Harlander:2006xq}.

\subsection{The BMHV Scheme}\label{sec:bmhv}
In the BMHV scheme~\cite{tHooft:1972tcz,Breitenlohner:1977hr}, the $d$-dimensional space, with $d=4-2\eps$, is formally split into a four-dimensional subspace and a $(d-4)$-dimensional, evanescent subspace. Accordingly, the metric decomposes as
\begin{equation}
\begin{aligned}
  g^{\mu\nu}=\bar g^{\mu\nu}+\hat g^{\mu\nu}\, ,\qquad
  \bar g^{\mu\nu}\hat g_{\nu\rho}=0\, ,\\
  \bar g^\mu{}_\mu=4\, ,\qquad
  \hat g^\mu{}_\mu=d-4=-2\eps\, ,
  \label{eq:bmhv-metric}
\end{aligned}
\end{equation}
where $\bar g^{\mu\nu}$ and $\hat g^{\mu\nu}$ project onto the four-dimensional and evanescent subspaces, respectively. Every vector, momentum and Dirac matrix inherits the same decomposition,
\begin{equation}
  \label{eq:bmhv-mom}
  k^\mu=\bar k^\mu+\hat k^\mu\, ,\qquad
  \gamma^\mu=\bar\gamma^\mu+\hat\gamma^\mu\, ,
\end{equation}
with $\{\gamma^\mu,\gamma^\nu\}=2g^{\mu\nu}$, implying $\{\bar\gamma^\mu,\hat\gamma^\nu\}=0$.
The matrix $\gamma_5$ is defined in terms of the purely four-dimensional Levi-Civita symbol:
\begin{equation}
\begin{aligned}
  \gamma_5=\frac{i}{4!}\,\epsilon_{\mu\nu\rho\sigma}\, \gamma^\mu\gamma^\nu\gamma^\rho\gamma^\sigma \, ,
  \\
  \epsilon_{\mu_1\mu_2\mu_3\mu_4}\, \epsilon^{\nu_1\nu_2\nu_3\nu_4}=-\det\big(\bar g_{\mu_i}{}^{\nu_j}\big)\, .
  \label{eq:bmhv-g5}
\end{aligned}
\end{equation}
Consequently, the Levi-Civita symbol only contracts with the four-dimensional components of tensors, such that $\epsilon_{\mu\nu\rho\sigma}\hat g^{\sigma\tau}=0$.
This gives the algebra
\begin{equation}
\begin{aligned}
  \{\gamma_5,\bar\gamma^\mu\}=0\, ,\qquad
  [\gamma_5,\hat\gamma^\mu]=0\, ,\\
  \{\gamma_5,\gamma^\mu\}=2\,\hat\gamma^\mu\gamma_5\, ,\qquad
  \gamma_5^2=1\, .
  \label{eq:bmhv-algebra}
\end{aligned}
\end{equation}
The Dirac trace remains cyclic, and $\operatorname{Tr}(\gamma_5\gamma^\mu\gamma^\nu\gamma^\rho\gamma^\sigma)$ is non-vanishing and proportional to $\epsilon^{\mu\nu\rho\sigma}$.
The consistency of this prescription has been established: DREG, combined with minimal subtraction and the subsequent limit $d\to 4$, yields a renormalized theory that satisfies the Bogoliubov--Parasiuk--Hepp--Zimmermann (BPHZ) structure. 
Furthermore, the regularized quantum action principle holds to all orders~\cite{Breitenlohner:1977hr,Breitenlohner:1975hg,Breitenlohner:1976te}.

Anticommutation fails only by evanescent terms, but these are multiplied by $1/\eps$ poles in divergent loops and therefore produce finite, four-dimensional remnants even in the limit $\eps\to 0$ \cite{Martin:1999cc,Belusca-Maito:2020ala,Jegerlehner:2000dz}.  
This results in symmetry breaking even in the four-dimensional limit, which is inconsistent with the symmetry of the four-dimensional theory. 
It was shown in \cite{Martin:1999cc,Belusca-Maito:2020ala,Sanchez-Ruiz:2002pcf,Belusca-Maito:2023wah,Piguet:1995er} that the broken Ward identities can, however, be restored with symmetry-restoring finite
counterterms in addition to the singular ultraviolet counterterms, via the  regularized quantum action
principle~\cite{Lowenstein:1971vf,Lam:1972mb,Breitenlohner:1977hr,Bonneau:1980zp} for the dimensionally regularized effective action. With these symmetry-restoring counterterms, 
the symmetry in the $\eps\to 0$ limit is restored and accurate results for the physical 
observables are obtained, see, e.g., \cite{Belusca-Maito:2021lnk,Stockinger:2023ndm,Kuhler:2025znv}.

\subsection{The Larin Scheme}\label{sec:larin}
We briefly illustrate the Larin prescription using axial currents as an example. 
For $n_f$ massless Dirac fermions $\psi$ with flavor generators $t^a$, one can distinguish non-singlet and singlet chiral transformations,
\begin{align}
    \psi_k&\to e^{i\alpha\gamma_5t^a_{kl}}\psi_l\, ,
    \label{eq:non-sing-sym}\\
    \psi_k&\to e^{i\alpha\gamma_5}\psi_k\, ,
    \label{eq:sing-sym}
\end{align}
where $k$ denotes the fermion flavor index. These transformations give rise to the non-singlet and singlet axial currents,
\begin{equation}
  J^{5,{\rm ns}}_\mu=\bar\psi\gamma_\mu\gamma_5t^a\psi\, ,\qquad
  J^{5,{\rm s}}_\mu=\bar\psi\gamma_\mu\gamma_5\psi\, .
  \label{eq:larin-vector}
\end{equation}
While the non-singlet axial currents are conserved at the quantum level for traceless flavor generators $t^a$, the divergence of the singlet axial current acquires the axial anomaly~\cite{Adler:1969gk,Bell:1969ts,Adler:1969er}.
Its anomalous Ward identity takes the form
\begin{equation}
    \partial^\lambda J^{5,{\rm s}}_\lambda
    \,\propto\, F_{\mu\nu}\widetilde F^{\mu\nu}\, ,
\end{equation}
where $F_{\mu\nu}$ is the field-strength tensor of the corresponding gauge field and $\widetilde F^{\mu\nu}$ its dual.

Unlike BMHV, the Larin prescription is not a regularization scheme defined by a separate quantum action. 
Rather, it specifies how $\gamma_5$-dependent structures are evaluated within DREG. 
As discussed in Sec.~\ref{sec:bmhv}, the lack of a fully anticommuting definition of $\gamma_5$ in $d=4-2\eps$ dimensions leads to violations of chiral Ward identities in the regularized theory. These violations arise from differences between the $d$-dimensional continuation of chiral structures and their desired four-dimensional counterparts. 
Although such differences can be of subleading order in $\eps$, they can contribute to finite terms when multiplied by ultraviolet poles.

The Larin prescription~\cite{Larin:1993tq} provides a practical way of treating these structures and determining the required finite renormalizations. 
It starts from the 't~Hooft--Veltman definition of $\gamma_5$ in Eq.~\eqref{eq:bmhv-g5}. The axial current is represented by the symmetrized expression $\frac12\bar\psi(\gamma_\mu\gamma_5-\gamma_5\gamma_\mu)t^a\psi$, which can be rewritten in terms of the four-dimensional Levi-Civita tensor as~\cite{Larin:1993tq,Akyeampong:1973xi}
\begin{equation}
\begin{aligned}
  J^{5,{\rm ns}}_\mu&=\frac{i}{3!}\,\epsilon_{\mu\nu_1\nu_2\nu_3}\,
  \bar\psi\gamma^{\nu_1}\gamma^{\nu_2}\gamma^{\nu_3}t^a\psi\, ,\\
  J^{5,{\rm s}}_\mu&=\frac{i}{3!}\,\epsilon_{\mu\nu_1\nu_2\nu_3}\,
  \bar\psi\gamma^{\nu_1}\gamma^{\nu_2}\gamma^{\nu_3}\psi\, .
\end{aligned}
  \label{eq:larin-axial}
\end{equation}
The resulting minimally subtracted operators require additional finite renormalization factors $Z_5^{{\rm ns}}$ and $Z_5^{{\rm s}}$ to restore the appropriate four-dimensional Ward identities.
These factors are determined by imposing suitable chiral Ward identities, typically relating a chiral amplitude to a corresponding non-chiral one. With a systematic choice of reading points, this procedure yields universal finite renormalization constants that can be applied to restore the relevant chiral Ward identities. 
For axial currents, the position of the current insertion provides a natural choice of reading point. The finite renormalization constants have been computed to high perturbative orders for both non-singlet and singlet axial currents; see, e.g.,~\cite{Larin:1991tj,Larin:1993tq}.

When the required Ward identities are available, the Larin prescription is computationally much more practical than BMHV, particularly for calculations involving axial currents in vector-like gauge theories.
Examples of suitable identities include the relation between non-singlet axial and vector currents, and the Adler--Bell--Jackiw (ABJ) form of the divergence of the singlet axial current. 
However, the applicability of the prescription is limited by its reliance on such identities. 
If no suitable Ward identity is available to constrain the chiral contribution, or if it cannot be related to a corresponding non-chiral one, the prescription does not by itself resolve the ambiguity in the finite renormalization. 
This limitation becomes particularly relevant for the four-loop $\gamma_5$ ambiguities encountered in the Standard Model~\cite{Bednyakov:2015ooa,Davies:2019onf} and in \neqt SYM~\cite{Chakraborty:2026hdv,Bezuglov:2026kdh}, where no corresponding Ward identity is available to relate the problematic chiral contributions to non-chiral ones.

\subsection{Renormalization with the $R$-Operation}\label{sec:bphz}

The usual approach to renormalization is to express field and coupling renormalizations in terms of a multiplicatively renormalized Lagrangian. Even when fields or operators mix under renormalization, this can still be achieved by introducing renormalization $Z$-matrices instead of numerical $Z$-factors.

However, multiplicative renormalization is a special way of organizing the counterterms generated by the more general BPHZ $R$-operation~\cite{Bogoliubov:1957,Hepp:1966,Zimmermann:1969}, which can be applied to individual Feynman diagrams. The Connes--Kreimer Hopf-algebraic formulation of renormalization~\cite{Kreimer:1997dp,Connes:1998,Connes:1999yr} provides a mathematically rigorous framework for this operation. In this formulation, the $R$-operation is a linear map from the algebra of Feynman graphs to Laurent series in the regularization parameter, which in our case is $\eps$ of DREG. It can be expressed schematically as
\begin{equation}
    R(\Gamma)
    =
    \sum_{\gamma\subseteq\Gamma}
    Z(\gamma)\,\ast\,\Gamma/\gamma\, ,
\end{equation}
where $\Gamma$ is the Feynman graph to be renormalized, and the sum runs over the admissible divergent subgraphs, including the empty graph and $\Gamma$ itself. More precisely, the subgraphs entering the sum are disjoint unions of superficially ultraviolet-divergent one-particle-irreducible (1PI) subgraphs, as specified by the corresponding forest formula. The graph $\Gamma/\gamma$ is obtained by contracting each component of $\gamma$ to a point, and $\ast$ denotes the corresponding insertion or convolution product. The map $Z$ assigns to each graph its ultraviolet counterterm, recursively defined by
\begin{equation}\label{eq:r-counterterm}
     Z(\Gamma)
     =
     -K\left[
     \sum_{\mu\subsetneq\Gamma}
     Z(\mu)\,\ast\,\Gamma/\mu
     \right]\, ,
\end{equation}
where the sum runs over the admissible proper divergent subgraphs of $\Gamma$, including the empty graph but excluding $\Gamma$ itself. The operator $K$ is a Rota--Baxter operator which, in the minimal-subtraction scheme considered here, projects a Laurent series in $\eps$ onto its pole part.

The BPHZ and Connes--Kreimer formulations express the same underlying renormalization procedure, see also~\cite{Connes:1999yr,Connes:2000fe}.
In particular, the maps $R$ and $Z$, extended linearly to combinations of Feynman graphs or integrals, have the following properties:
\begin{itemize}
    \item[(i)] Both $R$ and $Z$ are linear maps.
    \item[(ii)] $R(X)$ is free of ultraviolet poles as $\eps\to0$, for any linear combination $X$ of ultraviolet-divergent Feynman integrals. Here and below, we assume that infrared divergences are absent or have been treated separately.
    \item[(iii)] $Z(X)$ is local: its dependence on external momenta and masses is polynomial, with a degree bounded by the superficial degree of divergence of the corresponding graph.
\end{itemize}

The $R$-operation can be applied directly to the Feynman graphs contributing to the 1PI correlators of local operators. Let
$\mathcal{O}^{\mu_1\ldots\mu_n}_{\alpha_1\ldots\dot\alpha_k}$
be a local operator, polynomial in the fields and their derivatives, with open Lorentz and spinor indices. This includes, in particular, the kinetic and interaction operators appearing in the Lagrangian. Its bare 1PI correlator can be decomposed into a sum of tensor structures,
\begin{equation}\label{eq:bare-gen}
    \left\langle
    \int d^dx\,
    \mathcal{O}^{\mu_1\ldots\mu_n}_{\alpha_1\ldots\dot\alpha_k}(x)
    \right\rangle^{\mathrm{bare}}_{\mathrm{1PI}}
    =
    \sum_i
    {t_i}^{\mu_1\ldots\mu_n}_{\alpha_1\ldots\dot\alpha_k}
    \,\mathcal{F}^{\mathrm{bare}}_i\, .
\end{equation}
Here, the $t_i$ are the tensor structures in an orthogonal basis and the $\mathcal{F}^{\mathrm{bare}}_i$ are the corresponding \emph{form factors} obtained from the tensor reduction, and are hence linear combinations of scalar integrals. In a renormalizable theory, only a finite set of independent tensor structures is required for a given operator.

The renormalized correlator is then obtained by applying $R$ and using its linearity property:
\begin{eqnarray}\label{eq:renorm-gen}
    &R\!\!&\left[
    \left\langle
    \int d^dx\,
    \mathcal{O}^{\mu_1\ldots\mu_n}_{\alpha_1\ldots\dot\alpha_k}(x)
    \right\rangle^{\mathrm{bare}}_{\mathrm{1PI}}
    \right] = \\
    && \sum_iR\left[
{t_i}^{\mu_1\ldots\mu_n}_{\alpha_1\ldots\dot\alpha_k}
    \,\mathcal{F}^{\mathrm{bare}}_i
    \right]
    =\sum_i\frac{1}{c_i}
    {t_i}^{\mu_1\ldots\mu_n}_{\alpha_1\ldots\dot\alpha_k}
    \,R\!\left(c_i\mathcal{F}^{\mathrm{bare}}_i\right)\, ,
\nonumber
\end{eqnarray}
where both sides of the equation are free of ultraviolet poles as $\eps\to0$, and all the renormalized form factors $R\!\left(c_i\mathcal{F}^{\mathrm{bare}}_i\right)$ are also individually
finite. The coefficients $c_i=\tr[t_i.t_i]$ arise from commuting the $R$-operator across the tensor
structure (see \cite{Herzog:2017bjx}). 
The spacetime dependence of the operator has been kept implicit in the second expression for brevity.

Notice that renormalization by the $R$-operation does not require the introduction of a multiplicatively renormalized Lagrangian. The regularized bare correlators are renormalized directly by applying the $R$-operation to their individual form factors. The local counterterms $Z_i$ associated with the tensor structures $t_i$, obtained from Eq.~\eqref{eq:r-counterterm}, can subsequently be organized into multiplicative $Z$-factors or $Z$-matrices for the corresponding operators. Thus, multiplicative renormalization is a convenient parametrization of the counterterms, rather than a prerequisite for defining the renormalized correlators.

Since the Lagrangian itself is a local operator, polynomial in the fields and their derivatives, the same reasoning applies to it. For the regularized theory, specifying the bare Lagrangian is sufficient to define the theory and its perturbative correlators; one need not introduce a multiplicatively renormalized Lagrangian as part of the definition. The regularized amplitudes are understood as meromorphic functions of $\eps$, and their ultraviolet poles are removed by the $R$-operation.
This distinction is often implicit in DREG, where the counterterms generated by the $R$-operation can be organized into a multiplicatively renormalized Lagrangian. In the case of DRED, however, the relation between the diagrammatic counterterms and a multiplicatively renormalized Lagrangian requires particular care. As we discuss below, imposing such a multiplicative structure at the outset can obscure inconsistencies in cDRED.

The interplay between the $R$-operation and tensor structures was also studied in \cite{Bruque:2018bmy}; however, the subtleties discussed there amount to finite renormalizations and do not necessarily imply a violation of the corresponding Ward identities.

\section{Integer DRED}\label{sec:no-split}
Recall that any Feynman diagram contributing to an amplitude can be written schematically as a product of the following factors:
\begin{equation}\label{eq:schema}
\begin{aligned}
{\lefteqn{
  \mathrm{diagram} = (\text{color and flavor factors})
  }}\\
    &\times(\text{products of Dirac matrices, traced or untraced})\\
    &\times(\text{products of Kronecker deltas from gauge-boson lines})\\
    &\times(\text{a pure tensor integral})\,.
\end{aligned}
\end{equation}
Our approach is motivated by three guiding principles:
\begin{itemize}
    \item[(i)] The usual four-dimensional properties of $\gamma_5$ cannot be consistently maintained in a generic non-integer number of dimensions.
    \item[(ii)] All loop-momentum dependence, and hence the ultraviolet divergences, resides in the tensor integral. The remaining factors are algebraic structures and do not require independent regularization.
    \item[(iii)] The regularized integrals should yield amplitudes with the correct symmetries directly, without the need for a posteriori finite renormalizations.
\end{itemize}
We therefore keep the Dirac matrices and gauge fields in an exact integer number of dimensions, while analytically continuing the tensor integrals to $d$ dimensions.\footnote{Throughout this article, $D$ denotes an even integer, $d$ can take any complex value, and $n_s=D-d$.} 
This avoids the $\gamma_5$ problem while retaining the powerful techniques available for evaluating tensor integrals in complex dimensions. 
Moreover, it preserves the Fierz identities required for SUSY invariance, and thus provides a framework in which SUSY can potentially be maintained as well. In this way, the approach offers the possibility of preserving the relevant symmetries and obtaining consistent results directly from the regularized diagrams.

This prescription embodies the basic idea of DRED.
However, its conventional implementation cDRED encounters difficulties in maintaining SUSY at four-loop order for an \neqt SYM theory~\cite{Chakraborty:2026hdv}. 
These difficulties are associated with the $\gamma_5$ problem.

We will show in the following that DRED can be applied directly to individual Feynman diagrams, and that this diagrammatic implementation is not equivalent to cDRED. 
We first establish that the diagrammatic application of DRED is equivalent to the 
split-Lagrangian formulation $\mathcal{L}+\mathcal{L}_E$ of cDRED in
Eq.~\eqref{eq:2.1} in integer dimensions.
We then show explicitly how this equivalence breaks down in complex dimensions, demonstrating that merely adding evanescent scalars to the Lagrangian does not, in general, reproduce the result of carrying out DRED at the level of individual diagrams.

\subsection{Diagrammatic DRED}\label{sec:dred-sup-work}
We first establish that the evaluation of an arbitrary Feynman diagram can be reduced to the calculation of Dirac traces and tensor integrals. 
Consider a diagram with open Lorentz and spinor indices.
It can be decomposed into a sum of independent tensor structures,
\begin{equation}\label{eq:scalarised}
    \mathcal{I}^{M_1\ldots M_n}_{\alpha_1\ldots\alpha_k\dot\alpha_1\ldots\dot\alpha_k}
    =
    \sum_i
    {t_i}^{M_1\ldots M_n}_{\alpha_1\ldots\alpha_k\dot\alpha_1\ldots\dot\alpha_k}
    \,\mathcal{I}^i_{\mathrm{scalar}}\,,
\end{equation}
where the $t_i$ are linearly independent tensor structures and the $\mathcal{I}^i_{\mathrm{scalar}}$ are scalar coefficients. We use capital letters $M$ for Lorentz indices to indicate that they belong to the parent $D$-dimensional space.

The coefficients $\mathcal{I}^i_{\mathrm{scalar}}$ can be expressed as linear combinations of integrals whose tensor integrands are contracted with structures obtained from Dirac traces:
\begin{equation}
    \mathcal{I}^i_{\mathrm{scalar}}
    =
    \sum_j \int
    I^{ij}_{M_1\ldots M_k}\,
    T_j^{M_1\ldots M_k}\,,
\end{equation}
where $I^{ij}_{M_1\ldots M_k}$ denotes a tensor integrand and $T_j^{M_1\ldots M_k}$ is a tensor structure obtained from a Dirac trace. The decomposition into Dirac-trace structures is possible because the spinor structure of any diagram is built from products of Dirac matrices. In particular, one can expand the open spinor structures in a complete basis of the Clifford algebra and determine the corresponding coefficients by projection, using traces with a dual basis. Choosing a basis of antisymmetric Clifford grades makes this projection particularly convenient, since elements of different grades are orthogonal under the trace. Together with a suitable basis of Lorentz tensor structures, this gives a system of linear equations that determines the coefficients $\mathcal{I}^i_{\mathrm{scalar}}$.
Since these coefficients are expressed in terms of integrals obtained by contracting tensor integrands with Dirac-trace structures, we refer to them as scalarized integrals.

We now keep the Dirac matrices and gauge fields in $D$ dimensions, while restricting the loop momenta and their integration to a $d$-dimensional subspace. The integrand of any scalarized diagram can then be written as
\begin{equation}\label{eq:int-unsplit}
    I_{\mathrm{iDRED}}
    =
    \sum_i
    I^i(d)_{M_1\ldots M_k}\,
    T_i^{M_1\ldots M_k}(D)\,,
\end{equation}
where $I^i(d)_{M_1\ldots M_k}$ depends on the $d$-dimensional loop momenta, while $T_i^{M_1\ldots M_k}(D)$ contains the Dirac traces and gauge-field index structures and is a tensor in the $D$-dimensional space.\footnote{The open indices $M_1,\ldots,M_k$ denote only those Lorentz indices that are contracted with the tensor integrand. All other indices arising from Dirac traces and gauge-field structures are already contracted, either through internal lines or in the projection used to obtain the scalarized integrals.} Thus, the two factors depend on separate dimensions: $I^i$ carries the $d$-dimensional momentum dependence, whereas $T_i$ is determined entirely by the $D$-dimensional algebra.

In this form Eq.~\eqref{eq:int-unsplit} gives precisely the diagrammatic implementation of DRED motivated in Eq.~\eqref{eq:schema}: the momentum integrations are continued to $d$ dimensions, while the Dirac and gauge-field algebra is kept in the integer dimension $D$. We denote the resulting integrand by $I_{\mathrm{iDRED}}$ to distinguish this diagrammatic prescription from the cDRED implementation.

\subsection{Inequivalence to cDRED}\label{sec:inequ-to-dred}
For cDRED, with the Lagrangian split into $\mathcal{L}+\mathcal{L}_E$ as
in Eq.~\eqref{eq:2.1}, the bare Feynman rules for QCD or \neqa SYM theories contain the following vertices:
\begin{equation}\label{eq:split}
\begin{aligned}
    \qqg &\propto g\, \gamma^\mu_{\alpha\beta}\, \delta_{kl}\,,\\
    \qqs &\propto g\, (\gamma_*)_{\alpha\beta}\, \Sigma^m_{kl}\,.
\end{aligned}
\end{equation}
Here, $\gamma^\mu_{\alpha\beta}$ and $\Sigma^m_{kl}$ represent the Dirac and scalar-sector matrix structures in $d$ and $n_s$ dimensions, respectively. The index $\mu$ belongs to the $d$-dimensional spacetime subspace, whereas $m$ labels the complementary $n_s$-dimensional scalar directions. The matrix $\gamma_*$ denotes the chirality matrix in $d$ dimensions. We use $\alpha,\beta$ for spinor indices and $k,l$ for fermion-flavor indices. Color factors are omitted, since they are irrelevant for the present discussion.
Both vertices are proportional to the same coupling $g$, since the corresponding couplings are equal at tree level. Beyond tree level, however, their renormalization factors can differ. Since we consider only the bare theory in this section, these renormalization factors do not enter the discussion.

In the diagrammatic approach to DRED, by contrast, the gauge-boson-fermion vertex takes the form
\begin{equation}\label{eq:un-split}
    \qqg \propto g\, \Gamma^I_{AB}\,,
\end{equation}
where $\Gamma^I$ denotes a Dirac matrix in $D$ dimensions, and $A,B$ are the corresponding spinor indices.
In the following, we refer to the graphs containing the above vertex as unsplit graphs.

The analysis in Appendix~\ref{app:tr} shows diagrammatically that, for every integrand $I_{\mathrm{iDRED}}$ arising from a diagram in the diagrammatic implementation of DRED, there is a corresponding integrand $I_{\mathrm{split}{\cal L}}$ in cDRED of the form
\begin{equation}\label{eq:int-split}
    I_{\text{split}{\cal L}}
    =
    \sum_i I_i(d)^{\mu_1\ldots\mu_k}\,
    T^i_{\mu_1\ldots\mu_k}(d)\,
    F_i(n_s)\,.
\end{equation}
Here, $I_i(d)$ has the same momentum-dependent structure as the corresponding tensor integrand in Eq.~\eqref{eq:int-unsplit}, with the indices $M_i$ replaced by $d$-dimensional indices $\mu_i$. The tensors $T^i(d)$, which arise from Dirac traces and the gauge-boson structures in the split formulation, are also $d$-dimensional. The additional factors $F_i(n_s)$ arise from the evanescent scalars. Since these scalars do not carry momentum-dependent indices, but contract only among themselves, their indices are fully contracted in a scalarized integral. Consequently, they contribute only scalar factors depending on $n_s$.

Before proceeding, we introduce the following notation for Dirac traces:
\begin{align}
    \trac[\ldots] &= \tr[\ldots]\,,\\
    \trc[\ldots] &= \tr[\ldots\gamma_*]\,,
\end{align}
where the ellipses denote arbitrary products of Dirac matrices in any general dimension, and $\gamma_*$ is the chirality matrix of that dimension. 
The subscripts $\mathrm{ac}$ and $\mathrm{c}$ stand for achiral and chiral traces, respectively.

It can then be shown (see Appendix~\ref{app:tr}) that the split and
diagrammatic approaches are equivalent, $I_{\mathrm{iDRED}}=I_{\mathrm{split}{\cal L}}$, provided the following relation holds for $\mathrm{x}=\mathrm{ac},\mathrm{c}$:
\begin{align}
{\lefteqn{
  \tr_{\text{x}}\big[\Gamma^{M_1}\cdots\Gamma^{M_{2n}}\big]=}} \nonumber \\
& \sum_{p+q=2n}(-1)^{\nu}\,
\tr_{\text{x}}\big[\gamma^{\mu_1}\cdots\gamma^{\mu_p}\big] 
\tr_{\text{x}}\big[\Sigma^{m_1}\cdots\Sigma^{m_q}\big]\,.
\label{eq:x:sumtrace}
\end{align}
Here, the sum implicitly includes all possible partitions of the original index set $\{M_1,\ldots,M_{2n}\}$ into subsets of sizes $p$ and $q$. The exponent $\nu$ accounts for the signs associated with the corresponding rearrangement of the Dirac matrices. The relation is understood to hold modulo contractions: it can be used only after the indices on both sides have been contracted with the appropriate tensor structures, as is always the case for scalarized integrals. We denote this by appending $(\mathrm{mod}\;\mathcal{C})$ to an equation, where $\mathcal{C}$ denotes the contraction of the indices.
In Eq.~\eqref{eq:x:sumtrace}, the indices $\mu_j$ and $m_k$ are not new indices; they are simply the original indices $M_i$, relabeled to indicate whether they belong to the spacetime or scalar sector in the split formulation.

For positive even integer values of $d$ and $n_s$, the relation~\eqref{eq:x:sumtrace} follows from the standard decomposition of the $D$-dimensional Dirac matrices:
\begin{equation}\label{eq:dred-gamma-split}
    \Gamma^M=
    \begin{cases}
        \gamma^\mu\otimes \ide
        &\text{spacetime index}\,,\\
        \gamma_*\otimes\Sigma^m
        &\text{scalar index}\,.
    \end{cases}
\end{equation}
The relation~\eqref{eq:x:sumtrace} extends to generic complex dimensions for achiral traces, $\mathrm{x}=\mathrm{ac}$. 
This has been verified by explicit computations and underlies the successful four-loop calculations in  \neqsafe SYM theories using cDRED in \cite{Harlander:2006xq,Velizhanin:2010vw,Chakraborty:2026hdv}, as those computations only encompass achiral traces.

For chiral traces, however, the relation fails when continued to generic complex dimensions. To see this, consider $n=3$, with $D=6$, $d=4-2\eps$, and $n_s=2+2\eps$. In the sum in Eq.~\eqref{eq:x:sumtrace}, only the terms with $p=4$ and $q=2$ contribute: all other terms vanish because either the spacetime or the scalar-sector trace does not contain sufficiently many Dirac matrices to produce a non-vanishing Levi-Civita tensor. We are therefore left with
\begin{equation}\label{eq:levi-int-split}
    \epsilon_{(6)}^{M_1\ldots M_6}
    =
    (-1)^\nu\, 
    \epsilon_{(4-2\eps)}^{\mu_1\ldots\mu_4}\, 
    \epsilon_{(2+2\eps)}^{m_1m_2}\,
    \quad \moc \, ,
\end{equation}
where the subscript $r$ in $\epsilon_{(r)}$ denotes the dimension of the Kronecker deltas obtained from the corresponding Levi-Civita contraction identity. 
In Sec.~\ref{sec:no-fault} below, we show that this relation between Levi-Civita tensors and Kronecker deltas can be formally extended to arbitrary complex values of $r$.

Contracting both sides of Eq.~\eqref{eq:levi-int-split} with themselves then leads to an inconsistency:
\begin{equation}\label{eq:lol}
    \text{LHS}=6!\,,\qquad
    \text{RHS}=6!-840\,\eps-3360\,\eps^2
    +\mathcal{O}(\eps^3)\,.
\end{equation}
Thus, the relation holds in the integer-dimensional limit $\eps\to0$, but fails for generic $\eps\neq0$. This discrepancy occurs only for chiral traces and starts at subleading orders in $\eps$. Although it vanishes in the four-dimensional limit, it can contribute to finite terms when multiplied by ultraviolet poles.

This discrepancy is consistent with the four-loop observations in~\cite{Chakraborty:2026hdv}, which obstructed the renormalization of \neqt SYM using cDRED. Its origin is transparent: the split formulation involves the chirality matrices $\gamma_*$ and $\Sigma_*$ in dimensions $d$ and $n_s$, respectively. For generic complex $d$ and $n_s$, these matrices cannot be consistently defined with the usual properties of chirality matrices in even integer dimensions. We discuss this issue in more detail in Sec.~\ref{sec:no-fault}.

The inconsistency demonstrates that, for generic complex $d$ and $n_s$, $I_{\mathrm{iDRED}}\neq I_{\mathrm{split}{\cal L}}$. Hence, cDRED is not equivalent to the diagrammatic prescription in which the Dirac matrices and gauge-boson algebra are kept in $D$ dimensions while only the momentum integrals are continued to $d$ dimensions. In the next subsection, we show how this inequivalence becomes even more transparent when renormalization is taken into account.

\subsection{Renormalization in Diagrammatic DRED}\label{sec:renorm-note}
We now show that the split Lagrangian of cDRED in Eq.~\eqref{eq:2.1}, which is compatible with the multiplicatively renormalized structure of the physical theory in integer dimensions, does not in general reproduce the renormalization of dimensionally reduced diagrams in complex dimensions.

The fundamental difference between cDRED and diagrammatic DRED is between their respective vertex Feynman rules in Eqs.~\eqref{eq:split} and~\eqref{eq:un-split}. 
Hence, for this discussion, we will consider the loop corrections and the subsequent renormalization of the unsplit fermion-gauge vertex in Eq.~\eqref{eq:un-split} at an arbitrary loop order:
\begin{equation}
    V_M = \glffglabel\, ,
\end{equation}
where $q(k)$ denotes the fermion with momentum $k$, and $M$ is a $D$-dimensional Lorentz index. We suppress the fermion indices, since they are irrelevant for the following discussion. As we are only interested in the ultraviolet counterterms of the vertex, we use infrared rearrangement and set the external gauge-boson momentum to zero.

Applying the diagrammatic approach to DRED to $V_M$, following the procedure described in Sec.~\ref{sec:dred-sup-work}, gives
\begin{equation}
\label{eq:vertex-form}
    V^{\text{bare}}_M
    = \Gamma_M\mathcal{F}^{\text{bare}}_1
    +\Gamma_N\left(
       \delta^{(d)}_{NM}\mathcal{F}^{\text{bare}}_2
       +\frac{k_Nk_M}{k^2}\mathcal{F}^{\text{bare}}_3
    \right) \, ,
\end{equation}
in terms of Dirac matrices $\Gamma_M$ and indices $M,N$ in $D$ dimensions.
Here, $\delta^{(d)}_{NM}$ denotes the $d$-dimensional metric tensor embedded in the $D$-dimensional space.
It projects a $D$-dimensional index onto the subspace spanned by the loop momenta. 
In particular, since all loop momenta have support only in this subspace, $k_M=\delta^{(d)}_{MN}k_N$. The complementary projector $\delta^{(n_s)}_{MN}$ projects onto the evanescent subspace, such that
\begin{equation}
\label{eq:kronecker-deltas}
\delta^{(D)}_{MN} =\delta^{(d)}_{MN}+\delta^{(n_s)}_{MN}\, .
\end{equation}
To understand the origin of the decomposition in Eq.~\eqref{eq:vertex-form}, recall that the vertex contains an open fermion line and therefore an untraced product of an odd number of Dirac matrices. This product can be expanded in a basis of antisymmetric Clifford grades. After nullification of the external gauge-boson momentum, the loop integrals depend on a single external momentum, $k$. Their tensor reductions therefore involve only $k$ and the metric tensor, with the resulting tensor structures symmetric in pairs of indices. Since the Clifford grades are totally antisymmetric in their indices, all grades higher than one vanish upon contraction with these tensor structures. Only the grade-one contribution, consisting of a single $\Gamma$ matrix, can survive.

The open Lorentz index $M$ can then enter in two ways. It can be carried directly by the Dirac matrix, giving the term proportional to $\Gamma_M\mathcal{F}^{\text{bare}}_1$. Alternatively, it can be carried by a momentum in the numerator. Tensor reduction of the latter contribution gives the two structures proportional to $\delta^{(d)}_{NM}$ and $k_Nk_M/k^2$, with form factors $\mathcal{F}^{\text{bare}}_2$ and $\mathcal{F}^{\text{bare}}_3$, respectively.

Using the decomposition of the $D$-dimensional Kronecker delta given in Eq.~\eqref{eq:kronecker-deltas}, which is established in more detail below in Eq.~\eqref{eq:ind-alg}, we can write the diagrammatic counterterm operation~\eqref{eq:r-counterterm} acting on Eq.~\eqref{eq:vertex-form} as
\begin{equation}
\begin{aligned}
    Z(V^{\text{bare}}_M)
    ={}&\Gamma_N\delta^{(n_s)}_{NM}\,
       Z(\mathcal{F}^{\text{bare}}_1)
    \\
    &+\Gamma_N\delta^{(d)}_{NM}\,
       Z\left(\mathcal{F}^{\text{bare}}_1
       +\mathcal{F}^{\text{bare}}_2\right)
    \\
    &+\Gamma_N\frac{k_Nk_M}{k^2}\,
       Z(\mathcal{F}^{\text{bare}}_3) \, ,
\end{aligned}
\end{equation}
where the counterterm is calculated diagram by diagram using Eq.~\eqref{eq:r-counterterm}. The third term does not require a counterterm: its tensor structure is non-polynomial in the external momentum and hence cannot occur in a local ultraviolet counterterm.

For the first two terms, consider DRED from $D$ to integer dimensions $d$ and $n_s$. In this case, a suitable choice of basis allows us to identify $\Gamma_N\delta^{(d)}_{NM}$ and $\Gamma_N\delta^{(n_s)}_{NM}$ with the gauge and Yukawa vertices, respectively,
\begin{equation}\label{eq:cdred-structures}
    \gamma^\mu_{\alpha\beta}\delta_{kl}\, ,
    \qquad
    (\gamma_*)_{\alpha\beta}\Sigma^m_{kl}\, ,
\end{equation}
as defined in Eq.~\eqref{eq:split} (with fermion-flavor indices $k,l$). 
Consequently, the counterterms of the corresponding form factors can be
identified with the counterterms of these interaction terms in the split
Lagrangian. This gives rise to the multiplicatively renormalized structure of
the split Lagrangian in the physical, integer-dimensional theory. As shown in
Sec.~\ref{sec:inequ-to-dred}, this description is consistent with the
diagrammatic application of DRED in integer dimensions.
For generic complex $d$ and $n_s$, however, no analogous identification is possible: the structures $\Gamma_N\delta^{(d)}_{NM}$ and $\Gamma_N\delta^{(n_s)}_{NM}$ cannot be identified with the gauge and Yukawa vertices in Eq.~\eqref{eq:cdred-structures} respectively, since there is no analogous basis construction available in generic complex dimensions.

By assuming the split form of Eq.~\eqref{eq:2.1} to impose a multiplicatively renormalized Lagrangian on the regularized theory, cDRED makes precisely this invalid identification. The split Lagrangian therefore describes a regularized theory with $n_s=D-d$ scalar fields and multiplicatively renormalized interactions; it does not, in general, implement DRED at the diagrammatic level. 

A naive multiplicative renormalization of the form factors $\Gamma_N\delta^{(d)}_{NM}$ and $\Gamma_N\delta^{(n_s)}_{NM}$ may implicitly assume a diagonal matrix structure relating the $d$- and $n_s$-dimensional spaces. 
Such an assumption is not mathematically well-defined in complex dimensions and must therefore be treated with care. 
However, as discussed in Sec.~\ref{sec:bphz}, a multiplicative representation is not required for the renormalization of a regularized theory. Accordingly, in this article, we employ the mathematically well-defined $R$-operation to renormalize diagrams in iDRED.
In the physical limit $\eps\to0$, the usual multiplicative renormalization factors are again recovered: for instance, the structure $\Gamma_N\delta^{(d)}_{NM}$ reduces to the gauge vertex in four dimensions. The details of this procedure are laid out in Sec.~\ref{sec:prestige}.

\subsection{Kronecker Deltas in Any Dimension}
The fact that the split prescription in cDRED works for achiral traces suggests that the decomposition $D=d+n_s$ does possess a mathematically consistent formulation, at least for the tensor structures entering these traces. 
This structure is provided by the Kronecker delta: achiral traces can be expressed entirely in terms of Kronecker deltas, whose algebra admits a consistent extension to complex dimensions.

For any complex number $n$, we define an $n$-dimensional Kronecker delta as a structure $\delta^{(n)}_{IJ}$ satisfying the following minimal rules:
\begin{eqnarray}
    \delta^{(n)}_{IJ}
    &=&\delta^{(n)}_{JI}\;,\quad
    (\delta^{(n)})^{IJ}\delta^{(n)}_{JK}
    =(\delta^{(n)})^{I}{}_K\;,\quad
    (\delta^{(n)})^{I}{}_I=n\;,
    \nonumber \\
    \delta^{(n)}
    &=&\delta^{(n_1)}+\delta^{(n_2)}
    \quad,\quad \text{for } n_1+n_2=n\;.
    \label{eq:ind-alg}
\end{eqnarray}
In the second relation, the two summands are understood as mutually orthogonal projectors. 
These are precisely the rules introduced for the Q4S and Q$d$S formalisms in Eq.~\eqref{eq:dred-metric}. Thus, at the level of the Kronecker-delta algebra, cDRED as formulated in~\cite{Stockinger:2005gx} appears to coincide with our approach.

However, our analysis shows that these rules need not be postulated axiomatically. 
Instead, the Grothendieck extension, rooted in category theory, provides a construction of complex-dimensional Kronecker deltas from their integer-dimensional counterparts.
Originating in $K$-theory, Grothendieck extensions allow an Abelian group to be constructed from an Abelian semigroup. A familiar example is the construction of the integers from the natural numbers by extending addition, followed by the rationals by extending multiplication and then Cauchy completion to obtain the real numbers (and, subsequently, the complex numbers)~\cite{Brodzki:1996KTheory}. This approach can also be applied to vector spaces~\cite{Weinzierl:1999xb}. One can use a related construction to extend the identity map $\delta^{(r)}$ of an $r$-dimensional vector space to arbitrary complex dimension. 
The identity endomorphism is the only endomorphism that admits such a straightforward extension.

This explains why the Kronecker-delta algebra underlying achiral traces can be consistently continued to complex dimensions in both DREG and cDRED. 
The problem with Levi-Civita tensors arises from a different source: cDRED employs a relation involving their decomposition that is not justified by the Q$d$S formalism of~\cite{Stockinger:2005gx}. In particular, this relation is used inconsistently when the split Lagrangian of Eq.~\eqref{eq:2.1} is introduced.
This will be addressed in Sec.~\ref{sec:no-fault}.

\subsection{Dimensional Dependence and Chiral Traces}\label{sec:integer}
Let us revisit the integrand of a scalarized diagram $I_{\text{iDRED}}$ in Eq.~\eqref{eq:int-unsplit}. It can be separated into a factor depending on the $d$-dimensional loop momenta and a tensor factor that contains Dirac traces in the $D$-dimensional space. Since the only surviving indices in Eq.~\eqref{eq:int-unsplit} are momentum indices that are fully contracted, the integrand can be expressed in terms of purely $d$-dimensional scalar integrands:
\begin{equation}
    I_{\text{iDRED}}
    = \sum_i I_i(d)\,G_i(D)\; .
    \label{eq:iso-un-split}
\end{equation}
Here, $G_i(D)$ denotes the polynomial factors generated by Dirac traces with fully contracted indices.
These contractions involve only Kronecker deltas of dimension $D$; even contractions of Levi-Civita tensors reduce to products of Kronecker deltas. 
Consequently, $G_i(D)$ is a polynomial in $D$ alone and originates entirely from the Dirac traces. 

In contrast, for the split Lagrangian expression $I_{\text{split}{\cal L}}$ in Eq.~\eqref{eq:int-split}, we obtain
\begin{equation}
  I_{\text{split}{\cal L}}
   = \sum_i I_i(d)\sum_j H_{i,j}(d)\,F_{i,j}(n_s)\;,
\end{equation}
where $H_{i,j}(d)$ and $F_{i,j}(n_s)$ contain the spinor and flavor trace contributions, respectively, with dependence on $d$ and $n_s$.
The sum over $j$ accounts for the different contributions to the split expression arising from the sum over $p+q=2n$ in Eq.~\eqref{eq:x:sumtrace}.

The factorization established for the diagrammatic implementation of DRED in Sec.~\ref{sec:dred-sup-work} implies that, in integer dimensions, Eq.~\eqref{eq:x:sumtrace} ensures that the split Lagrangian contributions recombine into the iDRED result:
\begin{equation}\label{eq:sum-to-iso}
    \sum_j H_{i,j}(d)\,F_{i,j}(n_s) = G_i(D)\;.
\end{equation}
In other words, the dependence on $d$ and $n_s$ on the left-hand side collapses to a dependence on their sum, $D=d+n_s$. Since both sides are polynomials, an identity established for all positive integer pairs $(d,n_s)$ extends algebraically to complex values of these parameters. We refer to this property, whereby a polynomial in $d$ and $n_s$ depends only on their sum $d+n_s$, as the \emph{dimension-sum property}, which can be represented via the following partial differential equation:
\begin{equation}\label{eq:dim-sum-prop}
    \left(\frac{\partial}{\partial d} - \frac{\partial}{\partial n_s}\right)\sum_j H_{i,j}(d)\,F_{i,j}(n_s)= 0\, .
\end{equation}

For achiral traces, the complete set of split Lagrangian contributions recombines in this way, so Eq.~\eqref{eq:dim-sum-prop} continues to hold when $d$ and $n_s$ are extended to complex values. The situation is different for chiral traces. Consider, for example, the decomposition in Eq.~\eqref{eq:levi-int-split} with $D=6$, $d=4-2\eps$, and $n_s=2+2\eps$. 
In this case, the only surviving chiral contribution to the split Lagrangian expression is
\begin{equation}\label{eq:lol-structure}
    \binom{6}{4}(d)_4(n_s)_2\;,
\end{equation}
where $(x)_n=x(x-1)\cdots(x-n+1)$ denotes the falling factorial, for $n\in\mathbb{N}$. 
Unlike the unsplit result, this expression depends separately on $d$ and $n_s$, rather than only on their sum. 
It reproduces the integer-dimensional result $(6)_6=6!$ for $d=4$ and $n_s=2$, but this equality does not persist for a generic complex continuation with $d+n_s=6$. 
Thus, the split Lagrangian and the iDRED expressions agree in integer dimensions but differ under this complex continuation, as shown in Eq.~\eqref{eq:lol}.

The key to resolving this discrepancy is to find an appropriate generalization of Eq.~\eqref{eq:levi-int-split} that restores the dimension-sum property. 
A natural clue comes from the falling-factorial version of the Vandermonde identity~\cite{Graham:1994},
\begin{equation}
  \sum_{j=0}^{6}\binom{6}{j}\,(d)_j\,(n_s)_{6-j} = (d+n_s)_6 \;.
  \label{eq:ds:vandermonde}
\end{equation}
Unlike the single contribution in Eq.~\eqref{eq:lol-structure}, the complete sum depends only on $d+n_s$. 
The failure of the four-loop \neqt  SYM $\beta$-function calculation in cDRED is thus related to the failure of the chiral contributions to recombine into this dimension-sum structure. 
We will address this combinatorial aspect next in Sec.~\ref{sec:no-fault}.

\subsection{Levi-Civita Combinatorial Identities}\label{sec:no-fault}
In calculations with iDRED, we make use of the identity
\begin{equation}\label{eq:levi-delta}
\epsilon_{(r)}^{\mu_1...\mu_n}\epsilon^{(r)}_{\nu_1...\nu_n}
= {\delta^{(r)}}^{\mu_1}_{[\nu_1}\ldots {\delta^{(r)}}^{\mu_n}_{\nu_n]}\, ,
\end{equation}
where $r$ denotes the dimension parameter associated with the Kronecker deltas, and the antisymmetrization convention is
\begin{equation}
A_{[\nu_1\cdots\nu_n]}
=
\sum_{\sigma\in S_n}
\operatorname{sgn}(\sigma)
A_{\nu_{\sigma(1)}\cdots\nu_{\sigma(n)}}\, .
\end{equation}
In this section, we show that the algebraic content of Eq.~\eqref{eq:levi-delta} can be formulated as a combinatorial identity, without requiring an underlying vector space of dimension $r$.

The essential combinatorial content of a Levi-Civita symbol is the parity of permutations. Given an ordered list of distinct labels $\mathcal M=(\mu_1,\ldots,\mu_n)$, we associate with it a quantity $\epsilon_{\mathcal M}$ that takes the value $e$ for even permutations and $o$ for odd permutations, relative to the chosen ordering. We define the multiplication of these quantities through
\begin{equation}
e\times e=o\times o=e,\qquad
e\times o=o\times e=o \, .
\end{equation}
Thus, the product of two such quantities records the relative parity of the corresponding permutations. Importantly, this construction does not require the labels $\mu_i$ to be indices taking values in a vector space.

Consider now the left-hand side of Eq.~\eqref{eq:levi-delta}, which involves the product
$\epsilon^{(r)}_{\mathcal M}\epsilon^{(r)}_{\mathcal N}$, where
$\mathcal N=(\nu_1,\ldots,\nu_n)$. Its combinatorial content can be expressed in terms of all possible signed bijections between the two ordered lists: every element of $\mathcal M$ is paired with exactly one element of $\mathcal N$. The product of the Levi-Civita symbols assigns a sign to each such pairing according to the relative parity of the corresponding permutation.

The right-hand side of Eq.~\eqref{eq:levi-delta} encodes precisely the same set of pairings. 
Expanding the antisymmetrization gives a signed sum over all permutations of the $\nu_i$, with each term corresponding to a product of Kronecker deltas that pairs every $\mu_i$ with one $\nu_j$. The sign of each term is the relative parity of that permutation. Consequently, both sides encode the same signed collection of all possible signed bijections between $\mathcal M$ and $\mathcal N$. This establishes that the combinatorial content of both sides of Eq.~\eqref{eq:levi-delta} is the same, independently of any assumption about the dimension of an underlying vector space.

We first illustrate how this combinatorial approach resolves the inconsistency in Eq.~\eqref{eq:lol}. The identity in Eq.~\eqref{eq:levi-int-split} that led to this inconsistency is the standard splitting identity for an integer-dimensional decomposition $D=d+n_s$:
\begin{equation}\label{eq:naivelevi}
    \epsilon_{D}^{M_1\ldots M_D}
    = (-1)^\nu
    \epsilon_{d}^{\mu_1\ldots \mu_d}
    \epsilon_{n_s}^{m_1\ldots m_{n_s}}
    \moc\, ,
\end{equation}
where \!\!\!$\moc$ indicates that the equation holds modulo contractions, cf.\ Sec.~\ref{sec:inequ-to-dred}.
Here, the $D$ indices are partitioned into $d$ indices in the first subspace and $n_s$ indices in the complementary subspace, with $(-1)^\nu$ accounting for the permutation required to bring them into this order. 
This identity holds when $d$ and $n_s$ are positive integers, but its direct use for complex $d$ and $n_s$ leads to the inconsistency in Eq.~\eqref{eq:lol}.

The problem with this naive splitting is that, for non-integer $d$ and $n_s$, its right-hand side includes only one particular distribution of the indices between the two subspaces. It therefore fails to account for the full set of pairings represented by the unsplit expression. In integer dimensions, the omitted contributions vanish because the corresponding Levi-Civita symbols have more indices than the dimensions of their respective spaces.

We now propose a generalization of Eq.~\eqref{eq:naivelevi}. To reproduce the Vandermonde convolution in Eq.~\eqref{eq:ds:vandermonde}, and hence restore the dimension-sum property, we replace the single contribution in Eq.~\eqref{eq:naivelevi} by a sum over all possible distributions of the indices:
\begin{equation}\label{eq:breakthrough}
    \epsilon_{(r)}^{M_1\ldots M_n}
    =\sum_{p+q=n} (-1)^\nu
    \epsilon_{(r_1)}^{\mu_1\ldots \mu_p}
    \epsilon_{(r_2)}^{m_1\ldots m_q}
    \moc\, .
\end{equation}
Here, $r_1$ and $r_2$ are arbitrary complex numbers satisfying $r_1+r_2=r$. The sum runs over all non-negative integers $p$ and $q$ with $p+q=n$, and accounts for all possible partitions of the indices $M_1,\ldots,M_n$ into two subsets of sizes $p$ and $q$. For each partition, the indices assigned to the first and second subsets enter the corresponding Levi-Civita symbols, while the factor $(-1)^\nu$ accounts for the sign of the permutation required to bring the original ordering into the chosen grouping. For a fixed $p$, there are $\binom{n}{p}$ such partitions. As we demonstrate below, after performing the contractions considered here, this prescription reproduces the unsplit expression for arbitrary complex $r,r_1,r_2$.

When $r,r_1,r_2$ are positive integers and the indices refer to directions in finite-dimensional vector spaces, all terms in the sum vanish except the one with $p=r_1$ and $q=r_2$. For any other partition, at least one of the Levi-Civita tensors has more indices than the dimension of its corresponding space and therefore vanishes. Thus, Eq.~\eqref{eq:breakthrough} reduces to the standard integer-dimensional identity in Eq.~\eqref{eq:naivelevi}.

\begin{table}[t!] 
  \caption{
Comparison of the contributions to the right-hand side of
Eq.~\eqref{eq:breakthrough} for $r=n=6$, with integer and complex values of
$r_1$ and $r_2$. The left-hand side is $6!$ in both cases. In the complex
case, only the coefficients of order $\eps$ are displayed for the individual
contributions; the higher-order coefficients also cancel in the sum, which
equals $6!$ exactly. 
\label{tab:chu-can-grades}
}
\begin{center}
\small
\begin{tabular}{c|r|l}
\toprule
$p$ & at $(r_1=4,r_2=2)$ & at $r_1=4-2\eps$, $r_2=2+2\eps$ \\
\midrule
$0,1,2,3$ & $0$ & $-24\eps$, \ $+192\eps$, \ $-720\eps$, \ $+1920\eps$ \\
$4$       & $6!$ & $6!-840\,\eps$ \\
$5,6$     & $0$ & $-576\eps$, \ $+48\eps$ \\
\midrule
sum & $6!$ & $6!$ \quad exactly \\
\bottomrule
\end{tabular}
\end{center}
\end{table}
This is illustrated in Tab.~\ref{tab:chu-can-grades} for $r=n=6$, $r_1=4$, and $r_2=2$. Only the contribution with $p=4$ survives, and contracting the left-hand side gives $6!$. For the complex continuation $r_1=4-2\eps$, $r_2=2+2\eps$, all contributions can be non-zero. Although the individual terms depend on $\eps$, their sum again gives exactly $6!$. For brevity, the table displays only the coefficients of $\eps$; the higher-order coefficients also cancel in the sum.

The split prescription used in cDRED produces only the $p=4$ contribution, which gives $6!-840\eps+\mathcal O(\eps^2)$ and thus leads to the inconsistency in Eq.~\eqref{eq:lol}. The generalized identity of Eq.~\eqref{eq:breakthrough}, by including the other contributions, restores the equality with the unsplit result. In this sense, it resolves the combinatorial inconsistency encountered in cDRED.

We can also carry out this calculation for symbolic $r$, $r_1$, and $r_2$, using Eq.~\eqref{eq:levi-delta} to evaluate the contractions. Contracting both sides of Eq.~\eqref{eq:breakthrough} with themselves, we obtain
\begin{equation}
    \begin{aligned}
        \text{LHS} &= (r)_n\;,\\
        \text{RHS} &= \sum_{p=0}^{n}\binom{n}{p}\,
        (r_1)_p\,(r_2)_{n-p}
        = (r)_n\; .
    \end{aligned}
\end{equation}
Here, the falling factorials are understood as polynomials in their arguments, with the representation $(r)_k=\Gamma(r+1)/\Gamma(r-k+1)$ providing their natural extension to complex $r$.
The second equality follows from the Vandermonde convolution in Eq.~\eqref{eq:ds:vandermonde}, which therefore applies also to complex $r_1$ and $r_2$. 
Thus, the scalar contractions agree for arbitrary complex $r$, $r_1$, and $r_2$, subject to $r=r_1+r_2$.

This result shows that the obstruction encountered in cDRED does not arise because a complex-dimensional version of Levi-Civita contractions is mathematically inconsistent. Rather, it arises from attempting to extend the algebraic properties of a chirality matrix to non-integer dimensions, where chirality itself is not defined. 

Therefore, the combinatorial identity in Eq.~\eqref{eq:breakthrough} can be formulated for complex dimension parameters, but this does not provide a definition of a chirality matrix $\gamma_*$ in a generic complex-dimensional Clifford algebra. In particular, no such definition can by itself generate the additional terms required to restore the dimension-sum property. This is why the consistent treatment of chirality in iDRED requires keeping the Dirac algebra in an exact even integer dimension.

\subsection{Integer DRED: Definition}\label{sec:prestige}
We summarize here the defining ingredients of the iDRED scheme. The construction of a regularization scheme involves three steps:
\begin{enumerate}
    \item Specify the quantum action of the regularized theory.
    \item Establish the finiteness of the renormalized theory.
    \item Recover the original theory by taking the regularization limit.
\end{enumerate}

For the discussion below, we consider QCD and \neqa SYM as examples of the regularized theory. In iDRED, the bare action is given by
\begin{equation}\label{eq:iDRED-lag}
\begin{aligned}
  \mathcal{S}^{\text{iDRED}}_{\text{gauge}} &=
  \int d^dx\:\frac{1}{T_R} \text{Tr}\bigg[-\frac{1}{4}F^{MN}F^{\phantom{MN}}_{\;MN}
  \\
  & \hspace*{-10mm}
    + i\bar\lambda\bar\sigma_M D^M\lambda + \frac{1}{2\xi}(\partial_M A^M)^2
    +\partial_M \bar{c} D^M c\bigg]\;,
\end{aligned}
\end{equation}
where the trace is over color indices in the representation $R$ of the gauge group $SU(N)$, with Dynkin index $T_R$. The Weyl fermions $\lambda$ and $\bar\lambda$ transform in this representation. For QCD, $R$ is the fundamental representation, and the fermions may also carry an $SU(n_f)$ flavor symmetry. 
For SYM, $R$ is the adjoint representation with $n_f=1$ and the integer dimension $D$ as specified below.

The spacetime integral is continued to $d=4-2\eps$ dimensions, as are the derivatives. By contrast, the gauge fields and fermions, and hence the Dirac (or Pauli) matrices, are kept strictly in the integer dimension $D$. We take $D=4$ for QCD and \neqo SYM, while $D=6$ and $D=10$ correspond to \neqt and \neqf SYM, respectively. In particular, the fields are not decomposed into $d$-dimensional vector fields and $n_s$-dimensional scalar fields.
Note that, as Fierz identities do not depend on the dimension of the spacetime coordinates or
derivatives, but only on the size of the spinor matrices, the action defined in Eq.~\eqref{eq:iDRED-lag} can be shown to be invariant under SUSY transformations for the SYM theories in their respective dimensions, among other symmetries.

The formal decomposition into $d$- and $n_s$-dimensional sectors, with $D=d+n_s$, is applied only to Kronecker deltas in form factors arising out of diagrammatic computations, according to the rules in Eq.~\eqref{eq:ind-alg}. This restriction is not an additional axiom: within our construction, Kronecker deltas are the only objects for which the identity endomorphism admits a formal extension to general complex dimension. Thus, the $d\oplus n_s$ decomposition does not entail a corresponding split of the fields or of the Dirac algebra. 

The finiteness of the renormalized theory is established using the $R$-operation, which provides the renormalization framework for iDRED adopted in this article (see Secs.~\ref{sec:bphz} and~\ref{sec:renorm-note}). The renormalization of any operator reduces, via Eq.~\eqref{eq:renorm-gen}, to that of its form factors $\mathcal F$. According to Eq.~\eqref{eq:iso-un-split}, these are linear combinations of scalarized integrals of the form
\begin{equation}
    \mathcal F = \sum_i G_i(D)\int I_i(d)\;,
\end{equation}
where the coefficients $G_i(D)$ contain the full Dirac dependence (see Sec.~\ref{sec:integer}).
Since these coefficients are independent of the regularization parameter $\eps$, the $R$-operation acts only on the scalar integrals:
\begin{equation}\label{eq:finite-limit}
    R(\mathcal{F}^{\text{bare}}) =  \sum_i G_i(D)\;R\left(\int I_i(d)\right)\;.
\end{equation}
After subtraction of all ultraviolet divergences, each $R$-operated scalar
integral is finite as $\eps \to0$, provided infrared singularities are absent or treated separately. Moreover, since each $G_i(D)$ is a polynomial evaluated at fixed integer $D$, the renormalized form factor $R(\mathcal{F}^{\text{bare}})$ is finite in this limit. As every renormalized quantity can ultimately be expressed as a linear combination of such scalarized form factors, the renormalized theory is finite.

The significance of Eq.~\eqref{eq:finite-limit} is that the Dirac algebra is evaluated in integer dimension $D$, while only the loop integrals are dimensionally regularized. All poles in $\eps$ arise from the loop integrations; the Dirac traces contribute only algebraic factors that are independent of $\eps$. There is therefore no need to regularize the Dirac traces themselves.

For the usual phenomenological case, $D=4$ and $d=4-2\eps$, recovering the physical theory proceeds in three steps:
\begin{enumerate}
    \item Express all operators in terms of form factors carrying $\delta^{(4-2\eps)}$ and $\delta^{(2\eps)}$, using Eq.~\eqref{eq:ind-alg}. In the limit $\eps\to0$, discard the form factors involving $\delta^{(2\eps)}$.
    \item Any Levi-Civita tensors occurring in the form factors are always $4$-dimensional and are therefore inert under the $\eps\to 0$ limit.
    \item Set $\eps=0$ in the remaining renormalized form factors.
\end{enumerate}
We demonstrate this with the example of the fermion-gauge vertex discussed in Sec.~\ref{sec:renorm-note}, where the renormalization of the full vertex correction $V_M$ is obtained by applying Eq.~\eqref{eq:renorm-gen} to Eq.~\eqref{eq:vertex-form}:
\begin{equation}
\begin{aligned}
    R(V^{\text{bare}}_M)
    &={}\frac{1}{d}\Gamma_N\delta^{(d)}_{NM}\,
       R\left[\;d\,(\mathcal{F}^{\text{bare}}_1
       +\mathcal{F}^{\text{bare}}_2)\right]
    \\
    &+\Gamma_N\frac{k_Nk_M}{k^2}\,
       R\left[\mathcal{F}^{\text{bare}}_3\right]
    \\
    &+\frac{1}{n_s}\Gamma_N\delta^{(n_s)}_{NM}\,
       R\left[\;n_s\mathcal{F}^{\text{bare}}_1\right]
     \, .
\end{aligned}
\end{equation}
In the physical limit $d \to 4$, the surviving $\delta^{(d)}$ becomes $\delta^{(4)}$ and the evanescent $\delta^{(n_s)}$ is dropped, giving the usual four-dimensional form of the vertex: 
\begin{equation}
\begin{aligned}
    V^{\text{phys}}_M
    =\lim_{\eps\to 0}R(V^{\text{bare}}_M) ={}\Gamma_M A +\frac{\sla{k}}{k^2} k_MB \, ,
\end{aligned}
\end{equation}
where $A$ and $B$ are finite terms coming from the renormalized form factors.
The ultraviolet counterterm for the form factor proportional to $\Gamma_N\delta^{(d)}_{NM}$
thus corresponds to the ultraviolet counterterm of the gauge vertex $\Gamma_M$ in the physical limit. Hence, the 
corresponding $\beta$-function obtained from the counterterm is the $\beta$-function of the physical gauge coupling. 
Similarly, general amplitudes, anomalous dimensions and $\beta$-functions describe the physical gauge fields and couplings. With no ambiguity from complex dimensions existing in the physical limit, all counterterms in the resulting physical theory can be organized multiplicatively. Conversely, the evanescent fields have no counterparts in the physical theory, so their anomalous dimensions and $\beta$-functions have no physical significance in this limit.

The treatment of evanescent form factors in iDRED as discussed above has a particular significance for chirality. As discussed in Sec.~\ref{sec:stage}, the breaking of chirality in DREG is associated with a discontinuity in the relation~\eqref{eq:disc} at $d=4$, which obstructs a smooth $\eps\to0$ limit of the regularized integrals. In iDRED, the corresponding dimensional discontinuity can be interpreted to be isolated within the evanescent form factors. Discarding these contributions in the physical limit removes the discontinuity, leaving physical form factors that admit a smooth $\eps\to0$ limit.

The construction also applies in higher integer dimensions, for example $D=6$
or $D=10$, while keeping $d=4-2\eps$. In this case, the contributions
involving $\delta^{(n_s)}$ are not discarded; instead, we set $\eps=0$ in
all renormalized form factors. The resulting $\delta^{(n_s)}$ then has positive integer
dimension and describes genuine scalar degrees of freedom in the four-dimensional
theory. This provides an efficient computational framework for supersymmetric
theories. Indeed, iDRED naturally motivates the choices $D=6$ and $D=10$ for \neqt and \neqf SYM, respectively. We will exploit this feature in Sec.~\ref{sec:mteverest}.

\subsection{Comparison to the BMHV Scheme}
To compare iDRED with the other $\gamma_5$ prescriptions used in the literature, we first consider its relation to standard DREG. Recall the decomposition of a scalarized form factor in Eq.~\eqref{eq:iso-un-split}. In exactly four dimensions, its integrand has the structure
\begin{equation}
    I_{D=4} = \sum_i I_i(4)\,G_i(4)\;,
    \label{eq:b-vs-i-4}
\end{equation}
where the factors are defined as in Eq.~\eqref{eq:iso-un-split}. In DREG, the regularization is applied to both factors:
\begin{equation}
    I_{\mathrm{DREG}} = \sum_i I_i(d)\,G_i(d)\;,
    \label{eq:b-vs-i-dreg}
\end{equation}
so that the Dirac traces are continued to $d=4-2\eps$ dimensions along with the loop integrals.

There is a strong computational motivation for this prescription. Continuing the Dirac algebra and gauge bosons to $d$ dimensions ensures that the regularized gauge-field self-energy and its counterterms can be expressed entirely in terms of the $d$-dimensional gauge-field structures. In particular, no additional evanescent tensor structures have to be retained in the gauge-field sector. This makes DREG a natural choice when gauge symmetry is the primary consideration and allows the regularized theory to be organized in terms of a multiplicatively renormalized Lagrangian. However, extending the Dirac algebra to non-integer dimensions leads to the familiar difficulties with chirality and $\gamma_5$.

By contrast, iDRED regularizes only the loop integrals:
\begin{equation}
    I_{\mathrm{iDRED}} = \sum_i I_i(d)\,G_i(4)\;.
    \label{eq:b-vs-i-idred}
\end{equation}
The Dirac traces are therefore evaluated in exactly four dimensions and are not themselves regularized. The price is that the regularized theory contains a few additional evanescent form factors, which must be identified and discarded when taking the $\eps\to0$ limit to recover the physical theory.

The definition of the BMHV scheme was discussed in Sec.~\ref{sec:bmhv}. It provides a consistent prescription for the regularized theory, its renormalization and the limit to the physical dimension. At first sight, the evanescent Dirac matrices and momenta appearing in BMHV might seem analogous to the evanescent structures of iDRED. Their mathematical origins, however, are quite different.

Both iDRED and BMHV have well-defined integer-dimensional analogues, which provide a useful way of understanding their respective constructions. 
For iDRED, the relevant analogue keeps the Dirac matrices in the parent dimension, while the loop integrations are restricted to a lower-dimensional subspace.
For BMHV, the corresponding integer-dimensional construction can instead be understood in terms of an odd-dimensional Clifford algebra represented using even-dimensional Dirac matrices. More precisely, the irreducible complex Clifford representations in $2n$ and $2n+1$ spacetime dimensions live in the same linear space, i.e., have the same matrix dimension. The Dirac matrices of the odd-dimensional theory, where chirality is broken, can therefore be represented using those of the even-dimensional theory, where chirality exists, with the decomposition
\begin{equation}\label{eq:bmhv-split}
    \gamma^\mu=\bar\gamma^\mu+\hat\gamma^\mu\, .
\end{equation}
A basis can be chosen in which $\bar\gamma^\mu$ coincides with the $2n$-dimensional Dirac matrices for $\mu=0,\ldots,2n-1$ and vanishes for $\mu=2n$, whereas $\hat\gamma^\mu$ vanishes for $\mu=0,\ldots,2n-1$ and equals the chirality matrix $\gamma_*$ of the $2n$-dimensional theory for $\mu=2n$, up to a convention-dependent phase. This representation gives the same algebraic relations as the BMHV decomposition. In particular, the Clifford algebra implies
\begin{equation}
    \{\bar\gamma^\mu,\hat\gamma^\nu\}=0\;,
\end{equation}
and the chirality matrix satisfies
\begin{equation}
\begin{aligned}
    \{\gamma_*,\bar\gamma^\mu\}&=0\, ,\qquad
    [\gamma_*,\hat\gamma^\mu]=0\, ,\\
    \{\gamma_*,\gamma^\mu\}&=2\,\hat\gamma^\mu\gamma_*\, ,\qquad
    \gamma_*^2=1\, .
\end{aligned}
\end{equation}
Thus, the even-dimensional part of the algebra anticommutes with $\gamma_*$, while the additional odd-dimensional direction commutes with it. The breaking of chirality in $2n+1$ dimensions is carried entirely by the $\hat\gamma^\mu$ component, just as in the BMHV prescription.

This integer-dimensional interpretation also clarifies the distinction between
BMHV and iDRED. In the former, the Dirac algebra in $2n+1$ dimensions is
represented using the matrices of a $2n$-dimensional theory. Since the two
representations act on the same spinor space, the decomposition of the Dirac
matrices is a direct sum, as in Eq.~\eqref{eq:bmhv-split}. By contrast, DRED
in even integer dimensions decomposes the Dirac matrices using tensor
products, as detailed in Appendix~\ref{app:tr}.
The evanescent structures in the two constructions therefore have fundamentally different origins.

This difference reflects two distinct approaches to regularization. BMHV explicitly allows chirality to be broken by the regularization and isolates that breaking in the evanescent components of the Dirac algebra. iDRED instead keeps the Dirac algebra in an integer dimension in which the relevant chiral identities hold. For non-anomalous chiral symmetries, this avoids the need to restore the symmetry through finite renormalization. Genuine anomalies, of course, are not removed by this construction, as will be discussed in Sec.~\ref{sec:ax-anom}.

The BMHV prescription leads to a proliferation of evanescent structures, making calculations computationally demanding. In iDRED, by contrast, evanescent contributions arise only from the external-leg structure, rather than from every Dirac matrix, as in BMHV. Consequently, the number of evanescent form factors is substantially reduced. Moreover, these form factors often need not be computed explicitly, except where required for the subtraction of subdivergences at lower loop orders.

The use of exact integer-dimensional identities further simplifies the Dirac algebra involving chiral traces. In addition, since iDRED preserves gauge, chiral and supersymmetry, no symmetry-restoring counterterms are required. These features make iDRED a considerably more efficient framework for high-loop calculations. Our explicit four-loop calculation in \neqt SYM theory demonstrates this advantage: the state of the art for chiral non-Abelian gauge theories in BMHV remains at two loops~\cite{Kuhler:2025znv}.

\section{The \texorpdfstring{$\beta$-Function of $\mathcal{N}=2$ SYM}{Beta-Function of N=2 SYM}}\label{sec:mteverest}
We apply iDRED to the four-loop $\beta$-function of \neqt SYM, a problem for which conventional approaches yield ambiguous results due to their dependence on the choice of reading point in Dirac traces. 
With iDRED, all reading-point ambiguities are absent, and we obtain vanishing
four-loop contributions to the $\beta$-functions from the $ccg$, $ffg$, and
$ffs$ vertices independently.
The results are mutually consistent and agree with the NSVZ prediction~\cite{Novikov:1983uc}, without requiring finite counterterms or Weyl consistency conditions.

In the following, we present the details of this calculation.
The computations were performed using the computer algebra system \texttt{FORM}~\cite{Vermaseren:2000nd,Kuipers:2012rf,Ruijl:2017dtg,Davies:2026cci} and the parametric reduction code \texttt{Forcer}~\cite{Ruijl:2017cxj}.

\subsection{cDRED and SUSY Breaking}\label{sec:yukparadox}
It was shown in~\cite{Stockinger:2005gx} that the quantum action associated with the Lagrangian in Eq.~\eqref{eq:2.1} does not preserve the required chirality and Fierz identities, and therefore cannot maintain SUSY at sufficiently high loop orders. This appeared to be confirmed by the calculations in~\cite{Avdeev:1982np,Velizhanin:2008rw}, which found a three-loop SUSY violation in \neqt SYM: the $\beta$-function extracted from the Yukawa vertex differed from that obtained from the gauge vertices.

The nature of this violation was, however, puzzling. The corresponding \neqsafe SYM theories showed no SUSY violation at the loop orders investigated in the literature~\cite{Harlander:2006rj,Velizhanin:2010vw}. No systematic explanation was available for why the apparent inconsistency affected \neqt SYM alone.

In~\cite{Chakraborty:2026hdv}, this puzzle was resolved using the formalism of generalized Lagrangians developed in~\cite{Chakraborty:2026lna}. This formalism allows supersymmetric and non-supersymmetric theories to be studied within a unified framework. In particular, it makes it possible to investigate the \neqa SYM theories without imposing SUSY as an input. The generalized gauge Lagrangian is
\begin{align}
  \mathcal{L}^{\text{gen}}_{\text{gauge}} = \nonumber\\
  &\hspace*{-5mm} \frac{1}{T_R}\text{Tr}\bigg[-\frac{1}{4}F^{\mu\nu}F_{\mu\nu} + i\bar\lambda_A\bar\sigma^\mu D_\mu\lambda^A
    + \frac{1}{2\xi}(\partial^\mu A_\mu)^2\nonumber\\ 
  &\hspace*{-5mm} +\partial^\mu \bar{c} D_\mu c+\frac{1}{2}D_\mu\phi^I D^\mu\phi_I-\frac{1}{4}\delta^2[\phi^I,\phi^J][\phi_I,\phi_J] \nonumber \\
  &\hspace*{-5mm} +g\,\phi_I Z^I_{AB}\lambda^A\lambda^B+g\,\phi_I (\bar Z^I)^{AB}\bar\lambda_A\bar\lambda_B
  \bigg]\, ,
 \label{eq:lgen-gauge}
\end{align}
where the trace is over color indices in a representation $R$ of $SU(N)$, with Dynkin index $T_R$. The Weyl fermions $\lambda^A$ and $\bar\lambda_A$ transform in $R$, whereas the real scalar fields $\phi^I$ transform in the adjoint representation. Explicitly, the fermions carry indices $\lambda^A_i$, with $i$ in $R$, while the scalars and gauge fields can be written as $\phi^I=\phi^I_aT^a$ and $A^\mu=A^\mu_aT^a$, respectively, where $T^a$ are the generators of $SU(N)$. The indices $I,J$ and $A,B$ label the scalar and fermion flavor spaces, with symmetries $SO(n_s)$ and $SU(n_f)$, respectively. The gauge and ghost sectors have their standard Yang--Mills form.

The non-evanescence condition established in~\cite{Chakraborty:2026lna} imposes
\begin{equation}\label{eq:c2}
Z^I\bar Z^J+Z^J\bar Z^I = 2\delta^{IJ}\;.
\end{equation}
With this condition, the generalized Lagrangian describes QCD and the different SYM theories through appropriate choices of the integer parameters $n_s$ and $n_f$ and representation $R$; the details are given in~\cite{Chakraborty:2026exl}. In particular, the SYM theories are obtained for
\begin{equation}
  \label{eq:nfns-susy}
(n_s,n_f)=
\{(2\eps,1),\,(2+2\eps,2),\,(6+2\eps,4)\} \, ,   
\end{equation}
for $\mathcal{N}\!=\!1,2,4$, respectively. The shift $n_s\to n_s+2\eps$ in this construction corresponds to the conventional cDRED prescription.

Evaluating the flavor traces subject to Eq.~\eqref{eq:c2} revealed the origin of the apparent three-loop violation. The traces generate additional Levi-Civita structures, whose contributions depend on the values of $n_s$ and $n_f$. These structures are absent in \neqo SYM, while in \neqf SYM they do not contribute before five loops. This explains why the corresponding calculations in Refs.~\cite{Harlander:2006rj,Harlander:2006xq,Velizhanin:2010vw} found no SUSY violation at the loop orders considered. In \neqt SYM, by contrast, a flavor Levi-Civita contribution already appears at three loops, through the structure
\begin{equation}\label{eq:n2chira}
    \epsilon^{\mu_1\ldots \mu_4}\epsilon^{IJ}\;.
\end{equation}
Including this contribution restores equality between the three-loop Yukawa and gauge $\beta$-functions, resolving a problem that had remained open since~\cite{Avdeev:1982np}.

A related correction was made in the erratum to Ref.~\cite{Velizhanin:2008rw}. There, the original calculation was corrected by recognizing that traces of non-repeating products of scalar and pseudoscalar flavor matrices need not vanish. For \neqt SYM, these matrices reduce to numbers, and their products therefore give non-zero contributions. This observation leads to the correct SUSY result, but its explanation in terms of numbers rather than matrices is incomplete. More generally, the traces of non-repeating products are non-zero because they evaluate to flavor Levi-Civita tensors, as explained in Ref.~\cite{Chakraborty:2026hdv}. This distinction matters beyond $\mathcal{N}\!=\!2$: in \neqf SYM, for example, a trace of a non-repeating product of six flavor matrices can be non-zero at five loops, even though the matrices are not numbers. The general Levi-Civita mechanism therefore provides the systematic explanation.

The same generalized-Lagrangian analysis also gives SUSY-consistent results for \neqsafe SYM at four loops~\cite{Chakraborty:2026hdv}, where no chiral contributions arise at that order. In \neqt SYM, however, the four-loop chiral contribution encounters a $\gamma_5$ ambiguity of the same kind as that found in the unbroken phase of the Standard Model~\cite{Bednyakov:2015ooa}. In particular, the value of the relevant integrals depends on the reading point chosen to evaluate the Dirac traces.

For the gauge propagator, which has only a simple chiral pole, a reading point identified in~\cite{Bednyakov:2015ooa} gives the correct result in the SM. This prescription was subsequently used in~\cite{Bezuglov:2026kdh} to calculate the four-loop gauge $\beta$-function from the gauge propagator in the background-field gauge. The resulting $\beta$-function vanishes, as required by SUSY. However, no analogous choice is known for the other propagators and interaction vertices. In particular, this approach does not determine the $\beta$-functions extracted from the $ffs$ and $ffg$ vertices. 

A more systematic approach to determining the gauge $\beta$-function is provided by Weyl consistency conditions~\cite{Poole:2019kcm}, which have also been used to resolve the corresponding $\gamma_5$ ambiguity in the Standard Model~\cite{Poole:2019txl,Davies:2019onf}, by relating the ambiguous four-loop chiral contribution to the gauge $\beta$-function to the unambiguous three-loop chiral contribution to the Yukawa $\beta$-function. 
Here, we apply Weyl consistency conditions to \neqt SYM at four loops for the first time and independently obtain the vanishing four-loop gauge $\beta$-function found in~\cite{Bezuglov:2026kdh}. 
Since this approach is independent of the iDRED formalism, we relegate its discussion to Appendix~\ref{app:weylcc}. 
The four-loop chiral contribution to $\beta_{ccg}$ is then obtained as:
\begin{equation}\label{eq:weylcc-prediction}
    \beta_{ccg}\Big|^{\mathrm{4-loop}}_{\mathrm{chiral}} \!\! = 16\, a^5  \left[
        \left(4+24\zeta_3\right)d_4^{AA}
        +
        \left(\frac{4}{3}-\zeta_3\right)C_A^4
    \right]\, .
\end{equation}
Here, $a$ is the coupling, and $\zeta_n\equiv\zeta(n)$ denote values of the Riemann $\zeta$ function.
$C_A$ and $d_4^{AA}$ denote the adjoint quadratic and quartic Casimir invariants of the $SU(N)$ gauge group~\cite{vanRitbergen:1998pn}.
This contribution cancels the achiral part of the four-loop gauge $\beta$-function,
\begin{equation}\label{eq:achiral-4l}
    \beta_{ccg}\Big|^{\mathrm{4-loop}}_{\mathrm{achiral}}\!\!\! =\, -16\, a^5\left[
        \left(4+24\zeta_3\right)d_4^{AA}
        +
        \left(\frac{4}{3}-\zeta_3\right)C_A^4
    \right]\, ,
\end{equation}
so that
\begin{equation}\label{eq:neqt4loopgauge}
    \beta_{ccg}\Big|^{\mathrm{4-loop}} =\beta_{ccg}\Big|^{\mathrm{4-loop}}_{\mathrm{chiral}}+\beta_{ccg}\Big|^{\mathrm{4-loop}}_{\mathrm{achiral}} = 0\;,
\end{equation}
as expected from the NSVZ $\beta$-function. However, the structure of the Weyl consistency conditions relates an $\ell$-loop gauge contribution to an $(\ell \!-\! 1)$-loop Yukawa contribution. Consequently, they cannot determine the four-loop Yukawa $\beta$-function from the $ffs$ vertex. 
This remains an unresolved $\gamma_5$ problem in conventional approaches, which we address below using iDRED.

\subsection{Reproducing the Resolution of \texorpdfstring{\cite{Chakraborty:2026hdv}}{Earlier Work}} 
\begin{figure}[t!]
\centering
\includegraphics[width=1.0\linewidth]{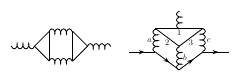}
\caption{\label{fig:atm-three-loop} Diagrams that can give rise to chiral contributions at three loops in \neqt SYM. They are analogous to those in Fig.~2 of \cite{Chakraborty:2026hdv}. The chiral contribution survives only in the $\delta^{(n_s)}$ form factor of the diagram on the right, which corresponds to the Yukawa vertex in the $\eps\to0$ limit. The gauge form factor of the diagram on the right, as well as the full contribution of the diagram on the left, vanishes.}
\end{figure}

Let us first discuss how iDRED reproduces the resolution of the three-loop SUSY breaking in \neqt SYM presented in \cite{Chakraborty:2026hdv}. 
For \neqt SYM, we use the Lagrangian \eqref{eq:iDRED-lag} with $R$ in the adjoint representation, choosing $D=6$ and $d=4-2\eps$. In iDRED, the diagrams have no scalar propagators: the scalar contribution, proportional to $\delta^{(n_s)}$, appears as a form factor in the decomposition of the same diagrams, rather than as a separate scalar-field diagram. Since the six-dimensional Levi-Civita tensor has six indices, a chiral contribution can arise only if there are at least two fermion traces, each containing at least six matrices. This selects precisely the diagrams shown in Fig.~\ref{fig:atm-three-loop}. They are analogous to the diagrams identified in \cite{Chakraborty:2026hdv} using the generalized Lagrangian, which were found to be the only diagrams capable of contributing chirally in \neqt SYM.

Although the fermion loops in these diagrams are connected only to gauge bosons and both fermion-flow orientations are included, their chiral contributions do not cancel. At first sight, this appears to contradict the result of \cite{Chakraborty:2026hdv}, where summing over both fermion flows was shown to cancel the chiral contribution for a fermion loop connected only to gauge bosons. The crucial step in that derivation is the identity
\begin{equation}
  \label{eq:transpose-sigma-mat}
\sigma_{\mu}^T=(-i\sigma_2)\bar\sigma_\mu(-i\sigma_2)\, ,  
\end{equation}
which holds for the Pauli matrices in dimensions $D\equiv0\pmod 4$, but not in general. Thus, the cancellation need not occur in the six-dimensional case considered here.

\begin{figure}[t!]
\centering
\includegraphics[width=0.3\linewidth]{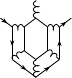}
\caption{\label{fig:atm-urdhpund}
The first five-loop topology that can give rise to a chiral contribution in \neqf SYM, analogous to Fig.~3 of \cite{Chakraborty:2026hdv}.}
\end{figure}

This also explains why the results for \neqsafe SYM in the literature \cite{Harlander:2006xq,Velizhanin:2010vw} remain consistent with SUSY, despite the omission of these chiral contributions:
\begin{enumerate}
    \item For $\mathcal{N}\!=\!1$, we have $D=4$. The identity above then applies and ensures the cancellation of the chiral contributions at every loop order.
    \item For $\mathcal{N}\!=\!4$, we have $D=10$. A chiral contribution requires at least two fermion traces, each containing at least ten matrices. Such a diagram does not occur before five loops; the first possible topology is shown in Fig.~\ref{fig:atm-urdhpund}.
\end{enumerate}
The origin of these cancellations and loop-order restrictions is therefore transparent in iDRED, compared with the generalized-Lagrangian analysis of \cite{Chakraborty:2026hdv}.

For the diagrams in Fig.~\ref{fig:atm-three-loop}, iDRED reproduces the pole parts obtained in the generalized-Lagrangian implementation of cDRED. In particular, the resulting three-loop contribution to the $\beta$-function vanishes. To understand why cDRED gives the same result at this order, consider the six-dimensional Levi-Civita tensor $\epsilon^{M_1\ldots M_6}$ in the unsplit iDRED expression. Applying the combinatorial splitting identity \eqref{eq:breakthrough} and retaining its leading term in $\eps$ gives
\begin{equation}
  \label{eq:susy-eps-tensor}
\epsilon^{\mu_1\ldots\mu_4}\epsilon^{IJ}\, ,  
\end{equation}
precisely the structure obtained in the generalized-Lagrangian approach of \cite{Chakraborty:2026hdv} using the naive $\gamma_5$ definition. The additional contribution that distinguishes iDRED from this cDRED treatment affects only the finite part of the three-loop diagrams, not their pole parts. It therefore does not enter the three-loop $\beta$-function, explaining why the cDRED result agrees with iDRED at this order.

\subsection{The Four-Loop \texorpdfstring{\neqt $\beta$-Function}{N=2 Beta-Function}}\label{sec:flex}
\begin{figure}[t!]
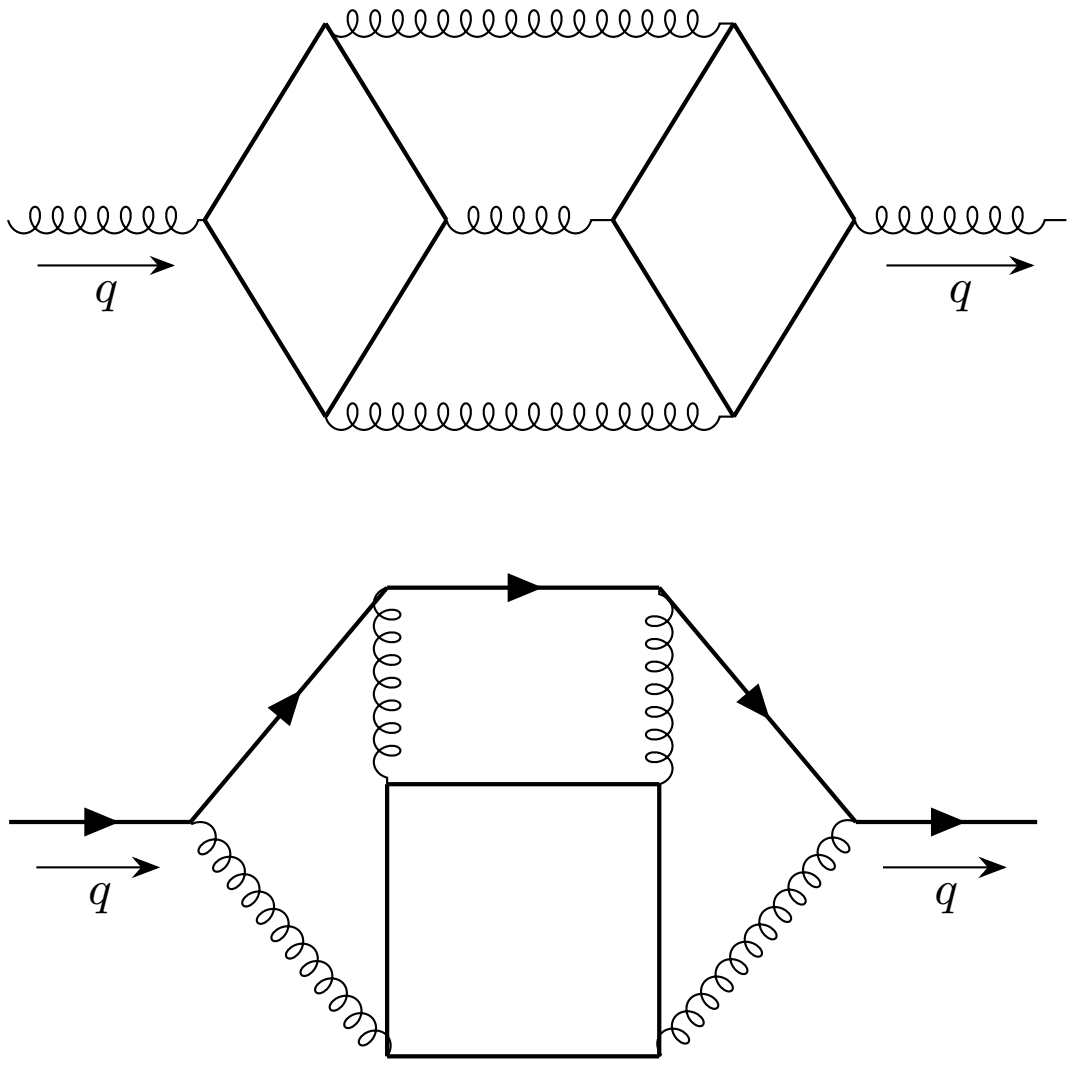

  \begin{align}
    \fourloopgluonselfenergy   
    \nonumber\hspace*{20mm}
  \end{align}
  \\[2ex]
  \begin{align}
    \fourloopquarkselfenergy   
    \nonumber\hspace*{20mm}
  \end{align}
  \caption{\label{fig:atm-four-loop}
Representative four-loop diagrams contributing to the chiral parts of the gauge and gaugino self-energies in \neqt SYM, evaluated with $D=6$ in iDRED.
All internal lines are drawn as gauge bosons or gauginos.
In contrast to conventional prescriptions, the chiral
contributions calculated with iDRED are independent of the starting point of
the fermion trace (the reading point).
}
\end{figure}

We now apply iDRED to the four-loop calculation in \neqt SYM. Figure~\ref{fig:atm-four-loop} shows representative diagrams contributing to the chiral parts of the gauge and gaugino propagators.

All diagrams obtained by permuting the gauge-boson connections between the vertices contribute to the chiral part, including non-planar topologies. Since the iDRED Lagrangian \eqref{eq:iDRED-lag} is formulated in $D=6$ dimensions without splitting the gauge field, the diagrams contain only gauge lines. Nevertheless, their form-factor decomposition into contributions proportional to $\delta^{(d)}$ and $\delta^{(n_s)}$ also accounts for the contributions that would be represented by scalar lines in cDRED. In particular, the $\delta^{(n_s)}$ form factor of the gauge propagator corresponds to the scalar propagator in the physical limit.

To make this decomposition explicit, we write the bare 1PI functions as follows. We suppress color structures throughout:
\begin{equation}
    \Gamma^{gg}_{MN}(k)
    =
    \left(\delta^{(d)}_{MN}k^2-k_M k_N\right){\cal F}^{(d)}_{gg}
    +\delta^{(n_s)}_{MN}k^2{\cal F}^{(n_s)}_{gg}\,.
\end{equation}
For the gaugino propagator,
\begin{equation}
    \Gamma^{ff}_{\alpha\dot\alpha}(k)
    =k_M\sigma^{M}_{\alpha\dot\alpha}{\cal F}_{ff}\,,
\end{equation}
and for the ghost propagator,
\begin{equation}
    \Gamma^{cc}(k)=k^2{\cal F}_{cc}\,.
\end{equation}
The $ccg$ vertex, with the gauge-boson momentum set to zero for infrared rearrangement, is
\begin{equation}
    V^{ccg}_{M}(k)=k_M{\cal F}_{ccg}\,.
\end{equation}
Finally, the $ffg$ vertex, with the gauge-boson momentum likewise set to zero, takes the form
\begin{equation}
    V^{ffg}_{M}(k)
    =
    \delta^{(d)}_{MN}\bar\sigma_N{\cal F}^{(d)}_{ffg}
    +\delta^{(n_s)}_{MN}\bar\sigma_N{\cal F}^{(n_s)}_{ffg}
    +\frac{k_Mk_N}{k^2}\bar\sigma_N{\cal F}^{(kk)}_{ffg}\,,
\end{equation}
where spinor indices are suppressed. The form factor ${\cal F}^{(kk)}_{ffg}$ does not require an ultraviolet counterterm and will therefore not be considered further.

In contrast to cDRED, each chiral contribution in iDRED has a unique value, independent of the point at which the fermion trace is started. For the gauge and gaugino propagators, only a small number of diagrams contribute to the chiral parts. We therefore checked cyclicity explicitly by evaluating the fermion traces from all possible starting points. In every case, all reading points give the same result.
We present the unambiguous four-loop chiral form-factor contributions in detail:

\noindent\textbf{Ghost-gauge vertex and ghost propagator.}
There are no chiral diagrams contributing to either form factor:
\begin{equation}
    {\cal F}_{ccg}\Big|^{\mathrm{4-loop}}_{\mathrm{chiral}}
    =
    {\cal F}_{cc}\Big|^{\mathrm{4-loop}}_{\mathrm{chiral}}
    =0\,.
\end{equation}

\noindent\textbf{Gauge-boson self-energy.}
The chiral contribution to the $\delta^{(d)}$ form factor comes from six diagrams:
\begin{align}\label{eq:fggd}
  \mathcal{F}^{(d)}_{gg}\Big|^{\mathrm{4-loop}}_{\mathrm{chiral}}
  &= ia^4\,\frac{1}{\eps}\Big(8\,d_4^{AA} + \tfrac{8}{3}\,C_A^{4} + 48\,\zeta_3\,d_4^{AA} - 2\,\zeta_3\,C_A^{4}\Big)\, .
\end{align}
\noindent\textbf{Scalar self-energy.}
The same six diagrams also contribute to the $\delta^{(n_s)}$ form factor:
\begin{align}
  \mathcal{F}^{(n_s)}_{gg}&\Big|^{\mathrm{4-loop}}_{\mathrm{chiral}}\\ &=ia^4\,\Big[
    \frac{1}{\eps^{2}}\Big(- 8\,d_4^{AA} - \tfrac{8}{3}\,C_A^{4} - 48\,\zeta_3\,d_4^{AA} + 2\,\zeta_3\,C_A^{4}\Big) \nonumber\\
    &+ \frac{1}{\eps}\Big(- 52\,d_4^{AA} - \tfrac{43}{3}\,C_A^{4} + 240\,\zeta_5\,d_4^{AA} + 20\,\zeta_5\,C_A^{4}\nonumber\\
    &\qquad- 72\,\zeta_4\,d_4^{AA} + 3\,\zeta_4\,C_A^{4} + 24\,\zeta_3\,d_4^{AA} - 7\,\zeta_3\,C_A^{4}\Big)\Big]\, . \nonumber
\end{align}

\noindent\textbf{Gaugino self-energy.}
Six diagrams contribute:
\begin{align}
  \mathcal{F}_{ff}&\Big|^{\mathrm{4-loop}}_{\mathrm{chiral}} \\
  &= ia^4\,\Big[
    \frac{1}{\eps^{2}}\Big(- 4\,d_4^{AA} - \tfrac{4}{3}\,C_A^{4} - 24\,\zeta_3\,d_4^{AA} + \zeta_3\,C_A^{4}\Big) \nonumber\\
    &+ \frac{1}{\eps}\Big(- 6\,d_4^{AA} - \tfrac{7}{2}\,C_A^{4} - 36\,\zeta_4\,d_4^{AA} + \tfrac{3}{2}\,\zeta_4\,C_A^{4}\nonumber\\
    &\quad + 36\,\zeta_3\,d_4^{AA} + \tfrac{3}{2}\,\zeta_3\,C_A^{4}\Big)
      \Big]\, . \nonumber
\end{align}

The $ffg$ vertex receives contributions from many more chiral diagrams than the propagators, so we do not display them individually. However, every diagram contributing to its chiral part contains the three-loop chiral diagram shown on the right of Fig.~\ref{fig:atm-three-loop} as a subgraph. This is analogous to the structure of the four-loop chiral diagrams contributing to the propagators. The resulting bare form factors are nevertheless unambiguous.

\noindent\textbf{Gaugino-gauge form factor.}
\begin{align}
  \mathcal{F}^{(d)}_{ffg}&\Big|^{\mathrm{4-loop}}_{\mathrm{chiral}}\\[3pt]
  &= ia^4\,\Big[
    \frac{1}{\eps^{2}}\Big(- 4\,d_4^{AA} - \tfrac{4}{3}\,C_A^{4} - 24\,\zeta_3\,d_4^{AA} + \zeta_3\,C_A^{4}\Big) \nonumber\\
    &\quad {}+ \frac{1}{\eps}\Big(2\,d_4^{AA} - \tfrac{5}{6}\,C_A^{4} - 36\,\zeta_4\,d_4^{AA} + \tfrac{3}{2}\,\zeta_4\,C_A^{4}\nonumber\\
    &\qquad\quad + 84\,\zeta_3\,d_4^{AA} - \tfrac{1}{2}\,\zeta_3\,C_A^{4}\Big)
  \Big] \, . \nonumber
\end{align}

\noindent\textbf{Yukawa form factor.}
\begin{align}
  &\mathcal{F}^{(n_s)}_{ffg}\Big|^{\mathrm{4-loop}}_{\mathrm{chiral}}\\[4pt]
  &= ia^4\,\Big[
    \frac{1}{\eps^{2}}\Big(- 60\,d_4^{AA} - 20\,C_A^{4} - 360\,\zeta_3\,d_4^{AA} + 15\,\zeta_3\,C_A^{4}\nonumber\\
    &\qquad\quad + 12\,\xi\,d_4^{AA} + 4\,\xi\,C_A^{4} + 72\,\xi\,\zeta_3\,d_4^{AA} - 3\,\xi\,\zeta_3\,C_A^{4}\Big) \nonumber\\
    &+ \frac{1}{\eps}\Big(- \tfrac{1666}{3}\,d_4^{AA} - \tfrac{1648}{9}\,C_A^{4} + \tfrac{15140}{3}\,\zeta_5\,d_4^{AA} \nonumber\\
    &\qquad + \tfrac{6205}{18}\,\zeta_5\,C_A^{4}- 540\,\zeta_4\,d_4^{AA} + \tfrac{45}{2}\,\zeta_4\,C_A^{4}\nonumber\\
    &\qquad - \tfrac{908}{3}\,\zeta_3\,d_4^{AA} - \tfrac{2743}{18}\,\zeta_3\,C_A^{4} 
 \nonumber\\
    &\quad+ \xi \Big(88\,d_4^{AA} + \tfrac{88}{3}\,C_A^{4} - 720\zeta_5\,d_4^{AA} - 60\zeta_5\,C_A^{4} \nonumber\\
    &\qquad + 108\zeta_4\,d_4^{AA} - \tfrac{9}{2}\zeta_4\,C_A^{4} - 48\zeta_3\,d_4^{AA} + 29\,\zeta_3\,C_A^{4}\Big)\Big)
  \Big] \, .\nonumber
\end{align}
Note that $\mathcal{F}^{(n_s)}_{ffg}$, which leads to the Yukawa vertex, does not
have a gauge-independent chiral contribution: hence the usual argument about gauge independence when choosing a reading point used in conventional methods, such as \cite{Bednyakov:2015ooa,Bezuglov:2026kdh}, is inapplicable here.

For supersymmetric theories regularized with iDRED, SUSY relates the gauge and evanescent form factors, allowing the $R$-operation to be implemented more economically than in generic non-supersymmetric theories. We therefore employ a global version of the $R$-operation, which is computationally more efficient and naturally suited to our aim of renormalizing the full Green's functions rather than individual diagrams. Accordingly, we present only the full counterterms for the form factors discussed above, without separating their chiral and achiral contributions. Such a separation would require the more computationally involved local version of the $R$-operation.

As an exception, the chiral contribution to ${\cal F}^{(d)}_{gg}$ in Eq.~\eqref{eq:fggd} contains only a simple pole, allowing its counterterm to be determined straightforwardly:
\begin{equation}
\begin{aligned}
    &Z({\cal F}^{(d)}_{gg})\Big|^{\mathrm{4-loop}}_{\mathrm{chiral}}\\[4pt]
    &\quad =
    -\frac{a^4}{\eps}
    \left(
      8d_4^{AA}+\frac{8}{3}C_A^4
      +48\zeta_3d_4^{AA}-2\zeta_3C_A^4
    \right)\, ,
\end{aligned}    
\end{equation}
where there is no factor of $i$ since the tree-level contribution is normalized to $1$ before renormalization. Since the chiral contributions to ${\cal F}_{ccg}$ and ${\cal F}_{cc}$ vanish, their chiral counterterms vanish as well. 
It follows (see Eq.~\eqref{eq:b-ccg} below) that
\begin{equation}
\begin{aligned}
    \beta_{ccg}\Big|^{\mathrm{4-loop}}_{\mathrm{chiral}}
    &=
    -\lim_{\eps\to0}8a\eps\,
    Z({\cal F}^{(d)}_{gg})\Big|^{\mathrm{4-loop}}_{\mathrm{chiral}}
    \\[1ex]
    &\hspace*{-10mm} =
    a^5\left[
        \left(64+384\zeta_3\right)d_4^{AA}
        +
        \left(\frac{64}{3}-16\zeta_3\right)C_A^4
    \right]\, .
\end{aligned}
\label{eq:beta-ccg-chiral}
\end{equation}
This is precisely the chiral contribution predicted by the Weyl consistency conditions in Eq.~\eqref{eq:weylcc-prediction}.
More details are given in Appendix~\ref{app:weylcc}.

We have computed the achiral contribution to the bare correlators both with iDRED and cDRED, and they turn out to be equal as discussed in Sec.~\ref{sec:no-split}. The counterterms are then calculated using the global $R$-operation applied to the form factors containing both chiral and achiral contributions.
At loop order $\ell$, the higher-order poles in the counterterms are fixed by lower-loop information. Only the coefficient of the simple pole, $1/\eps$, contains the new $\ell$-loop information relevant to the anomalous dimensions and $\beta$-functions. We therefore define
\begin{equation}
    Z_{X,\ell}^{(Y)}
    =
    Z({\cal F}_X^{(Y)})
    \Big|^{a^\ell\eps^{-1}\,\mathrm{term}}_{\mathrm{global}}\, ,
\end{equation}
where $X\in\{gg,ff,cc,ccg,ffg\}$, $Y\in\{d,n_s,\emptyset\}$, and $\ell$ is the loop order. Here, $Z(\cdot)$ denotes the ultraviolet counterterm obtained from the global $R$-operation. The label $Y=\emptyset$ refers to form factors without a $d$/$n_s$ decomposition, such as the fermion and ghost propagators.
\begin{widetext}
We give the counterterms below in the Landau gauge, $\xi=0$. The results for a general gauge parameter are provided in Appendix~\ref{app:4loop-CTs-xi}:
\begin{align}
  Z_{ccg,4} &= 0\,,\\
  Z_{cc,4} &= \frac{a^4}{\eps}\Big[\left(- \frac{89}{128} + \frac{149}{16}\zeta_3 - \frac{3385}{512}\zeta_5\right) d_4^{AA}
             + \left(\frac{24721}{6144} + \frac{74485}{6144}\zeta_3 - \frac{351}{128}\zeta_4 - \frac{180035}{12288}\zeta_5\right) C_A^{4} \Big]\, , \\
  Z_{gg,4}^{(d)} &= \frac{a^4}{\eps}\Big[ \left(\frac{89}{64} - \frac{149}{8}\zeta_3 + \frac{3385}{256}\zeta_5\right) d_4^{AA}
           + \left(- \frac{24721}{3072} - \frac{74485}{3072}\zeta_3 + \frac{351}{64}\zeta_4 + \frac{180035}{6144}\zeta_5\right) C_A^4 \Big]\, , \\
  Z_{gg,4}^{(n_s)} &= \frac{a^4}{\eps}\Big[ \left(\frac{13}{8} - \frac{1117}{32}\zeta_3 + \frac{1615}{32}\zeta_5\right) d_4^{AA}
           +  \left(- \frac{2777}{384} - \frac{16901}{768}\zeta_3 + \frac{171}{32}\zeta_4 + \frac{10285}{384}\zeta_5\right) C_A^4 \Big]\, , \\
  Z_{ff,4} &= \frac{a^4}{\eps}\Big[ \left(\frac{3}{2} - \frac{921}{32}\zeta_3 + \frac{615}{32}\zeta_5\right) d_4^{AA}
           + \left(- \frac{135}{8} - \frac{7615}{256}\zeta_3 + \frac{261}{32}\zeta_4 + \frac{5345}{128}\zeta_5\right) C_A^4 \Big]\, , \\
  Z_{ffg,4}^{(d)} &= \frac{a^4}{\eps}\Big[ \left(\frac{281}{128} - \frac{1219}{32}\zeta_3 + \frac{13225}{512}\zeta_5\right) d_4^{AA} 
           + \left(- \frac{128401}{6144} - \frac{257245}{6144}\zeta_3 + \frac{1395}{128}\zeta_4 + \frac{693155}{12288}\zeta_5\right) C_A^4 \Big]\, ,\\
  Z_{ffg,4}^{(n_s)} &= \frac{a^4}{\eps}\Big[ \left(\frac{37}{16} - \frac{2959}{64}\zeta_3 + \frac{2845}{64}\zeta_5\right) d_4^{AA} 
           + \left(- \frac{15737}{768} - \frac{62591}{1536}\zeta_3 + \frac{693}{64}\zeta_4 + \frac{42355}{768}\zeta_5\right) C_A^4 \Big]\, .
\end{align}
\end{widetext}

The identification of the iDRED form factors with physical fields and vertices must be made only after taking the physical limit $\eps\to0$, as explained in Sec.~\ref{sec:prestige}. In this limit, the $\delta^{(d)}$ form factors correspond to the gauge field, while the $\delta^{(n_s)}$ form factors correspond to the scalar field of \neqt SYM. The four-loop anomalous dimensions are consequently obtained from the simple-pole counterterms as
\begin{align}
     \gamma^{(4)}_{gg}
     &=\lim_{\eps\to0}4\eps\,Z_{gg,4}^{(d)}\,,\\
     \gamma^{(4)}_{ss}
     &=\lim_{\eps\to0}4\eps\,Z_{gg,4}^{(n_s)}\,,\\
     \gamma^{(4)}_{ff}
     &=\lim_{\eps\to0}4\eps\,Z_{ff,4}\,,\\
     \gamma^{(4)}_{cc}
     &=\lim_{\eps\to0}4\eps\,Z_{cc,4}\,,\\
     \gamma^{(4)}_{ccg}
     &=\lim_{\eps\to0}4\eps\,Z_{ccg,4}\,,\\
     \gamma^{(4)}_{ffg}
     &=\lim_{\eps\to0}4\eps\,Z_{ffg,4}^{(d)}\,,\\
     \gamma^{(4)}_{ffs}
     &=\lim_{\eps\to0}4\eps\,Z_{ffg,4}^{(n_s)}\,.
\end{align}
The corresponding four-loop $\beta$-function coefficients are
\begin{align}
    \beta^{(4)}_{ccg}
    &=a(4\gamma^{(4)}_{ccg}
      -4\gamma^{(4)}_{cc}-2\gamma^{(4)}_{gg})\,,
      \label{eq:b-ccg}\\
    \beta^{(4)}_{ffg}
    &=a(4\gamma^{(4)}_{ffg}
      -4\gamma^{(4)}_{ff}-2\gamma^{(4)}_{gg})\,,\\
    \beta^{(4)}_{ffs}
    &=a(4\gamma^{(4)}_{ffs}
      -4\gamma^{(4)}_{ff}-2\gamma^{(4)}_{ss})\,.
\end{align}
Substituting the counterterms with their full gauge-parameter dependence, given in Appendix~\ref{app:4loop-CTs-xi}, we obtain
\begin{equation}
    \beta^{(4)}_{ccg}
    =\beta^{(4)}_{ffg}
    =\beta^{(4)}_{ffs}
    =0\,.
\end{equation}
Thus, our four-loop calculation shows that iDRED preserves gauge and chiral symmetry simultaneously in \neqt SYM and hence preserves SUSY. In particular, all three independent vertex $\beta$-function coefficients vanish at four loops. This is consistent with the one-loop exactness of the \neqt SYM $\beta$-function predicted by the NSVZ result \cite{Novikov:1983uc}. 
We also see that the computations in iDRED do not need to be mapped via any scheme transformation to match the NSVZ result for \neqt SYM, as was stated for cDRED in \cite{Jack:1998uj,Jack:1996cn}. 
The consistency of iDRED has two essential ingredients. First, the Dirac algebra is kept in the exact integer dimension $D$, so no ill-defined $\gamma_5$ is introduced in non-integer dimensions. Second, DRED is implemented without splitting the original diagrams, thereby preserving the full combinatorial identity \eqref{eq:breakthrough}. The dimension-sum property is thus maintained, and no terms required by DRED are omitted.

One might ask whether iDRED can be used to identify correction terms that could simply be added to conventional split prescriptions. In general, it cannot: the consistency of iDRED follows from performing the calculation before the dimensional split, which preserves the complete combinatorial identity. A calculation that starts from a split prescription has no independent first-principles rule for reconstructing the omitted terms. Adding them by hand would amount to implementing iDRED indirectly and less efficiently.

In closing, we note that in superspace~\cite{Gates:1983nr,Wess:1992cp} the
chirality and Weyl-spinor structure are encoded in the strictly four-dimensional
algebra of the superderivatives $D_\alpha$ and $\bar D_{\dot\alpha}$. After
this algebra has been simplified and the Grassmann integrations performed, the
loop numerators contain traces over products of $\sigma$-matrices, which include
a term proportional to the Levi-Civita tensor $\epsilon^{\mu\nu\rho\sigma}$.
Contracting this tensor with $d$-dimensional loop momenta leads to the same
$\gamma_5$ ambiguity that arises in component DRED. We therefore expect that a
superspace calculation would require the same prescription for such contractions
as used here, and would not by itself avoid this issue.

\section{Applications to Non-SUSY Theories}\label{sec:axial-cu}
In this section, we present preliminary applications to axial currents in QED and QCD to demonstrate the applicability of iDRED beyond supersymmetric theories. We restrict ourselves to the bare (unrenormalized) level. A more detailed analysis, including a complete renormalization using the $R$-operation, will be presented in future work.

The bare quantities are sufficient to establish chirality invariance in iDRED. Indeed, if the regularization preserves a given symmetry, the corresponding Ward identities hold already at the bare level. 
The linearity of the $R$-operation then preserves the Ward identities also at the renormalized level.

\subsection{Non-Anomalous Axial Currents}
As discussed in Sec.~\ref{sec:larin}, the most widely used prescription for treating non-singlet axial currents in dimensional regularization is the Larin scheme. This scheme breaks chiral symmetry at the intermediate stages of the calculation and restores it through a finite renormalization.

We have performed calculations in iDRED up to three loops for the matrix elements
$\langle\psi\,J^{5,\mathrm{ns}}_\mu\,\bar\psi\rangle$ and
$\langle\psi\,J^{\mathrm{ns}}_\mu\,\bar\psi\rangle$. They demonstrate that the following Ward identity for amputated correlators holds exactly at the bare level, without requiring any finite renormalization:
\begin{equation}
\begin{aligned}
    &\int d^dx\,e^{-i q \cdot x}
    \langle\psi(k_1)\,J^{5,\mathrm{ns}}_\mu(x)\,\bar\psi(k_2)\rangle^{\mathrm{bare}}\\
    ={}&
    \int d^dx\,e^{-i q \cdot x}
    \langle\psi(k_1)\,J^{\mathrm{ns}}_\mu(x)\,\bar\psi(k_2)\rangle^{\mathrm{bare}}
    \,\gamma_5 \, .
\end{aligned}
\label{eq:antic-wi}
\end{equation}
We have verified this identity for both of the following kinematic configurations:
$q^2\neq 0$ with $k_1^2=k_2^2=0$ (on-shell), and
$q^\mu=0$ with $k_1^2=k_2^2\neq 0$ (off-shell).
By contrast, repeating the same calculation in the Larin scheme at the bare level reproduces the finite renormalization constant $Z_5^{\mathrm{ns}}$ quoted in the literature, including its subleading $\mathcal{O}(\eps)$ terms; see
\cite{Larin:1991tj,Larin:1993tq,Zijlstra:1992kj,Chen:2021gxv,Pati:2026upt}.

We add a remark concerning the naive anticommuting $\gamma_5$ prescription sometimes used in the literature to obtain the Ward identity~\eqref{eq:antic-wi} directly in DREG. Such a prescription does not, by itself, define a consistent treatment of $\gamma_5$: its algebraic properties must be specified explicitly. Otherwise, inconsistencies can arise in more complicated calculations. For example, consider an insertion of $J^{5,\mathrm{ns}}_\mu$ into a correlator involving pseudoscalar fields in a closed fermion loop. Different uses of $\gamma_5$ in the same calculation may then lead to conflicting prescriptions. In iDRED, by contrast, $\gamma_5$ is defined in an integer-dimensional Dirac algebra, where it genuinely anticommutes with the Dirac matrices while preserving the cyclicity of the trace.

An even stronger test of chiral invariance in iDRED is provided by the conservation of the non-singlet axial current. In our calculation, this holds already at the integrand level, before loop integration, using the following telescoping identity:
\begin{equation}
    \sla q\,\gamma_5 \;=\; \sla p\,\gamma_5 \;+\; \gamma_5\,(\sla p-\sla q)\;.
\end{equation}
Denoting the momentum-space amputated 1PI vertex correlator of the non-singlet axial current in Eq.~\eqref{eq:antic-wi} as $T_5^\mu(k_1,k_2)$, and the
1PI fermion propagator with momentum $k$ as $\Sigma(k)$, we have:
\begin{equation}
       q_\mu T_5^\mu(k_1,k_2) = [\;\Sigma(k_1)-\Sigma(k_2)\;]\,\gamma_5\, .
\end{equation}
It is a well-known fact that the above relation implies the non-renormalization of the non-singlet axial current.
This property is not realized in the Larin scheme, where chiral symmetry is restored only after the appropriate finite renormalization. Consequently, no finite renormalization of the non-singlet axial current is required in iDRED, and
\begin{equation}
    Z_5^{\mathrm{ns}} = 1
    \qquad \text{in iDRED}.
\end{equation}

\subsection{The Axial-Vector Anomaly with iDRED}\label{sec:ax-anom}

For amplitudes involving the chiral anomaly, we must address a subtle issue concerning the foundational axioms of dimensionally regularized integrals, in particular translation invariance, cf., e.g., \cite{vasquezmozo2015anomalies}.
We will show that, within the framework of ordinary dimensionally regularized integrals, the anomaly of the physical theory cannot be recovered by taking the physical limit. We will then resolve this issue by studying the Fujikawa derivation of the anomaly in iDRED. This allows us to obtain the one-loop exact form of the ABJ anomaly in QED, without the need for additional symmetry-restoring counterterms.

One of the fundamental axioms of DREG is the translation invariance of loop integrals. 
In particular, a shift of the integration variables leaves the integral unchanged:
\begin{equation}\label{eq:translation}
\int\prod d^dk_i\: d^dl\:\:
\bigl[I(l,\{k_i\})-I(l-c,\{k_i\})\bigr] = 0\;,
\end{equation}
where $l$ and $\{k_i\}$ denote the loop momenta appearing in the
integrand $I$. Infinitesimally, this property is equivalent to the
vanishing of surface terms:
\begin{equation}\label{eq:surface-integral}
c^\mu\int d^dl\ \partial_\mu I = 0\;.
\end{equation}
The situation is different if the integral is evaluated directly in
exactly four dimensions. In this case, the corresponding surface term
can be finite and non-vanishing whenever the original integral is
ultraviolet divergent. To illustrate this, consider the following
linearly divergent integral in four dimensions:
\begin{equation}
    \int d^4l\ \frac{l^\sigma}{l^2\,(l-p)^2}\;.
\end{equation}
The leading contribution to the corresponding surface term under a
shift of the loop momentum is obtained from the large-$l$ behavior
of the integrand. Higher-order terms in $p$ give vanishing surface
integrals. We therefore find
\begin{equation}
\begin{aligned}
c^\rho\int d^4l\;\partial_\rho
\frac{l^\sigma}{l^4}
&=
c^\rho\lim_{r\to\infty}
\int_{|l|<r}d^4l\;
\partial_\rho\frac{l^\sigma}{l^4}
\\
&=
c^\rho\lim_{r\to\infty}
\oint_{|l|=r}dS_\rho\,
\frac{l^\sigma}{l^4}
\\
&=\frac{\pi^2}{2}\,c^\sigma\;.
\end{aligned}
\end{equation}
The limit exists because the surface integral is independent of $r$ in exactly four dimensions.
By contrast, evaluating the corresponding integral by analytic continuation in DREG gives zero, in accordance with the translation invariance of the dimensionally regularized integral.

This difference does not represent a failure of DREG.
Rather, it reflects the fact that direct evaluation in exactly four dimensions and analytic continuation in the spacetime dimension need not give the same result for divergent integrals.
Their difference is a finite local term, which can be absorbed into a finite renormalization.
This can be seen explicitly in the one-loop electron self-energy in Feynman gauge. 
The difference between two loop-momentum assignments in the direct four-dimensional calculation is
\begin{equation}
\begin{aligned}
   \Sigma^{d=4}_k(p)-\Sigma^{d=4}_{k-c}(p)
   \:\Big|_{1\,\mathrm{loop}}
   =\pi^2\slash\!\!\!{c}\;.
\end{aligned}
\end{equation}
Here, the subscripts specify the loop-momentum assignments, while $p$ denotes the external momentum. 
This additional local contribution can be absorbed by a local gauge transformation $\psi(x)\to\exp(i\,c\cdot x)\psi(x)$, accompanied by the associated transformation of the gauge field.
 
Similarly, for the one-loop photon self-energy, choosing
$c^\mu=\alpha p^\mu$ gives
\begin{equation}
\begin{aligned}
   \Pi^{d=4}_{k+c}(p)-\Pi^{d=4}_{k}(p)
   \:\Big|_{1\,\mathrm{loop}} \!\!\!\!\!
   = \frac{2\pi^2}{3}\,\alpha(1-\alpha)\,
   \big(2p^\mu p^\nu+\delta^{\mu\nu}p^2\big)\;.
\end{aligned}
\end{equation}
This is again a local polynomial in the external momentum. Thus,
although the direct four-dimensional evaluation can depend on the
choice of loop-momentum assignment, the resulting ambiguity is
restricted to local terms and can be described in terms of finite
renormalizations. DREG, in contrast, preserves
translation invariance exactly.

This freedom in the treatment of finite local terms is closely related
to the ambiguity encountered in the analysis of the axial-vector
anomaly in \cite{Gerstein:1969cx}. In particular, different choices
for the finite local terms associated with surface contributions can
redistribute the anomaly between the axial-vector and gauge Ward
identities. Requiring gauge invariance fixes this freedom and thereby
determines the form of the axial-vector anomaly.

\subsection{The Fujikawa Anomaly in iDRED}\label{sec:fuj-idred}
To establish the axial-vector anomaly in iDRED, we first recall Fujikawa's derivation~\cite{Fujikawa:1980eg}, which provides a particularly transparent way to implement the requirement of gauge invariance.
Under a variation of the fields in the path integral, two contributions arise: the variation of the functional integration measure and the variation of the action. Schematically, these contributions are
\begin{equation}
    \langle\delta\mathcal{J}\rangle
    +\langle\delta S\rangle \, ,
\end{equation}
where $\delta\mathcal{J}$ denotes the variation of the Jacobian of the field transformation from the identity transformation, while $\delta S$ is the variation of the action.
For a classical symmetry, the latter vanishes.
For the symmetry to survive at the quantum level, the Jacobian must also be trivial.
A non-trivial Jacobian therefore gives rise to a quantum anomaly.
In the case of the singlet chiral transformation \eqref{eq:sing-sym}, the classical action is chirally invariant, but the fermion measure is not.
The resulting non-trivial Jacobian gives rise to the axial-vector anomaly.

Following the same steps as in the four-dimensional Fujikawa derivation \cite{Fujikawa:1980eg}, we obtain the axial-vector anomaly in iDRED:
\begin{equation}
\begin{aligned}
    {\cal{A}}(x,d)=& \lim_{\Lambda\to\infty}
    \int\frac{d^d l}{(2\pi)^d}
    \tr\Bigl[\gamma_5\,e^{-il\cdot x}
    e^{-\slash\!\!\!\!{\cal{D}}^2/\Lambda^2}e^{il\cdot x}\Bigr]\\
    =&\lim_{\Lambda\to\infty}
    \int\frac{d^d l}{(2\pi)^d}e^{-l^2/\Lambda^2}\,\\
  &\times\tr\Bigl[\gamma_5\exp\Bigl(
    \frac{2il\cdot {\cal{D}}+{\cal{D}}^2}{\Lambda^2}
    -\frac{ig}{2}\frac{\Sigma^{MN}F_{MN}}{\Lambda^2}
    \Bigr)\Bigr]\, .
\end{aligned}
  \label{eq:rescaled}
\end{equation}
Here, $e^{-\slash\!\!\!\!{\cal{D}}^2/\Lambda^2}$ is the gauge-covariant heat kernel, with ${\cal{D}}^M=\partial^M-igA^M$ the covariant derivative, $\slash\!\!\!\!{\cal{D}}={\cal{D}}^M\Gamma_M$, and $\Sigma^{MN}=\tfrac{1}{2}[\,\Gamma^M,\Gamma^N\,]$.
The parameter $\Lambda$ is the auxiliary heat-kernel regulator.
The gauge-covariant form of the heat kernel ensures that the regularization of the fermion measure respects gauge invariance.
Evaluating the trace gives
\begin{equation}
  {\cal{A}}(x,d)=-\frac{g^2}{2}\,
  \frac{\Lambda^{d-4}}{(4\pi)^{d/2}}\;
  \epsilon^{MNPQ}F_{MN}F_{PQ}
  +\mathcal{O}\bigl(\Lambda^{d-6}\bigr)\;.
  \label{eq:result}
\end{equation}
The same local anomaly density is obtained in conventional DREG when the $\gamma_5$ algebra is treated using the BMHV prescription.

There are, however, two possible orders in which to take the limits $d\to4$ and $\Lambda\to\infty$, and they do not commute:
\begin{align}
 \mathrm{(physical)}\quad&
 \lim_{\Lambda\to\infty}\lim_{d\to4}{\cal{A}}(x,d)
 ={\cal{A}}(x,4)\neq0,\label{eq:dthenM}\\[2ex]
 \mathrm{(unphysical)}\quad&
 \lim_{d\to4}\lim_{\Lambda\to\infty}{\cal{A}}(x,d)
 =0.\label{eq:Mthend}
\end{align}
The first order of limits recovers the physical four-dimensional anomaly.
However, it is not the order of limits obtained when the heat-kernel trace is evaluated using ordinary dimensionally regularized integrals.
In that case, the original regularization is defined through the continuation of the integration dimension $d$, rather than through the auxiliary heat-kernel parameter $\Lambda$.
Consequently, the heat-kernel regulator must first be removed at fixed $d$. 
For $\mathrm{Re}(d)<4$, the contribution in Eq.~\eqref{eq:result} then vanishes as $\Lambda\to\infty$:
\begin{equation}
    {\cal{A}}(x,d)\Big|_{\text{iDRED,DREG}}
    =\lim_{\Lambda\to\infty}{\cal{A}}(x,d)=0.
\end{equation}
Thus, when the heat-kernel trace is evaluated with the ordinary dimensionally regularized integrals, the resulting quantum anomaly vanishes in the physical limit.
This is the obstruction that we must overcome to recover the physical anomaly in iDRED.

In the BMHV prescription, the situation is different.
Since $\gamma_5$ does not anticommute with all Dirac matrices, the regularized action is not invariant under the chiral transformation.
The corresponding explicit breaking of the chiral Ward identity therefore contributes through $\delta S$, rather than arising solely from the Jacobian of the fermion measure.
The restoration of the appropriate Ward identities can require finite symmetry-restoring counterterms.
This should be distinguished from the Adler--Bardeen theorem, which ensures the one-loop exactness of the anomaly coefficient.

In iDRED, by contrast, the Dirac algebra is kept strictly four-dimensional, with a fully anticommuting $\gamma_5$, so that $\delta S=0$ for the classical chiral transformation.
The anomaly must therefore arise from the Jacobian of the fermion measure.
As we have just seen, however, the ordinary dimensionally regularized integrals do not reproduce this Jacobian in the physical limit.
To recover the four-dimensional axial anomaly while preserving gauge invariance, we must consequently modify the regularization of the integrals so that the physical order of limits in Eq.~\eqref{eq:dthenM} can be implemented.

\subsection{One-Loop Exact Anomaly with iDRED}
We first show that, when the translation-invariance axiom of dimensionally regularized integrals is imposed, iDRED has no axial anomaly.
This is consistent with the unphysical order of limits in Eq.~\eqref{eq:Mthend}.

As shown in \cite{Adler:1969er,Adler:1969gk}, the derivation of the anomaly using an anticommuting $\gamma_5$ relies on the following telescoping identity:
\begin{equation}
\begin{aligned}
    \tr\!\big[\,S(p-q)\,\slash\!\!\!\! q\gamma_5\,
    S(p)\,\Gamma\,\big]\\
  &\hspace*{-30mm}
    =\, 
    -\tr\!\big[\,\gamma_5\,\Gamma\, S(p-q)\,\big]
    -\tr\!\big[\,\gamma_5\, S(p)\,\Gamma\,\big] \, ,
\end{aligned}
  \label{eq:telegtr}
\end{equation}
where $\Gamma$ denotes all remaining factors on the fermion loop containing the axial-vector current insertion.
This identity decomposes the integrand into two terms.
Summing over all possible insertions of the axial current on the fermion loop then gives the following combination of integrals for a correlator involving the divergence of the axial-vector current:
\begin{equation} \label{eq:translation-inv}
    \langle\partial^\mu J^5_\mu\rangle
    =
    \sum_{\text{all diagrams}}
    \int \bigl[I(l,\{k_i\})-I(l-c,\{k_i\})\bigr] \, .
\end{equation}
Here, $l$ is the loop momentum circulating in the fermion loop, and $c$ is a linear combination of external momenta. 
Since the dimensionally regularized integrals in iDRED obey translation invariance, the right-hand side vanishes.
Thus, any correlator involving the divergence of the axial-vector current vanishes, and iDRED, when used with ordinary dimensionally regularized
integrals, has no axial anomaly. This is precisely what we expect from the unphysical order of limits in Eq.~\eqref{eq:Mthend}.

We therefore need to evaluate the integrals in iDRED in a way that allows us to take the physical order of limits in Eq.~\eqref{eq:dthenM}.
Motivated by the Fujikawa derivation, we introduce the gauge-covariant heat-kernel regulator $\Lambda$ for the fermions.
We refer to this prescription as heat-kernel iDRED.
In the following, we will show that this prescription requires modifications only for a very small class of one-loop diagrams and reduces to ordinary iDRED for all other diagrams.

The gauge-covariant heat kernel acts on the fermionic fields and therefore modifies only fermion lines. 
A complete mathematical formulation of its implementation in perturbative diagrams will be presented elsewhere, since it requires additional formalism that is not needed for the analysis here.
For our purposes, the essential effect of the heat kernel can be expressed schematically as a modification of the integration measure associated with each individual fermion-loop integration:
\begin{equation}
   \int d^dl
   \ \longrightarrow\
   \int d^dl\,
   \exp\bigl(-(l-c-gA^aT^a)^2/\Lambda^2\bigr)\;.
\end{equation}
This expression is shorthand for the corresponding gauge-covariant heat-kernel insertion, including the appropriate operator ordering and gauge-field insertions.
In particular, the connection $gA^a_\mu T^a$ generates additional gauge-field vertices at all possible positions along the fermion line.
Throughout this section, by a \emph{single-loop integral} we mean an individual integration $\int d^dl$ associated with a fermion loop within a diagram, rather than the integral corresponding to the entire diagram.

The center $c^\mu$ of the Gaussian is a linear combination of external momenta determined by the explicit implementation of the heat kernel.
We leave its precise form implicit for now.
As discussed below, the freedom associated with this choice manifests itself as a finite-renormalization freedom, which can be fixed at all loop orders from a single one-loop calculation.

The Gaussian damping factor serves an essential purpose: it regulates ultraviolet-divergent single-loop integrals while retaining DREG for the integration.
In this way, the translation invariance of the ordinary dimensionally regularized integral is modified for these ultraviolet-divergent integrals, while gauge covariance is
maintained by the heat-kernel construction, provided the prescription is implemented consistently. 
In the following, we assume that any infrared divergences are regulated separately, for example by introducing masses, and do not affect the ultraviolet analysis.

The Gaussian damping factor replaces the ultraviolet divergence regulated by $d$ with dependence on the auxiliary scale $\Lambda$.
The integral is then ultraviolet finite at fixed $\Lambda$, allowing us to take the limit $d\to4$ first.
Subsequently, taking $\Lambda\to\infty$ restores the ultraviolet divergences, now appearing as powers and logarithms of $\Lambda$.
We have therefore implemented the physical order of limits in Eq.~\eqref{eq:dthenM}.

At first sight, this prescription appears to make iDRED computationally impractical. 
The integrals become more complicated, their ultraviolet divergences are no longer expressed as poles in $\eps$, and the integration-by-parts reduction techniques normally used in multi-loop calculations appear to be unavailable because they rely on the vanishing of surface terms.
However, we will argue that the Gaussian damping factor is needed only for a very small class of diagrams: the one-loop axial-vector--vector--vector (AVV) triangle and AVVV box.
For these diagrams, the damping factor can be incorporated directly into the Gaussian structure of the Schwinger parametric representation.
All other integrals can then be evaluated using ordinary DREG.

Our argument rests on the following observations.

First, for ultraviolet-convergent single-loop integrals with degree of divergence $\omega<0$, the limits $d\to4$ and $\Lambda\to\infty$ commute. 
We can therefore remove the damping factor by taking $\Lambda\to\infty$ first, without changing the physical result. 
Hence,
\begin{quote}
\emph{A single-loop integral with $\omega<0$ does not require
the Gaussian damping factor.}
\end{quote}
Second, ordinary DREG preserves gauge invariance in the absence of $\gamma_5$. 
We conjecture that, as a consequence, the limits $d\to4$ and $\Lambda\to\infty$ commute for every single-loop integral that contains no $\gamma_5$.
A general mathematical proof of this statement will be given elsewhere.
For the purposes of the present work, we formulate it as the following conjecture:
\begin{quote}
\emph{A single-loop integral that contains no $\gamma_5$
does not require the Gaussian damping factor.}
\end{quote}
This conjecture is consistent with the successful application of DREG to theories and amplitudes without chiral structures.

Finally, since $\gamma_5$ anticommutes with the Dirac matrices in iDRED, it can be moved along an open fermion line and ultimately taken outside the corresponding loop integral.
Consequently, only closed fermion loops containing $\gamma_5$ need to be considered.

Combining these observations leads to our main conjecture:
\begin{quote}
{\bf{Conjecture~1}}:
\emph{In heat-kernel iDRED, the Gaussian damping factor is required only for closed fermion single-loop integrals that contain $\gamma_5$ and have $\omega\geq0$. 
For these integrals, the prescription is}
\begin{equation}\label{eq:heat-kernel}
   \int d^dl
   \ \longrightarrow\
   \int d^dl\,
   \exp\bigl(-(l-c-gA^aT^a)^2/\Lambda^2\bigr)\;.
\end{equation}
\emph{All other integrals can be evaluated using ordinary dimensionally regularized iDRED integrals.}
\end{quote}
In the following discussion and in the next section, we provide computational evidence supporting this conjecture.

An immediate consequence of Conjecture~1 is that heat-kernel iDRED is equivalent to ordinary iDRED for non-anomalous chiral diagrams.
This explains why our previous calculations in four-loop SYM theory and for non-singlet axial currents required no additional damping factor.
In the SYM calculations, the fermion loops containing $\gamma_5$ were at most logarithmically divergent before tensor reduction.
However, after contraction with the Levi-Civita tensor, only ultraviolet-convergent integrals survive.
Thus, the relevant fermion-loop integrals have $\omega<0$ and do not require the damping factor. 
In the non-singlet QCD diagrams, on the other hand, there are no closed fermion loops containing $\gamma_5$, so the second observation applies.

Power counting further shows that, in renormalizable calculations involving an axial-current insertion, Conjecture~1 requires the damping factor only for the AVV triangle and AVVV box subgraphs shown in Eq.~\eqref{eq:avv-triangle}.
These are precisely the classes of diagrams associated with the axial anomaly in~\cite{Adler:1969er,Adler:1969gk,Bardeen:1969,Gerstein:1969cx,Bell:1969ts}.
They are the only closed fermion loops containing $\gamma_5$ with $\omega\geq0$; no other closed fermion loop with a higher degree of divergence can occur for a renormalizable axial-current insertion.
Furthermore, the additional gauge connection $gA^a_\mu T^a$ contributes only to the triangle diagram, and only in the non-Abelian case. 
For the box diagram, the corresponding contribution vanishes by the Jacobi identity.

We therefore need to evaluate the heat-kernel-regulated integrals only for these one-loop diagrams. 
This is a one-time calculation that can be performed straightforwardly using Schwinger parameters.
Since the Gaussian damping factor renders the integrals ultraviolet finite, the resulting four-dimensional values can subsequently be used whenever the triangle or box occurs as a subgraph at higher loop orders.
There is therefore no need to repeat the heat-kernel calculation at higher orders. 
Infrared divergences are separate from this ultraviolet analysis and must be treated independently, for example by subtraction or by introducing an infrared regulator.

\subsection{Axial Anomaly in the Abelian Case}
\label{sec:abelian-anomaly}
We first establish the one-loop exactness of the axial anomaly in the
Abelian case. In this case, the gauge-field term $gA^aT^a$ in the
damping factor~\eqref{eq:heat-kernel} can be omitted. The extension to
the non-Abelian case requires this term and additional mathematical
formalism. Since the purpose of the present article is to provide a
proof of concept, we first discuss the Abelian case in detail and
summarize the main steps of the non-Abelian extension at the end of
this section.

We consider the correlator
\begin{equation}
    \Gamma^{\mu\alpha\beta}
    =
    \int d^dx\,e^{-iq\cdot x}\,
    \bra{A^\alpha(k_1)A^\beta(k_2)}
    \bigl(\bar\psi\gamma^\mu\gamma_5\psi\bigr)
    \ket{0}\,,
\end{equation}
with on-shell external photons,
\begin{equation}
    k_1^2=k_2^2=0\,,
    \qquad q=k_1+k_2\,.
\end{equation}
Our aim is to show that heat-kernel iDRED gives the ABJ relation
\begin{equation}
\begin{aligned}
    \bra{A^\alpha(k_1)A^\beta(k_2)}&\,\partial_\mu(\bar\psi\gamma^\mu\gamma_5\psi)\,\ket{0}\\[2pt]
    &\hspace*{-20mm} =
      -\frac{e^2}{8\pi^2}\bra{A^\alpha(k_1)A^\beta(k_2)}\,F^{\mu\nu}\widetilde{F}_{\mu\nu}\,\ket{0}\, ,
\end{aligned}
\label{eq:abelian-abj}
\end{equation}
where $e$ denotes the QED coupling and the dual field strength is defined by $\widetilde F_{\mu\nu}=(\epsilon_{\mu\nu\rho\sigma}/2) F^{\rho\sigma}$.
In momentum space, the left-hand side of Eq.~\eqref{eq:abelian-abj} is obtained from
\begin{equation}\label{eq:q-contr}
    iq_\mu\Gamma^{\mu\alpha\beta}\,.
\end{equation}

The telescoping identity~\eqref{eq:telegtr}, together with translation
invariance of the ordinary dimensionally regularized integrals,
Eq.~\eqref{eq:translation-inv}, implies that contributions to the
axial divergence cancel whenever the corresponding fermion-loop
integrals are evaluated without Gaussian damping. According to
Conjecture~1, the potentially non-vanishing contributions can
therefore arise only from closed fermion single-loop integrals containing
$\gamma_5$ whose ultraviolet degree of divergence satisfies
$\omega\geq0$.

For the correlator considered here, such divergent single-loop integrals are contained in subgraphs such as the AVV triangle,
\begin{equation}\label{eq:avv-triangle}
     \singletTriangleunlab[0.6]\, ,
\end{equation}
which is the one-loop contribution to Eq.~\eqref{eq:q-contr}. The other candidate with a divergent single-loop integral is the AVVV box,
\begin{equation}\label{eq:avv-box}
     \singletBoxunlab[0.6]\, .
\end{equation}
In the Abelian theory, the latter vanishes after summing the
orientations of the fermion loop, by Furry's theorem.

Higher-loop corrections to the AVV triangle vanish in the axial-divergence correlator of Eq.~\eqref{eq:abelian-abj}.
This is because even though the two-loop triangle as a whole is divergent,
the fermion single-loop integral has $\omega<0$, i.e., it is convergent.
Conjecture~1 then implies that translation invariance holds and the
telescoping identity \eqref{eq:telegtr} makes those diagrams cancel.
This is the same reasoning that is also used in the proof of the Adler--Bardeen theorem, cf.~\cite{Adler:1969er}.

Subject to this cancellation, the only surviving contribution to the
axial divergence is the damped AVV triangle subgraph:
\begin{equation}\label{eq:all-order-axial}
    iq_\mu\Gamma^{\mu\alpha\beta}
    =
    \singletTriangleBlob[0.6]\, .
\end{equation}
The remaining loop integrations beyond the AVV triangle do not have a $\gamma_5$, 
hence due to Conjecture~1 they are evaluated with ordinary iDRED.
Only the anomalous triangle subgraph carries the Gaussian damping
factor. Since the theory is Abelian, the gauge-field term in that
factor is absent.

After summing the two orientations of the fermion loop and applying
the telescoping identity, the contraction of the triangle with the
external momentum can be written as
\begin{equation}\label{eq:tri-telescoped}
\begin{aligned}
  q_\mu\mathcal{I}^{\mu\alpha_1\beta_1}_{\triangle}
  &=
  \frac{ie^2}{(2\pi)^d}
  \int d^dl\,e^{-(l-c)^2/\Lambda^2}
  \\
  &\hspace*{-10mm} \times
  \Big\{
      [F(l+k_1)-F(l)]
      +[G(l+k_2)-G(l)]
  \Big\}\, ,
\end{aligned}
\end{equation}
where
\begin{equation}
\begin{aligned}
    F(l)
    &=
    \frac{
    \mathrm{Tr}\big[
       \gamma_5\gamma^{\alpha_1}
       \slash\!\!\! l\gamma^{\beta_1}
       (\slash\!\!\! l-\slash\!\!\! k_2)
    \big]
    }{l^2(l-k_2)^2}\,,
    \\
    G(l)
    &=
    \frac{
    \mathrm{Tr}\big[
       \gamma_5\gamma^{\beta_1}
       \slash\!\!\! l\gamma^{\alpha_1}
       (\slash\!\!\! l-\slash\!\!\! k_1)
    \big]
    }{l^2(l-k_1)^2}\, .
\end{aligned}
\end{equation}
Here, $c^\mu$ is the center of the Gaussian damping factor. It is a
linear combination of the external momenta and will be fixed below.

The differences in Eq.~\eqref{eq:tri-telescoped} are the origin of the
surface contribution. To see how the Gaussian center enters, one
expands the shifted Gaussian for large $\Lambda$:
\begin{equation}
    e^{-(l-c)^2/\Lambda^2}
    =
    e^{-l^2/\Lambda^2}
    \left[
       1+\frac{2c\cdot l}{\Lambda^2}
       +\mathcal O(\Lambda^{-2}c^2)
    \right]\, .
\end{equation}
The terms independent of $c^\mu$ cancel between the shifted
integrands. The leading non-vanishing contribution is therefore
linear in $c^\mu$. After using the explicit traces in
$F(l)$ and $G(l)$, the relevant ultraviolet part reduces to the
surface-integral structure represented by
\begin{equation}\label{eq:master}
    \int d^dl\,
    \frac{2c\cdot l}{\Lambda^2}\,
    e^{-l^2/\Lambda^2}\,
    \frac{l^\mu}{l^4}
    =
    \frac{\pi^2}{2}\,
    c^\mu\Lambda^{d-4}
    +\mathcal O(\Lambda^{d-6})\, .
\end{equation}
In particular, the finite contribution in the physical limit is
controlled by the leading term in this expression.

As discussed in Sec.~\ref{sec:fuj-idred}, the physical limit in
heat-kernel iDRED requires taking $d\to4$ before
$\Lambda\to\infty$. Thus,
\begin{equation}
    \lim_{\Lambda\to\infty}\lim_{d\to4}
    \Lambda^{d-4}=1\, ,
\end{equation}
whereas all terms of order $\Lambda^{d-6}$ vanish. The other loop
integrations in the diagram do not require this order of limits:
as discussed above, the relevant limits commute for those integrals, 
and hence we can compute the ordinary $\eps$ expansions of those integrals.

Conversely, if the $\Lambda\to\infty$ limit in
Eq.~\eqref{eq:master} is taken first at fixed $\mathrm{Re}(d)<4$,
the result vanishes. This is precisely the unphysical order of limits
discussed in Eq.~\eqref{eq:Mthend}, and reproduces the absence of the
anomaly when the heat-kernel regulator is removed before taking the
four-dimensional limit.

We now write the Gaussian center as
\begin{equation}
    c^\mu=c_1 k_1^\mu+c_2 k_2^\mu\, ,
\end{equation}
since $k_1$ and $k_2$ are the only independent external momenta.
In the physical limit, the triangle calculation gives
\begin{equation}
    q_\mu\mathcal{I}^{\mu\alpha_1\beta_1}_{\triangle}
    =
    \frac{ie^2}{4\pi^2}
    (1-c_1+c_2)\,
    \epsilon(k_1,k_2,\alpha_1,\beta_1)\, ,
\end{equation}
where
\begin{equation}
    \epsilon(k_1,k_2,\alpha_1,\beta_1)
    =
    \epsilon^{\mu\nu\alpha_1\beta_1}
    k_{1\mu}k_{2\nu}\, .
\end{equation}

The result is finite and local. The dependence on $c_1$ and $c_2$
therefore parametrizes a finite local ambiguity in the distribution
of the anomaly between the axial and vector Ward identities. We fix
this ambiguity by requiring the vector Ward identities to hold.
The two contractions are
\begin{align}
    k_{1\alpha_1}
    \mathcal{I}^{\mu\alpha_1\beta_1}_{\triangle}
    &=
    \frac{ie^2}{4\pi^2}(1-c_2)\,
    \epsilon(k_1,k_2,\mu,\beta_1)\,,
    \label{eq:vector-wi-one}
    \\
    k_{2\beta_1}
    \mathcal{I}^{\mu\alpha_1\beta_1}_{\triangle}
    &=
    -\frac{ie^2}{4\pi^2}c_1\,
    \epsilon(k_1,k_2,\mu,\alpha_1)\, .
    \label{eq:vector-wi-two}
\end{align}
Requiring both contractions to vanish gives
\begin{equation}
    c_1=0,\qquad c_2=1\,,
\end{equation}
and hence
\begin{equation}
    c^\mu=k_2^\mu\, .
\end{equation}
With this choice, the axial divergence becomes
\begin{equation}\label{eq:tria-value}
    q_\mu\mathcal{I}^{\mu\alpha_1\beta_1}_{\triangle}
    =
    \frac{ie^2}{2\pi^2}\,
    \epsilon(k_1,k_2,\alpha_1,\beta_1)\,.
\end{equation}
This is analogous to the analysis of the partially conserved axial current (PCAC) relation in~\cite{Gerstein:1969cx}.

A rigorous implementation of the fermionic heat kernel would fix
the Gaussian center $c^\mu$ directly, without requiring the additional
condition from the vector Ward identities. This implementation,
including the operator ordering and gauge-field dependence of the
kernel, will be presented elsewhere. For the present proof of
concept, the vector Ward identities provide an unambiguous
prescription for fixing the finite local ambiguity.

Once fixed, the value of $c^\mu$ is determined
and does not have to be readjusted at higher
perturbative orders. Furthermore, the same value can also be used
in the non-Abelian case, to be discussed in Sec.~\ref{sec:non-abelian-anomaly}.

The tree-level Feynman rule for the operator
$F^{\mu\nu}\widetilde F_{\mu\nu}$ is
\begin{equation}
    \ftildef[0.6]
    =
    4\,\epsilon(k_1,k_2,\alpha_1,\beta_1)\, .
\end{equation}
Consequently, Eq.~\eqref{eq:tria-value} implies
\begin{equation}
    iq_\mu\mathcal{I}^{\mu\alpha_1\beta_1}_{\triangle}
    =
    \singletTrianglesubG[0.5]
    =
    -\frac{e^2}{8\pi^2}\,
    \ftildef[0.5]\, .
\end{equation}
Using Eq.~\eqref{eq:all-order-axial}, we obtain
\begin{equation}\label{eq:proven-all-order-axial}
    iq_\mu\Gamma^{\mu\alpha\beta}
    =
    -\frac{e^2}{8\pi^2}\,
    \ftildefBlob[0.6]\,.
\end{equation}
The right-hand side is the diagrammatic representation of the full correlator with an insertion of $F^{\mu\nu}\widetilde F_{\mu\nu}$. 
This establishes the ABJ anomaly relation in the Abelian theory, Eq.~\eqref{eq:abelian-abj}, using heat-kernel iDRED.
As we see, the one-loop exactness holds directly and no symmetry-restoring counterterms are required.

\subsection{Remarks on the Non-Abelian Case}
\label{sec:non-abelian-anomaly}
In the non-Abelian theory, the gauge-field term $gA^aT^a$ in the
damping factor must also be included. Its rigorous treatment
requires the gauge-covariant heat-kernel formalism, which will be
discussed in detail elsewhere. Here we summarize the relevant
one-loop contributions and their relation to the Abelian result.

Using the same Gaussian center $c^\mu=k_2^\mu$ fixed in the Abelian
calculation, the one-loop AVV triangle satisfies the ABJ form of the
anomaly in QCD:
\begin{equation}
\begin{aligned}
    q_\mu\Gamma^{\mu\alpha\beta}_{ab}
    &=
    \frac{ig^2}{2\pi^2}\,
    T_F n_f\,\delta_{ab}\,
    \epsilon(k_1,k_2,\alpha,\beta)\,,
    \\
    k_{1\alpha}\Gamma^{\mu\alpha\beta}_{ab}
    &=0\,,
    \qquad
    k_{2\beta}\Gamma^{\mu\alpha\beta}_{ab}=0\, .
\end{aligned}
\end{equation}
The QED limit, $T_F\to1$ and $n_f\to1$, reproduces
Eq.~\eqref{eq:tria-value}.

The AVVV box, however, does not by itself satisfy the required
non-Abelian anomaly relation. With the gauge-field term in the
damping factor omitted, its axial divergence is
\begin{equation}\label{eq:broken-box-axial}
    q_\mu B^{\mu\alpha\rho\tau}_{abc}
    =
    \frac{ig^3}{8\pi^2}\,
    n_fT_F f^{abc}\,
    \epsilon(q,\alpha,\rho,\tau)\,,
\end{equation}
which is only one quarter of the contribution required by the
ABJ form.

For the non-Abelian case, the corresponding gauge Ward identity for the box is not
a vanishing Abelian identity: it contains the non-Abelian
Slavnov--Taylor terms. In addition to these terms, the calculation
with the gauge-field term omitted leaves an extra finite local
contribution,
\begin{equation}\label{eq:broken-box-gauge}
    k_{1\alpha}B^{\mu\alpha\rho\tau}_{abc}
    =
    \frac{ig^3}{16\pi^4}\,
    n_fT_F f^{abc}
    \Big[
       (\ldots)
       +6\pi^2\epsilon(k_1,\mu,\rho,\tau)
    \Big]\,,
\end{equation}
where $(\ldots)$ denotes the terms required by the
Slavnov--Taylor identity. The term proportional to
$\epsilon(k_1,\mu,\rho,\tau)$ is a gauge-breaking local term and
must be canceled.

Including the gauge-field term $gA^aT^a$ generates further
contributions through gauge-field insertions in the heat-kernel
operator. For the box at order $g^3$, the relevant color structures cancel by
the Jacobi identity. For the triangle at order $g^2$, the corresponding
contribution does not vanish and creates an extra term at order $g^3$ that simultaneously cancels the extra
local gauge-Ward-identity breaking in
Eq.~\eqref{eq:broken-box-gauge} and supplies the missing
three quarters of the axial contribution in
Eq.~\eqref{eq:broken-box-axial}. The resulting box contribution is
\begin{equation}
    q_\mu B^{\mu\alpha\rho\tau}_{abc}
    =
    \frac{ig^3}{2\pi^2}\,
    n_fT_F f^{abc}\,
    \epsilon(q,\alpha,\rho,\tau)\,.
\end{equation}
Thus, after including the gauge-field term in the damping factor,
the box contribution has the required axial divergence and is
consistent with the non-Abelian gauge identities.

The remaining steps then follow the Abelian argument: the
gauge-covariant heat-kernel prescription fixes the anomalous
contribution, while the other loop integrations are treated with
ordinary iDRED. As no other fermion single-loop integrals containing a $\gamma_5$
are divergent, the telescoping identity \eqref{eq:telegtr} makes their contributions 
to the axial divergence vanish and yields the one-loop exact
ABJ form of the anomaly in the non-Abelian theory as well.

It is worth emphasizing that the non-Abelian calculation uses the
same Gaussian center as the Abelian one. No additional finite
adjustment of this center is made: the prescription fixed by the
Abelian vector Ward identities also gives the required
non-Abelian result. This illustrates the universality of the
heat-kernel iDRED prescription.

\section{Conclusions and Future Outlook}\label{sec:glorious-conclusion}
The iDRED formalism introduced in this paper provides a regularization framework that preserves gauge symmetry and non-anomalous chiral symmetry simultaneously. A central strength of the approach is that it was developed from first principles, without tailoring its construction to any particular theory or physical problem. As discussed in Sec.~\ref{sec:no-split}, its mathematical foundations rest on treating Levi-Civita identities as combinatorial relations rather than as structures tied to a particular vector-space dimension, and on extending Kronecker-delta contractions consistently to complex dimensions through the Grothendieck construction.

We have applied iDRED to a non-trivial problem that had remained unresolved within cDRED prescriptions: the four-loop \neqt SYM $\beta$-function. The difficulties encountered in previous calculations were associated with ambiguities in the treatment of $\gamma_5$. Using iDRED, we obtained results consistent with SUSY through a direct calculation. In particular, the four-loop contributions vanish uniformly for the three vertices considered: the ghost-gauge, gaugino-gauge, and Yukawa vertices. This is a particularly significant outcome: a formalism constructed from general mathematical principles, without any assumptions specific to SUSY, resolves a problem in a highly non-trivial supersymmetric theory. Moreover, the calculation is substantially more efficient because the required Dirac traces can be evaluated using identities in integer dimensions.

We also presented preliminary applications of iDRED to non-supersymmetric theories. For the non-singlet axial and vector currents in QCD, we demonstrated through three loops that the relevant Ward identities and current-conservation relations hold directly at the bare level, without requiring a finite renormalization of the non-singlet axial current. In the notation used here, this amounts to
$Z_5^{\mathrm{ns}}=1$.

We then examined the relation between gauge symmetry, chiral symmetry, and the axial anomaly in iDRED, both diagrammatically and through a Fujikawa path-integral analysis. With the ordinary dimensionally regularized loop integrals used in plain iDRED, the axial anomaly vanishes: the corresponding prescription does not reproduce the physical anomalous Ward identity. The Fujikawa analysis makes the origin of this result explicit and identifies the role played by the order in which the heat-kernel regulator and dimensional limits are taken. Thus, iDRED preserves gauge symmetry and non-anomalous chiral symmetry without introducing ambiguities or finite symmetry-restoring renormalizations. For anomalous currents, recovering the physical anomaly requires a modification of the iDRED prescription. We outline the procedure for doing so with a heat-kernel
regulator, but defer its detailed formulation and analysis to future work.

An important next step is therefore to implement an efficient $R$-operation for non-supersymmetric theories, allowing iDRED to be applied systematically to the renormalization of physical amplitudes. The potential applications extend to a broad range of problems involving $\gamma_5$, particularly those for which the existing schemes rely on Ward identities or consistency conditions that are not readily available. One example is the calculation of the four-loop Standard Model Yukawa $\beta$-functions. Further immediate applications include phenomenological calculations involving non-anomalous non-singlet axial currents and pseudoscalar densities. 
The introductory groundwork for anomalous cases has been laid down in this paper and will be pursued further. 
Thus, iDRED offers the prospect of direct and more efficient calculations using integer-dimensional Dirac traces, while avoiding the ambiguities associated with conventional treatments of $\gamma_5$.

\vspace{2mm}
\begin{acknowledgments}
We thank Patrick Gotzler, John Gracey and Raju Venugopalan for discussions.
We acknowledge the use of Claude (Anthropic) and ChatGPT (OpenAI) for code development and writing assistance.
This work has been supported by the European Research Council (ERC) with the ERC Advanced Grant 101095857, {\it Conformal-EIC}.
\end{acknowledgments}

\appendix

\section{Trace Identities for Split DRED}
\label{app:tr}
For the split case, a scalarized integral can be written as
\begin{equation}\label{eq:int-split-app}
    I_{\text{split}{\cal L}}
    =
    \sum_i
    I_i(d)^{\mu_1\ldots\mu_k}\,
    T^i_{\mu_1\ldots\mu_k}(d)\,
    F_i(n_s)\,,
\end{equation}
where $D=d+n_s$ is the integer dimension of the unsplit theory,
$d$ is the dimension of the momentum space, and $n_s$ is the
number of scalar components introduced by the split. The indices
$\mu_i$ indicate that both the momentum-dependent integrands and
the tensors $T^i$, which originate from Dirac traces and
dimensionally reduced gauge-boson vertices, carry $d$-dimensional
spacetime indices. The additional factors $F_i(n_s)$ arise from
the scalar components. Since the scalar indices do not contract
with momenta, but only with one another, they are fully contracted
and therefore do not appear as open indices in a scalarized
integral.

We will show that, in integer dimensions and for compatible
Clifford-algebra representations, split and unsplit DRED give
identical scalarized integrands:
\begin{equation}
    I_{\text{split}{\cal L}}=I_{\text{iDRED}}\,.
\end{equation}
The argument proceeds in two steps. First, we establish the
equality of the momentum-dependent integrands. We then show that
the Dirac traces and vector-index contractions factorize into
their spacetime and scalar parts.

\begin{figure}[t!]
\centering
\includegraphics[width=0.95\linewidth]
{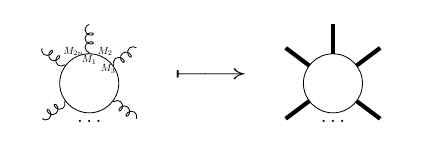}
\caption{\label{fig:chain}
Left: representation of Dirac traces in the unsplit case,
with arrows indicating fermion flow. Right: the corresponding
split fermion loop, in which each thick line can represent either
a spacetime gauge boson or a scalar.}
\end{figure}

Consider the graph combinatorics of a full correlator. For each
unsplit graph, the corresponding split description is obtained by
resolving every internal vector index into its spacetime and scalar
components. Thus, an unsplit vector-boson line corresponds to the
sum over the possible assignments of a gauge-boson or scalar
component in the split description, as denoted in Fig.~\ref{fig:chain}.

For any fixed assignment of vector indices to the two subspaces,
there is a one-to-one correspondence between the momentum
integrands
\[
    I_i(d)_{M_1\ldots M_j}
    \qquad\text{and}\qquad
    I_i(d)_{\mu_1\ldots\mu_j}\,.
\]
Their functional forms are identical: the loop momenta are
$d$-dimensional in both descriptions, and the indices $M_k$ and
$\mu_k$ are dummy indices in the same $d$-dimensional momentum
space whenever they belong to the spacetime subspace. The scalar
assignments do not introduce additional momentum dependence.
Consequently, the momentum-dependent part of each corresponding
term is identical in the split and unsplit descriptions. Summing
over all assignments then reproduces the full unsplit vector-index
contractions.

We now show that the remaining tensor factors also agree. In the
integer-dimensional theory, the vector space decomposes into
spacetime and scalar subspaces. Accordingly, the $D$-dimensional
Kronecker delta coming from the gauge propagator has the block decomposition
\begin{equation}
    \delta_D^{MN}
    =
    \delta_d^{\mu\nu}
    \oplus
    \delta_{n_s}^{mn}\,,
\end{equation}
where the two blocks act in the respective subspaces. Thus, all
vector-index contractions factorize into spacetime contractions
and fully contracted scalar-index factors.

It remains to establish the corresponding factorization of the
Dirac traces. We distinguish two types of traces, which we call
achiral and chiral:
\begin{align}
    \trac[\ldots]
    &\equiv \tr[\ldots]\,,\\
    \trc[\ldots]
    &\equiv \tr[\ldots\gamma_*]\,.
\end{align}
Here, the ellipses denote an arbitrary product of Dirac matrices,
and $\gamma_*$ is the chirality matrix in the relevant
integer-dimensional space. The subscripts $\mathrm{ac}$ and
$\mathrm{c}$ denote achiral and chiral traces, respectively.

Consider first the unsplit case. A Dirac trace associated with a
fermion loop, or with a projected fermion chain, containing $2n$
boson insertions can be represented by the diagram on the left
of Fig.~\ref{fig:chain}. Its trace is
\begin{equation}\label{eq:trace-unsplit}
    \trac\big[
       \Gamma^{M_1}\cdots\Gamma^{M_{2n}}
    \big]\,.
\end{equation}
In the split description, each boson insertion corresponds either
to a gauge boson or to a scalar. The thick lines on the
right-hand side of Fig.~\ref{fig:chain} represent these two
possibilities.

Let $p$ of the original $2n$ vector indices belong to the
spacetime subspace, and let the remaining $q=2n-p$ indices belong
to the scalar subspace. For a fixed assignment of these indices,
the corresponding unsplit graph is mapped to the split graph in
which the same legs are assigned to gauge bosons or scalars,
respectively.

The relation between the unsplit and split Dirac matrices is
implemented by the tensor-product representation
\begin{equation}\label{eq:app-dred-gamma-split}
    \Gamma^M=
    \begin{cases}
        \gamma^\mu\otimes\ide
        & \text{for a spacetime index},\\[2pt]
        \gamma_*\otimes\Sigma^m
        & \text{for a scalar index}.
    \end{cases}
\end{equation}
Here, $\gamma^\mu$ are the Dirac matrices in the $d$-dimensional
spacetime subspace, $\Sigma^m$ are the Clifford matrices in the
$n_s$-dimensional scalar subspace, and $\gamma_*$ is the
spacetime chirality matrix. The representation is chosen such
that the full $D$-dimensional Clifford algebra is satisfied.
In particular, $\gamma_*$ anticommutes with every $\gamma^\mu$,
and the $\Sigma^m$ satisfy the Clifford algebra in the scalar
subspace.

Using Eq.~\eqref{eq:app-dred-gamma-split}, the full trace becomes
a trace over a tensor product. Since traces factorize over tensor
products, we can separate the spacetime and scalar contributions.
Moving all factors of $\gamma_*$ to the right, where they cancel
in pairs using $\gamma_*^2=\ide$, gives
\begin{equation}\label{eq:ds:sigtraceP}
\begin{aligned}
    \trac\big[
       \Gamma^{M_1}\cdots\Gamma^{M_{2n}}
    \big]
    &=
    (-1)^\nu\,
    \tr_d\big[
       \gamma^{\mu_1}\gamma^{\mu_2}
       \cdots\gamma^{\mu_p}
    \big]
    \\
    &\qquad\times
    \tr_{n_s}\big[
       \Sigma^{m_1}\Sigma^{m_2}
       \cdots\Sigma^{m_q}
    \big]\,.
\end{aligned}
\end{equation}
Here, $\tr_d$ and $\tr_{n_s}$ denote traces in the spacetime and
scalar spinor spaces, respectively. The sign $(-1)^\nu$ arises
from anticommuting the $\gamma_*$ factors past the spacetime
Dirac matrices. Explicitly,
\begin{equation}
    \nu
    =
    \#\big\{
       (k,l)\,:\,
       k<l,\;
       M_k\ \text{scalar},\;
       M_l\ \text{spacetime}
    \big\}\,,
    \label{eq:ds:crossings}
\end{equation}
which counts the number of such crossings. In the case considered
here, the number $q$ of scalar insertions on the fermion chain is
even, so that the $\gamma_*$ factors cancel pairwise. This is always the
case for the non-vanishing contributions with fully contracted
scalar indices considered in this scalarized trace decomposition.

The right-hand side of Eq.~\eqref{eq:ds:sigtraceP} is precisely
the product of the spacetime and scalar traces obtained from the
split Feynman rules~\eqref{eq:split}. Thus, the achiral trace
factorizes into the corresponding split traces.

For a chirality-sensitive trace, the full chirality matrix is
represented as
\begin{equation}
    \Gamma_*=\gamma_*\otimes\Sigma_*\,,
\end{equation}
where $\gamma_*$ and $\Sigma_*$ are the chirality matrices in the
spacetime and scalar subspaces, respectively. This representation
is understood with the phase convention for the chirality
matrices chosen such that it reproduces the full
$D$-dimensional chirality matrix.

The same rearrangement of the $\gamma_*$ factors as in the
achiral case then gives
\begin{equation}
\begin{aligned}
    &\trc\big[
       \Gamma^{M_1}\cdots\Gamma^{M_{2n}}
    \big]
    \\
    &\quad =
    (-1)^\nu\,
    \tr_d\big[
       \gamma^{\mu_1}\gamma^{\mu_2}
       \cdots\gamma^{\mu_p}\gamma_*
    \big]
    \\
    &\qquad\quad\times
    \tr_{n_s}\big[
       \Sigma^{m_1}\Sigma^{m_2}
       \cdots\Sigma^{m_q}\Sigma_*
    \big]\,.
\end{aligned}
\label{eq:ds:sigtraceP-chiral}
\end{equation}
Thus, the chiral trace also factorizes into a spacetime trace and
a scalar trace, with the chirality insertion distributed between
the two subspaces. The sign is again determined by the number of
crossings defined in Eq.~\eqref{eq:ds:crossings}.

We have now shown that, in integer dimensions, both the
vector-index contractions and the achiral and chiral Dirac traces
factorize into their spacetime and scalar parts. Combining these
results with the equality of the momentum-dependent integrands
established above, we obtain
\begin{equation}
    I_{\text{split}{\cal L}}
    =
    I_{\text{iDRED}}\,.
\end{equation}
This equality holds term by term in the scalarized integrand,
provided that all assignments of vector indices to the spacetime
and scalar subspaces are included and the scalar indices are
fully contracted. Hence, in integer dimensions, splitting the
gauge field into its spacetime and scalar components does not
change the integrand of the bare correlator.

\section{Weyl Consistency Conditions for SYM}
\label{app:weylcc}

\begin{figure*}[t]
    \centering
    \includegraphics[width=0.8\textwidth]{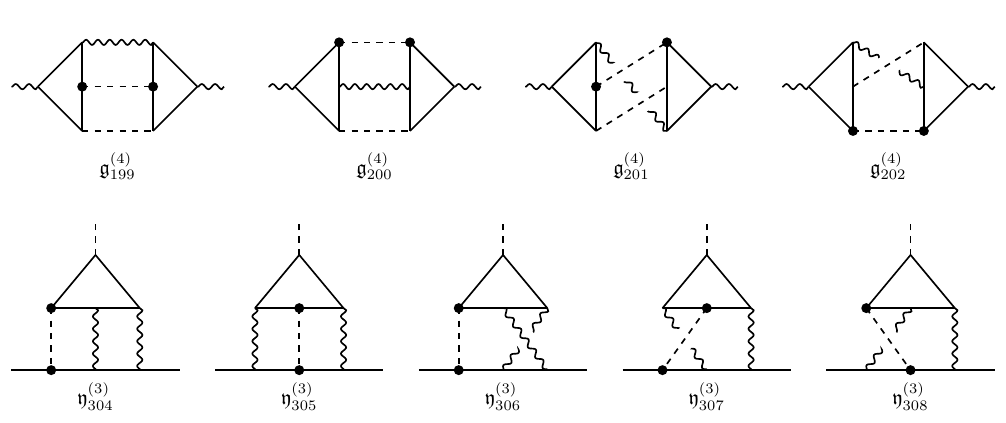}
    \caption{The tensor structures (TSs) contributing to the chiral parts of the four-loop $\beta_{ccg}$ (upper row) and three-loop $\beta_{ffs}$ (lower row). The diagrams and enumeration of the tensor structures follow \cite{Poole:2019txl}, making the connection with the Standard Model transparent.}
    \label{fig:weyl-tensors}
\end{figure*}

Following the same procedure as in \cite{Poole:2019txl}, where the chiral contributions to the four-loop Standard Model gauge $\beta$-function were obtained using Weyl consistency conditions, we can also determine the chiral contributions to the four-loop gauge $\beta$-function in \neqa SYM theories.

To apply the Weyl consistency conditions, we express the gauge and Yukawa $\beta$-functions in terms of their so-called tensor structures (TSs), following \cite{Poole:2019txl}:
\begin{align}
    \beta_{ab}
    &=
    \sum_n \mathfrak{g}_n^{(\ell)}
    \vcenter{\hbox{\includegraphics[width=2.3cm]{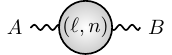}}}\, ,
    \\
    (\beta^I_{AB})^{abc}
    &=
    \sum_n \mathfrak{y}_n^{(\ell)}
    \vcenter{\hbox{\includegraphics[width=2.3cm]{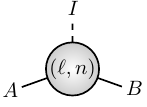}}}\, .
\end{align}
Here, $\ell$ denotes the loop order, while
$\mathfrak{g}_n^{(\ell)}$ and $\mathfrak{y}_n^{(\ell)}$ are algebraic
coefficients. The diagrams do not represent full Feynman integrals;
rather, they represent the TSs, defined in \cite{Poole:2019kcm} as
the non-Lorentz tensor structures of the corresponding Feynman
diagrams, namely their color and flavor structures.

In \neqa SYM, the flavor matrices $Z,\bar Z$ satisfy the relation
\eqref{eq:c2}. Consequently, by Theorem~1 of
\cite{Chakraborty:2026lna}, the relevant tensor structures are
non-evanescent. They therefore reduce to the corresponding
tree-level ($\ell=0$) structures, up to scalar factors:
\begin{align}
    \vcenter{\hbox{\includegraphics[width=2.3cm]{pic/beta_g.pdf}}}
    &=
    T_{\mathfrak{g}}^{(\ell,n)}\delta_{ab}\, ,
    \\
    \vcenter{\hbox{\includegraphics[width=2.3cm]{pic/beta_y.pdf}}}
    &=
    T_{\mathfrak{y}}^{(\ell,n)}Z^I_{AB}f^{abc}\, ,
\end{align}
where $T_{\mathfrak{g}}^{(\ell,n)}$ and $T_{\mathfrak{y}}^{(\ell,n)}$ are scalar factors containing the corresponding color and flavor contractions.
Thus, the $\beta$-functions of interest take the form
\begin{equation}
    \beta_{ab}
    =
    \beta_{ccg}\delta_{ab}\, ,
    \qquad
    (\beta^I_{AB})^{abc}
    =
    \beta_{ffs}Z^I_{AB}f^{abc}\, ,
\end{equation}
with
\begin{equation}
    \beta_{ccg}
    =
    \sum_{n,\ell}\mathfrak{g}_n^{(\ell)}
    T_{\mathfrak{g}}^{(\ell,n)}\, ,
    \qquad
    \beta_{ffs}
    =
    \sum_{n,\ell}\mathfrak{y}_n^{(\ell)}
    T_{\mathfrak{y}}^{(\ell,n)}\, .
\end{equation}

The four-loop chiral contributions to $\beta_{ccg}$ are associated
with the upper-row TSs in Fig.~\ref{fig:weyl-tensors}. The Weyl
consistency conditions relate their coefficients to those of the
three-loop chiral contributions to $\beta_{ffs}$, represented by
the lower-row TSs in the same figure. The relevant relations are
the same as those obtained for the Standard Model in
\cite{Poole:2019txl}:
\begin{align}
    \mathfrak{g}_{199}^{(4)}
    &=
    \frac{1}{6}\mathfrak{y}_{304}^{(3)}\, ,
    \nonumber\\
    \mathfrak{g}_{200}^{(4)}
    &=
    \frac{1}{6}\mathfrak{y}_{305}^{(3)}\, ,
    \nonumber\\
    \mathfrak{g}_{201}^{(4)}
    &=
    \frac{1}{6}\mathfrak{y}_{306}^{(3)}\, ,
    \nonumber\\
    \mathfrak{g}_{202}^{(4)}
    &=
    \frac{1}{3}\mathfrak{y}_{307}^{(3)}\, ,
    \label{eq:weyl-relations}
\end{align}
together with
\begin{equation}
    \mathfrak{y}_{307}^{(3)}
    =
    \mathfrak{y}_{308}^{(3)}\, .
    \label{eq:weyl-y307-y308}
\end{equation}

For each pair of TSs related by these consistency conditions, the
corresponding scalar factors are related by
\begin{equation}
    T_{\mathfrak{g}}^{(4,n)}
    =
    -2n_f C_A a\,
    T_{\mathfrak{y}}^{(3,n')}\, .
    \label{tsg-tsy}
\end{equation}
The factor $-2n_f C_A a$ arises from contracting the three-loop vertex TS within the corresponding four-loop propagator TS in Fig.~\ref{fig:weyl-tensors}. The remaining graph is the one-loop gauge propagator TS, which evaluates to $-2n_f C_A a\,\delta_{ab}$.

The coefficients $\mathfrak{y}_{n'}^{(3)}$, for
$n'=304,\ldots,307$, can be calculated in terms of the quantities
$I^{(1)}, I^{(2)}, I^{(3)}$. These denote the chiral contributions
from the diagram on the right of Fig.~\ref{fig:atm-three-loop},
with the external line inserted at positions $1$, $2$, and $3$,
respectively.

For \neqsafe SYM theories, it was established in
\cite{Chakraborty:2026hdv} that these diagrams have no chiral
contributions. Consequently,
\begin{equation}
    I^{(1)}=I^{(2)}=I^{(3)}=0\, ,
\end{equation}
and hence
\begin{equation}
    \mathfrak{y}_{n'}^{(3)}=0\, ,
    \qquad n'=304,\ldots,307\, .
\end{equation}
The Weyl consistency conditions in Eq.~\eqref{eq:weyl-relations} then imply
\begin{equation}
    \mathfrak{g}_{n}^{(4)}=0\, ,
    \qquad n=199,\ldots,202\, .
\end{equation}
This agrees with the result of
\cite{Chakraborty:2026hdv}, namely that these theories have no
chiral contributions to the four-loop gauge $\beta$-function.

For \neqt SYM, the quantities $I^{(1)}, I^{(2)}, I^{(3)}$ were
computed in \cite{Chakraborty:2026hdv}. They are given by
\begin{equation}
    \begin{split}
    I^{(1)}
    &=
    i\left(
        8\frac{d_4^{AA}}{C_A}
        +\frac{2}{3}C_A^3
    \right)
    \frac{a^3}{\eps}
    +\mathcal{O}(\eps^0)\, ,
    \\
    I^{(2)}=I^{(3)}
    &=
    i\left(
        8\frac{d_4^{AA}}{C_A}
        -\frac{1}{3}C_A^3
    \right)
    \left(-\frac{1}{3}+\zeta_3\right)
    \frac{a^3}{\eps}
    +\mathcal{O}(\eps^0)\, .
    \end{split}
\end{equation}
With the exception of TS-305, each of the Yukawa TSs receives
contributions from two Feynman diagrams. These two diagrams differ
by the position of the internal scalar line. It follows that
    \begin{align}\label{eq:yukawa-ts-coefficients}
        \mathfrak{y}_{304}^{(3)}
        &=
        \lim_{\eps\to 0}\,
        (12ia\eps)\,
        \frac{2I^{(1)}}{T_{\mathfrak{y}}^{(3,304)}}\, ,
        \\
        \mathfrak{y}_{305}^{(3)}
        &=
        \lim_{\eps\to 0}\,
        (12ia\eps)\,
        \frac{I^{(1)}}{T_{\mathfrak{y}}^{(3,305)}}\, ,
        \\
        \mathfrak{y}_{306}^{(3)}
        &=
        \lim_{\eps\to 0}\,
        (12ia\eps)\,
        \frac{2I^{(2)}}{T_{\mathfrak{y}}^{(3,306)}}\, ,
        \\
        \mathfrak{y}_{307}^{(3)}
        &=
        \lim_{\eps\to 0}\,
        (12ia\eps)\,
        \frac{2I^{(3)}}{T_{\mathfrak{y}}^{(3,307)}}\, .
    \end{align}
The factor $12ia\eps$ converts the simple pole of the bare
three-loop integrals into the corresponding three-loop
renormalization-group coefficient.

We can now obtain the four-loop chiral contribution to $\beta_{ccg}$:
\begin{align}
    \beta_{ccg}\big|_{\mathrm{chiral}}^{\mathrm{4-loop}}
    &=
    \sum_{n=199}^{202}
    \mathfrak{g}_n^{(4)}
    T_{\mathfrak{g}}^{(4,n)}
    \nonumber\\
    &=
    \sum_{n'=304}^{307}
    -2n_f C_A a\,
    \mathfrak{g}_{n'-105}^{(4)}
    T_{\mathfrak{y}}^{(3,n')}\, ,
\end{align}
where Eq.~\eqref{tsg-tsy} has been used in the second line.
Substituting the Weyl consistency conditions
\eqref{eq:weyl-relations} and the expressions for the Yukawa
coefficients in Eq.~\eqref{eq:yukawa-ts-coefficients}, the factors
$T_{\mathfrak{y}}^{(3,n')}$ cancel. We obtain
\begin{widetext}
\begin{equation}
\begin{aligned}
    \beta_{ccg}\big|_{\mathrm{chiral}}^{\mathrm{4-loop}}
    &=
    \lim_{\eps\to 0}\, 
    (12ia\eps)\, (-2n_f C_A a)\, 
    \left(
        \frac{2I^{(1)}}{6}
        +\frac{I^{(1)}}{6}
        +\frac{2I^{(2)}}{6}
        +\frac{2I^{(3)}}{3}
    \right)
    \\[3pt]
    &=
    a^5\left[
        \left(64+384\zeta_3\right)d_4^{AA}
        +
        \left(\frac{64}{3}-16\zeta_3\right)C_A^4
    \right]\, ,
\end{aligned}
\label{eq:weylcc-ccg}
\end{equation}
where $n_f=2$ for \neqt SYM. This result agrees exactly with
the direct iDRED calculation in Eq.~\eqref{eq:beta-ccg-chiral}.
\end{widetext}

\begin{widetext}
\section{Four-Loop Counterterms}\label{app:4loop-CTs-xi}

\begin{align}
    Z_{ccg,4} ={}& \frac{a^{4}}{\eps}\bigg\{
  \xi\Big[ \,d_4^{AA}\big( -\tfrac{111}{32}\,\zeta_{3} + \tfrac{15}{4}\,\zeta_{5} \big) + C_A^{4}\big( \tfrac{3577}{1536} - \tfrac{689}{256}\,\zeta_{3} - \tfrac{117}{256}\,\zeta_{4} + \tfrac{805}{512}\,\zeta_{5} \big) \Big] \nonumber\\
  &{}+{} \xi^{2}\Big[ \,d_4^{AA}\big( -\tfrac{33}{64}\,\zeta_{3} + \tfrac{15}{64}\,\zeta_{5} \big) + C_A^{4}\big( -\tfrac{311}{1536} - \tfrac{51}{512}\,\zeta_{3} - \tfrac{3}{64}\,\zeta_{4} + \tfrac{5}{32}\,\zeta_{5} \big) \Big] \nonumber\\
  &{}+{} \xi^{3}\Big[ \,d_4^{AA}\big( -\tfrac{3}{8}\,\zeta_{3} + \tfrac{15}{32}\,\zeta_{5} \big) + C_A^{4}\big( -\tfrac{91}{512} - \tfrac{1}{16}\,\zeta_{3} - \tfrac{3}{256}\,\zeta_{4} + \tfrac{25}{512}\,\zeta_{5} \big) \Big] \nonumber\\
  &{}+{} \xi^{4}\Big[ \,d_4^{AA}\big( \tfrac{7}{64}\,\zeta_{3} - \tfrac{5}{64}\,\zeta_{5} \big) + C_A^{4}\big( -\tfrac{19}{512} - \tfrac{1}{1536}\,\zeta_{3} - \tfrac{5}{768}\,\zeta_{5} \big) \Big] \bigg\} \, ,\\[6pt]
Z_{cc,4} ={}& \frac{a^{4}}{\eps}\bigg\{
  \,d_4^{AA}\big( -\tfrac{89}{128} + \tfrac{149}{16}\,\zeta_{3} - \tfrac{3385}{512}\,\zeta_{5} \big) + C_A^{4}\big( \tfrac{24721}{6144} + \tfrac{74485}{6144}\,\zeta_{3} - \tfrac{351}{128}\,\zeta_{4} - \tfrac{180035}{12288}\,\zeta_{5} \big) \nonumber\\
  &{}+{} \xi\Big[ \,d_4^{AA}\big( -\tfrac{3}{32} + \tfrac{5}{128}\,\zeta_{3} + \tfrac{485}{256}\,\zeta_{5} \big) + C_A^{4}\big( \tfrac{4849}{6144} + \tfrac{407}{1536}\,\zeta_{3} - \tfrac{249}{512}\,\zeta_{4} - \tfrac{815}{6144}\,\zeta_{5} \big) \Big] \nonumber\\
  &{}+{} \xi^{2}\Big[ \,d_4^{AA}\big( -\tfrac{3}{128} - \tfrac{9}{64}\,\zeta_{3} + \tfrac{105}{128}\,\zeta_{5} \big) + C_A^{4}\big( \tfrac{341}{6144} + \tfrac{49}{256}\,\zeta_{3} - \tfrac{27}{256}\,\zeta_{4} + \tfrac{45}{512}\,\zeta_{5} \big) \Big] \nonumber\\
  &{}+{} \xi^{3}\Big[ \,d_4^{AA}\big( -\tfrac{47}{128}\,\zeta_{3} + \tfrac{175}{256}\,\zeta_{5} \big) + C_A^{4}\big( -\tfrac{155}{6144} - \tfrac{25}{768}\,\zeta_{3} - \tfrac{9}{512}\,\zeta_{4} + \tfrac{395}{6144}\,\zeta_{5} \big) \Big] \nonumber\\
  &{}+{} \xi^{4}\Big[ \,d_4^{AA}\big( \tfrac{1}{8}\,\zeta_{3} - \tfrac{35}{512}\,\zeta_{5} \big) + C_A^{4}\big( -\tfrac{1}{128} - \tfrac{41}{6144}\,\zeta_{3} + \tfrac{35}{12288}\,\zeta_{5} \big) \Big] \bigg\} \, ,\\[6pt]
Z^{(d)}_{gg,4} ={}& \frac{a^{4}}{\eps}\bigg\{
  \,d_4^{AA}\big( \tfrac{89}{64} - \tfrac{149}{8}\,\zeta_{3} + \tfrac{3385}{256}\,\zeta_{5} \big) + C_A^{4}\big( -\tfrac{24721}{3072} - \tfrac{74485}{3072}\,\zeta_{3} + \tfrac{351}{64}\,\zeta_{4} + \tfrac{180035}{6144}\,\zeta_{5} \big) \nonumber\\
  &{}+{} \xi\Big[ \,d_4^{AA}\big( \tfrac{3}{16} - \tfrac{449}{64}\,\zeta_{3} + \tfrac{475}{128}\,\zeta_{5} \big) + C_A^{4}\big( \tfrac{3153}{1024} - \tfrac{4541}{768}\,\zeta_{3} + \tfrac{15}{256}\,\zeta_{4} + \tfrac{10475}{3072}\,\zeta_{5} \big) \Big] \nonumber\\
  &{}+{} \xi^{2}\Big[ \,d_4^{AA}\big( \tfrac{3}{64} - \tfrac{3}{4}\,\zeta_{3} - \tfrac{75}{64}\,\zeta_{5} \big) + C_A^{4}\big( -\tfrac{1585}{3072} - \tfrac{149}{256}\,\zeta_{3} + \tfrac{15}{128}\,\zeta_{4} + \tfrac{35}{256}\,\zeta_{5} \big) \Big] \nonumber\\
  &{}+{} \xi^{3}\Big[ \,d_4^{AA}\big( -\tfrac{1}{64}\,\zeta_{3} - \tfrac{55}{128}\,\zeta_{5} \big) + C_A^{4}\big( -\tfrac{937}{3072} - \tfrac{23}{384}\,\zeta_{3} + \tfrac{3}{256}\,\zeta_{4} - \tfrac{95}{3072}\,\zeta_{5} \big) \Big] \nonumber\\
  &{}+{} \xi^{4}\Big[ \,d_4^{AA}\big( -\tfrac{1}{32}\,\zeta_{3} - \tfrac{5}{256}\,\zeta_{5} \big) + C_A^{4}\big( -\tfrac{15}{256} + \tfrac{37}{3072}\,\zeta_{3} - \tfrac{115}{6144}\,\zeta_{5} \big) \Big] \bigg\} \, ,\\[6pt]
    Z^{(n_s)}_{gg,4} ={}& \frac{a^{4}}{\eps}\bigg\{
  \,d_4^{AA}\big( \tfrac{13}{8} - \tfrac{1117}{32}\,\zeta_{3} + \tfrac{1615}{32}\,\zeta_{5} \big) + C_A^{4}\big( -\tfrac{2777}{384} - \tfrac{16901}{768}\,\zeta_{3} + \tfrac{171}{32}\,\zeta_{4} + \tfrac{10285}{384}\,\zeta_{5} \big) \nonumber\\
  &{}+{} \xi\Big[ \,d_4^{AA}\big( \tfrac{3}{16} - 4\,\zeta_{3} + \tfrac{35}{2}\,\zeta_{5} \big) + C_A^{4}\big( \tfrac{9283}{1536} - \tfrac{2837}{384}\,\zeta_{3} - \tfrac{117}{128}\,\zeta_{4} + \tfrac{275}{96}\,\zeta_{5} \big) \Big] \nonumber\\
  &{}+{} \xi^{2}\Big[ \,d_4^{AA}\big( -\tfrac{1}{16} - \tfrac{5}{16}\,\zeta_{3} + \tfrac{65}{16}\,\zeta_{5} \big) + C_A^{4}\big( -\tfrac{335}{512} - \tfrac{355}{384}\,\zeta_{3} + \tfrac{9}{64}\,\zeta_{4} + \tfrac{95}{192}\,\zeta_{5} \big) \Big] \nonumber\\
  &{}+{} \xi^{3}\Big[ \,d_4^{AA}\big( \tfrac{3}{8}\,\zeta_{3} \big) + C_A^{4}\big( -\tfrac{149}{384} - \tfrac{21}{128}\,\zeta_{3} + \tfrac{3}{128}\,\zeta_{4} \big) \Big] \nonumber\\
  &{}+{} \xi^{4}\Big[ \,d_4^{AA}\big( \tfrac{7}{32}\,\zeta_{3} - \tfrac{5}{32}\,\zeta_{5} \big) + C_A^{4}\big( -\tfrac{19}{256} - \tfrac{1}{768}\,\zeta_{3} - \tfrac{5}{384}\,\zeta_{5} \big) \Big] \bigg\} \, ,\\[6pt]
    Z_{ff,4} ={}& \frac{a^{4}}{\eps}\bigg\{
  \,d_4^{AA}\big( \tfrac{3}{2} - \tfrac{921}{32}\,\zeta_{3} + \tfrac{615}{32}\,\zeta_{5} \big) + C_A^{4}\big( -\tfrac{135}{8} - \tfrac{7615}{256}\,\zeta_{3} + \tfrac{261}{32}\,\zeta_{4} + \tfrac{5345}{128}\,\zeta_{5} \big) \nonumber\\
  &{}+{} \xi\Big[ \,d_4^{AA}\big( -\tfrac{1}{2} - \tfrac{101}{8}\,\zeta_{3} + \tfrac{55}{4}\,\zeta_{5} \big) + C_A^{4}\big( \tfrac{9079}{1536} - \tfrac{3323}{384}\,\zeta_{3} - \tfrac{51}{128}\,\zeta_{4} + \tfrac{395}{96}\,\zeta_{5} \big) \Big] \nonumber\\
  &{}+{} \xi^{2}\Big[ \,d_4^{AA}\big( -\tfrac{11}{16}\,\zeta_{3} + \tfrac{35}{16}\,\zeta_{5} \big) + C_A^{4}\big( -\tfrac{917}{1536} - \tfrac{403}{384}\,\zeta_{3} + \tfrac{3}{16}\,\zeta_{4} + \tfrac{95}{192}\,\zeta_{5} \big) \Big] \nonumber\\
  &{}+{} \xi^{3}\Big[ \,d_4^{AA}\big( \tfrac{3}{8}\,\zeta_{3} \big) + C_A^{4}\big( -\tfrac{149}{384} - \tfrac{21}{128}\,\zeta_{3} + \tfrac{3}{128}\,\zeta_{4} \big) \Big] \nonumber\\
  &{}+{} \xi^{4}\Big[ \,d_4^{AA}\big( \tfrac{7}{32}\,\zeta_{3} - \tfrac{5}{32}\,\zeta_{5} \big) + C_A^{4}\big( -\tfrac{19}{256} - \tfrac{1}{768}\,\zeta_{3} - \tfrac{5}{384}\,\zeta_{5} \big) \Big] \bigg\} \, ,\\[6pt]
    Z^{(d)}_{ffg,4} ={}& \frac{a^{4}}{\eps}\bigg\{
  \,d_4^{AA}\big( \tfrac{281}{128} - \tfrac{1219}{32}\,\zeta_{3} + \tfrac{13225}{512}\,\zeta_{5} \big) + C_A^{4}\big( -\tfrac{128401}{6144} - \tfrac{257245}{6144}\,\zeta_{3} + \tfrac{1395}{128}\,\zeta_{4} + \tfrac{693155}{12288}\,\zeta_{5} \big) \nonumber\\
  &{}+{} \xi\Big[ \,d_4^{AA}\big( -\tfrac{13}{32} - \tfrac{2065}{128}\,\zeta_{3} + \tfrac{3995}{256}\,\zeta_{5} \big) + C_A^{4}\big( \tfrac{45775}{6144} - \tfrac{17833}{1536}\,\zeta_{3} - \tfrac{189}{512}\,\zeta_{4} + \tfrac{35755}{6144}\,\zeta_{5} \big) \Big] \nonumber\\
  &{}+{} \xi^{2}\Big[ \,d_4^{AA}\big( \tfrac{3}{128} - \tfrac{17}{16}\,\zeta_{3} + \tfrac{205}{128}\,\zeta_{5} \big) + C_A^{4}\big( -\tfrac{1751}{2048} - \tfrac{2059}{1536}\,\zeta_{3} + \tfrac{63}{256}\,\zeta_{4} + \tfrac{865}{1536}\,\zeta_{5} \big) \Big] \nonumber\\
  &{}+{} \xi^{3}\Big[ \,d_4^{AA}\big( \tfrac{47}{128}\,\zeta_{3} - \tfrac{55}{256}\,\zeta_{5} \big) + C_A^{4}\big( -\tfrac{1107}{2048} - \tfrac{149}{768}\,\zeta_{3} + \tfrac{15}{512}\,\zeta_{4} - \tfrac{95}{6144}\,\zeta_{5} \big) \Big] \nonumber\\
  &{}+{} \xi^{4}\Big[ \,d_4^{AA}\big( \tfrac{13}{64}\,\zeta_{3} - \tfrac{85}{512}\,\zeta_{5} \big) + C_A^{4}\big( -\tfrac{53}{512} + \tfrac{29}{6144}\,\zeta_{3} - \tfrac{275}{12288}\,\zeta_{5} \big) \Big] \bigg\} \, ,\\[6pt]
    Z^{(n_s)}_{ffg,4} ={}& \frac{a^{4}}{\eps}\bigg\{
  \,d_4^{AA}\big( \tfrac{37}{16} - \tfrac{2959}{64}\,\zeta_{3} + \tfrac{2845}{64}\,\zeta_{5} \big) + C_A^{4}\big( -\tfrac{15737}{768} - \tfrac{62591}{1536}\,\zeta_{3} + \tfrac{693}{64}\,\zeta_{4} + \tfrac{42355}{768}\,\zeta_{5} \big) \nonumber\\
  &{}+{} \xi\Big[ \,d_4^{AA}\big( -\tfrac{13}{32} - \tfrac{117}{8}\,\zeta_{3} + \tfrac{45}{2}\,\zeta_{5} \big) + C_A^{4}\big( \tfrac{9147}{1024} - \tfrac{3161}{256}\,\zeta_{3} - \tfrac{219}{256}\,\zeta_{4} + \tfrac{355}{64}\,\zeta_{5} \big) \Big] \nonumber\\
  &{}+{} \xi^{2}\Big[ \,d_4^{AA}\big( -\tfrac{1}{32} - \tfrac{27}{32}\,\zeta_{3} + \tfrac{135}{32}\,\zeta_{5} \big) + C_A^{4}\big( -\tfrac{2839}{3072} - \tfrac{387}{256}\,\zeta_{3} + \tfrac{33}{128}\,\zeta_{4} + \tfrac{95}{128}\,\zeta_{5} \big) \Big] \nonumber\\
  &{}+{} \xi^{3}\Big[ \,d_4^{AA}\big( \tfrac{9}{16}\,\zeta_{3} \big) + C_A^{4}\big( -\tfrac{149}{256} - \tfrac{63}{256}\,\zeta_{3} + \tfrac{9}{256}\,\zeta_{4} \big) \Big] \nonumber\\
  &{}+{} \xi^{4}\Big[ \,d_4^{AA}\big( \tfrac{21}{64}\,\zeta_{3} - \tfrac{15}{64}\,\zeta_{5} \big) + C_A^{4}\big( -\tfrac{57}{512} - \tfrac{1}{512}\,\zeta_{3} - \tfrac{5}{256}\,\zeta_{5} \big) \Big] \bigg\} \, .
\end{align}
\end{widetext}

\end{document}